\documentclass[aps,prl,twocolumn,10pt,amsmath,amssymb,nofootinbib,longbibliography]{revtex4-1}
\usepackage{amsthm,bm,booktabs,hyperref}
\usepackage{tikz}
\usetikzlibrary{calc,intersections}
\definecolor{UPblue}{RGB}{36,91,151}
\definecolor{UPorange}{RGB}{181,88,28}
\definecolor{UPcontact}{RGB}{181,52,48}
\newcommand{\drawUPellipse}[1]{\begin{scope}
    \pgfmathsetmacro{\UPoverlap}{#1}
    \pgfmathsetmacro{\UPsine}{sqrt(1-\UPoverlap*\UPoverlap)}
    \pgfmathsetmacro{\UPangle}{acos(\UPoverlap)}
    \pgfmathsetmacro{\UPopposite}{180+\UPangle}
    \begin{scope}[cm={1,\UPoverlap,0,\UPsine,(0,0)}]
      \foreach \UPfrom/\UPto/\UPcolor in
        {0/\UPangle/UPorange,\UPangle/180/UPblue,
         180/\UPopposite/UPorange,\UPopposite/360/UPblue}
      {
        \fill[\UPcolor!10] (0,0)--(\UPfrom:1) arc (\UPfrom:\UPto:1)--cycle;
        \draw[\UPcolor!72,line width=.85pt] (\UPfrom:1) arc (\UPfrom:\UPto:1);
      }
    \end{scope}
  \end{scope}}
\newcommand{\drawCHSHcrossAxes}{\draw[black!30,line width=0.45pt] (-1,-1) rectangle (1,1);
 \node[anchor=north,inner sep=1pt] at (0,-1.07) {$\langle A_1\rangle$};
 \node[rotate=90,anchor=south,inner sep=1pt] at (-1.07,0) {$\langle A_0\rangle$};
 \foreach \tick in {-1,1}
 {
  \draw[black!35] (\tick,-1)--(\tick,-1.035);
  \node[text=black!50,anchor=north,inner sep=1pt] at (\tick,-1.04) {$\tick$};
  \draw[black!35] (-1,\tick)--(-1.035,\tick);
  \node[text=black!50,anchor=east,inner sep=1pt] at (-1.04,\tick) {$\tick$};
 }
}
\hypersetup{colorlinks=true,linkcolor=blue,citecolor=blue,urlcolor=blue}
\newtheorem{theorem}{Theorem}
\newtheorem{lemma}{Lemma}
\newtheorem{corollary}{Corollary}
\theoremstyle{definition}

\theoremstyle{plain}
\newcommand{\Q}{\mathcal Q}
\newcommand{\bA}{\boldsymbol A}
\newcommand{\sA}{\mathsf A}
\newcommand{\sB}{\mathsf B}
\newcommand{\bX}{\boldsymbol X}
\newcommand{\sX}{\mathsf X}

\newcommand{\mH}{\mathcal H}
\newcommand{\mS}{\mathcal S}
\newcommand{\mM}{\mathcal M}
\newcommand{\C}{\mathcal C}
\newcommand{\h}{{\it h}}
\newcommand{\Lloc}{\mathcal L}

\newcommand{\conv}{\operatorname{conv}}
\begin{document}
\title{Caging Quantum Nonlocality with Local Uncertainty}
\author{Sixia Yu}
\affiliation{Department of Modern Physics and National Laboratory for Physical Sciences at Microscale,
University of Science and Technology of China, Hefei, Anhui 230026, China}
\affiliation{Hefei National Laboratory, University of Science and Technology of China, Hefei 230088, China}
\date{\today}
\begin{abstract}
What physical principle shapes quantum correlations? We address this question using Heisenberg bits (\h-bits), a toy model governed by an uncertainty postulate (UP) on observed statistics. Working together with steering and no-signaling, i.e., different remote measurements might prepare different ensembles of local states while leaving their average statistics unchanged, UP imposed locally on \h-bits can reproduce in extraordinary detail the bipartite quantum correlations obtained with two binary measurements per party. A specific pattern of saturating UP identifies all nonlocal extreme \h-bit correlations, which turn out to coincide with their quantum counterparts and thus, together with local correlations, reproduce the full quantum correlation set. The same UP-saturation pattern also provides explicit Bell tests that uniquely identify every exposed nonlocal quantum behavior.  The corresponding Bell and positivity hyperplanes form a tight-fitting cage around the quantum set, touching it at every exposed point.  Our uncertainty postulate thus provides a promising physical principle at least for   bipartite nonlocality.
\end{abstract}
\maketitle

Local measurements on distant quantum systems can produce correlations that no local classical model can explain~\cite{Bell,BrunnerReview}, exhibiting the so-called quantum nonlocality, while respecting no-signaling principle, i.e., distant choice of measurements cannot affect local statistics. Yet no-signaling alone permits stronger correlations than quantum theory allows~\cite{PopescuRohrlich}. This gap motivates the search for physical principles behind for understandings of questions like what determines the shape of the quantum set. Such a principle should identify which observed correlations admit a quantum realisation, which are irreducible under classical mixing, and which can be uniquely identified by some Bell experiment~\cite{Scarani2012,Goh2018}.

Several proposed principles constrain correlations through what they allow distant observers to do. Nontrivial communication complexity requires that some distributed computations remain costly in communication~\cite{NTCC}. Information causality bounds what Bob can learn about Alice's independent data from a finite classical message~\cite{InformationCausality}, while macroscopic locality requires that fluctuations of coarse-grained measurements admit a local description~\cite{MacroscopicLocality}. Positivity and consistency of measurement moments give a hierarchy of outer bounds on the quantum set~\cite{NPA07,NPA08}. Almost-quantum correlations satisfy several of these physical principles~\cite{AlmostQuantum}, although some violate information causality~\cite{DasBhowmikBanik2026}. With two binary measurements per party, generalized information causality recovers the Tsirelson--Landau--Masanes boundary for the four correlators~\cite{GachechiladzeMiklin2026}. With three binary measurements per party, some postquantum behaviors satisfy information causality for every database size~\cite{PompiliWeilenmann2026}.

Even in the simplest $(2,2,2)$ Bell scenario, where Alice and Bob each choose between two binary measurements the quantum boundary has flat faces and non-exposed extreme points~\cite{Goh2018}. Le \emph{et al.} characterized the exposed and non-exposed extreme points of full correlations~\cite{Le2023}. Barizien and Bancal characterized all nonlocal extreme behaviors and showed that each self-tests its quantum realization~\cite{Barizien}. In a self-test, the observed probabilities determine the state and how the measurements act on it, up to local isometries and an auxiliary state~\cite{SupicBowles2020}. Sun, Wang, and Yu showed that a behavior is quantum exactly when it is a mixture of one extreme quantum behavior and one local behavior~\cite{SunWangYu2026}. Every Bell functional with a quantum advantage has a unique maximizing behavior in this scenario~\cite{SunWangYu2026,LiuZingarofalo2026} with Bell functionals maximized by a given nonlocal extreme behavior constructed by, Wu and colleagues~\cite{WuEtAl2026}.

One promising approach is to understand quantum nonlocality from local data. Each of Bob's settings prepares an ensemble for Alice by steering and uncertainty constrains her two measurement averages in each conditional state. Oppenheim and Wehner related precisely these two ingredients, uncertainty and steering, to the strength of nonlocal correlations~\cite{OppenheimWehner}, which is applied to bipartite and tripartite scenarios ~\cite{ZhouSunYu2024}. The no-disturbance-without-uncertainty principle bounds the disturbance of a subsequent measurement by the uncertainty of the first~\cite{NDWU2019}. Based on this principle Ramanathan showed that the convex hull of no-signaling behaviors obeying the common-overlap condition equals the bipartite quantum set whenever Alice has two binary measurements and Bob has any finite number of settings and outcomes~\cite{RamanathanNDWU}. We ask whether we can go further, e.g., more intrinsic uncertainty principle without referring to common overlap or state-updating and recover more details such as extreme behaviors and construct explicit Bell tests uniquely identifying them.

We introduce a Heisenberg bit, \h-bit for short, through an uncertainty postulate (UP) for the outcome probabilities of two binary measurements in two states. For a pair of \h-bits, UP for Alice's local data conditioned on each of Bob's outcomes identifies extreme nonlocal \h-bit behaviors with a specific saturation pattern, which can be visualized by Alice's cross representation. This UP-saturation pattern gives a physical interpretation of the Barizien--Bancal extremality criterion~\cite{Barizien}. Constructing a quantum realization for each such extreme behavior reproduces the full $(2,2,2)$ quantum set, together with the local behaviors. For each nonlocal extreme behavior with strictly positive joint probabilities, the same UP-saturation pattern gives an explicit Bell self-test.

\emph{Heisenberg bits.---}
In the framework of a generalized probabilistic theory (GPT)~\cite{Barrett2007}, a system is described by a general state set $\mS$ and a general measurement set $\mM$. A state $S\in\mS$ assigns outcome probabilities to each available measurement $X\in\mM$, without assuming any specific structure such as a density matrix or Hilbert space. We consider binary measurements with probabilities $p_S(\pm|X)$ and denote by $\bar X$ the measurement with its outcome labels exchanged $p_S(\pm|\bar X)=p_S(\mp|X)$. For a given state, we quantify the statistical separation of two measurements via the classical Bures angle $\mathcal A_S(X,Y)=\arccos F_S(X,Y)\in[0,\pi/2]$, where $F_S(X,Y)=\sum_{\pm}\sqrt{p_S(\pm|X)p_S(\pm|Y)}$ is the classical fidelity between their outcome distributions. Our uncertainty postulate (UP) requires
\begin{equation}
 \mathcal A_S(X,Y)+\mathcal A_T(\bar X,Y)\le\frac\pi2
 \label{eq:letter-up}
\end{equation}
for every pair of states $S,T\in\mS$ and binary observables $X,Y\in\mM$. A system satisfying this postulate is a Heisenberg bit, or {\it h}-bit. Apart from classical post-processing such as flipping, we also allow classical mixing between statistics obtained from different states with the same or different measurements.
 The statistics obtained before this mixing are referred to as primary data.
Those mixing statistics need not obey the UP.

As UP holds automatically in case $S=T$, the physical content lies in relating the closeness between measurements across different states.
The farther the outcome distribution of measurement \(Y\) is from that of measurement \(X\) in one state, the closer it must be to that of the flipped measurement \(\bar X\) in every state.
Yet this seemingly natural requirement need not hold for all systems. A state making $X$ certainly $+1$ and $Y$ certainly $-1$, together with another making both certainly $+1$, gives a total Bures angle of $\pi$. Conditional states of a Popescu--Rohrlich box realize precisely this maximal violation.

Equivalently,  UP takes the fidelity form $F_S^2(X,Y)+F_T^2(\bar X,Y)\ge1$ (presented at the 871st WE-Heraeus Seminar~\cite{YuBadHonnef2026}), or for every pair of states $S,T$
\begin{equation}
 g_-[S]\le g_+[T],\quad g_\pm[S]=\langle X\rangle_S\langle Y\rangle_S\pm\delta_SX\delta_SY
 \label{eq:letter-uncertainty}
\end{equation}
where  $\langle X\rangle_S=p_S(+|X)-p_S(-|X)$ is the average and the standard deviation reads $\delta_SX=\sqrt{1-\langle X\rangle_S^2}$. Thus there is a state-independent $z\in[-1,1]$, called overlap, between $\sup_S g_-[S]$ and $\inf_S g_+[S]$ for each pair of measurements.
For $|z|<1$, the overlap allows the two-state UP to be formulated as a single-state uncertainty relation (UR)\begin{equation}
 \Delta[\langle \bX\rangle,z]:=1-\langle\bX\rangle\cdot T_z^{-1}\cdot \langle\bX\rangle\ge0
 \label{eq:letter-ellipse-ur}
\end{equation}
where $\langle\bX\rangle=(\langle X\rangle,\langle Y\rangle)$ and $T_z=I+z\sigma_x$ is a real $2\times 2$ matrix.
A qubit provides an example of an \h-bit. For any pair of projective measurements, the ellipse UR holds with overlap $z$ equal to the scalar product of their Bloch measurement directions. This UR has been tested by neutron polarimetry~\cite{Sponar2020} and its extension to generalized measurements has also been used to constrain correlations of fixed qubit devices~\cite{Harnessing2026}.
The ellipse UR is tight in the sense that for a fixed pair of measurements every allowed pair of averages admits a qubit model.

The overlap has a direct physical meaning as revealed in another equivalent form of single-state UR, namely,  $|\langle Y\rangle-z\langle X\rangle|\le\sqrt{1-z^2}\delta_SX$.  At $z=\pm1$, we have effectively $X=Y$ or $Y=\bar X$ as the two measurements have identical or opposite statistics in every state.  The certainty of $X$  in some state $S$, i.e., $\langle X\rangle_S=\pm1$, fixes $\langle Y\rangle_S=\pm z$. Without outcome-certain states, an admissible overlap need not be unique. If we assume additionally that measuring $X$ leaves the system in an allowed state in which its recorded outcome is certain, the above form of UR allows an  NDWU interpretation (see SM).

\emph{Extreme bipartite correlations.---}
For a composite system of two {\it h}-bits, no-signaling and steering connect local uncertainty to nonlocal correlations. In the $(2,2,2)$ Bell scenario, Alice and Bob choose settings $x,y\in\{0,1\}$ and record outcome labels $a,b\in\{0,1\}$, with signed values $\epsilon_a,\epsilon_b$, where $\epsilon_c=(-1)^c$. Their probabilities $\{p(ab|xy)\}$ form a behavior. By \emph{no-signaling}, each party's marginal is independent of the other's setting. In particular, $p_{\rm B}(b|y)=\sum_ap(ab|xy)$ is independent of $x$. By \emph{steering}, each positive-probability event $b|y$ prepares an allowed state of Alice, whose conditional probabilities are $p_{b|y}(a|x)=p(ab|xy)/p_{\rm B}(b|y)$. UP holds jointly for these conditional states of each party.

We denote by $\mH_{222}$ the set of all primary behaviors  obtained by local \h-bit measurements without classical mixing and by $\conv\mH_{222}$ its convex hull, namely, all classical mixtures of primary behaviors. A behavior $P\in\mH_{222}$ is extreme if it irreducible under classical mixing, i.e., cannot be decomposed into a  mixture of different behaviors.  Local behaviors admit a local realistic model and in the simplest Bell scenario a behavior is local if and only if it holds the following eight Clauser--Horne--Shimony--Holt (CHSH) inequalities~\cite{Fine1982}
\begin{equation}
 \sum_{x,y=0}^1
 (-1)^{(x+x_*)(y+y_*)+z_*}\langle A_xB_y\rangle\le2,
 \label{eq:letter-chsh-family}
\end{equation}
with $x_*,y_*,z_*\in\{0,1\}$. Since a nonlocal behavior $P$ violates one and only one of the eight inequalities, we denote by $\{x_P,y_P,z_P\}$ the unique triplet labeling the CHSH inequality it violates. Recalling that events $b|y_P$ and $b|\bar y_P$ with $\bar y_P=1-y_P$ also label allowed states of Alice, our first result identifies extreme behaviors by how UP is saturated.

\begin{theorem}[Extreme \h-bit behaviors]
\label{thm:letter-structure}
\label{thm:letter-extremality}
A nonlocal \h-bit behavior $P\in\mH_{222}$ is extreme if and only if UP Eq. (\ref{eq:letter-uncertainty}) is saturated in the following pattern
\begin{equation}
g_-[0|y_P]=g_-[1|y_P]=g_+[0|\bar y_P]=g_+[1|\bar y_P].
 \label{eq:letter-criterion}
\end{equation}
\end{theorem}

\begin{figure}[!t]
\centering
\begin{tikzpicture}[x=1.77cm,y=1.77cm,font=\scriptsize,inner sep=1pt]
 \drawUPellipse{cos(75)}
 \drawCHSHcrossAxes
 \node[anchor=south west] at (-1,1.06) {(a)};
 \coordinate (centre) at (.04,-.08);
 \coordinate (yb) at (.36,.72);
 \coordinate (yc) at (-.16,-.58);
 \coordinate (tb) at (.58,-.44);
 \coordinate (tc) at (-.68,.40);
 \draw[UPorange,dash pattern=on 3pt off 2pt,line width=.95pt] (tb)--(tc);
 \draw[UPblue,line width=1.05pt] (yc)--(yb);
 \path[font=\fontsize{6}{7}\selectfont] (yc)--($(centre)!4pt!(yb)$)
   node[pos=1,sloped,anchor=south east,xshift=-3.5pt,yshift=3pt,text=UPblue] {$p_{\rm B}(b|y)$}
   node[pos=1,sloped,anchor=south,xshift=-1pt,yshift=3pt,text=UPblue] {$:$}
   --(yb)
   node[pos=0,sloped,anchor=south west,xshift=4pt,yshift=3pt,text=UPblue] {$p_{\rm B}(\bar b|y)$};
 \foreach \pt in {yb,yc} \fill[UPblue] (\pt) circle[radius=1.8pt];
 \foreach \pt in {tb,tc} \fill[UPorange] (\pt) circle[radius=1.8pt];
 \fill (centre) circle[radius=2pt];
 \node[anchor=west,xshift=5pt,yshift=1pt] at (centre) {$\langle \bA\rangle$};
 \node[UPblue,anchor=west,xshift=2pt,yshift=-2pt] at (yb)
   {$\langle \bA\rangle_{b|y}$};
 \node[UPblue,anchor=north east,xshift=-1pt] at (yc)
   {$\langle \bA\rangle_{\bar b|y}$};
 \node[UPorange,anchor=north east,yshift=-1pt] at (tb)
   {$\langle \bA\rangle_{b|\bar y}$};
 \node[UPorange,anchor=south west,xshift=2pt] at (tc)
   {$\langle \bA\rangle_{\bar b|\bar y}$};
 \begin{scope}[shift={(2.47,0)}]
   \drawUPellipse{cos(75)}
   \drawCHSHcrossAxes
   \node[anchor=south west] at (-1,1.06) {(b)};
   \foreach \point/\angle in {extBlueZero/28,extBlueOne/216,extOrangeZero/126,extOrangeOne/311}
     \coordinate (\point) at ({cos(\angle-75)},{cos(\angle)});
   \draw[UPblue,line width=1.05pt,name path=extBlue] (extBlueOne)--(extBlueZero);
   \draw[UPorange,dash pattern=on 3pt off 1.6pt,line width=1.05pt,name path=extOrange]
     (extOrangeOne)--(extOrangeZero);
   \path[name intersections={of=extBlue and extOrange,by=extCentre}];
   \fill (extCentre) circle[radius=1.75pt];
   \foreach \point/\ink in {extBlueZero/UPblue,extBlueOne/UPblue,extOrangeZero/UPorange,extOrangeOne/UPorange}
     \draw[\ink,fill=white,line width=.85pt] (\point) circle[radius=2pt];
   \path (extBlueOne)--node[pos=.75,sloped,below=2pt,text=UPblue] {$y_P$} (extBlueZero);
   \path (extOrangeOne)--node[pos=.24,sloped,above=2pt,text=UPorange] {$\bar y_P$} (extOrangeZero);
 \end{scope}
\end{tikzpicture}
\caption{(a) Representation of a bipartite behavior by a cross with endpoints given by Alice's conditional averages. Bob's probability $p_{\rm B}(b|y)$ is determined by the ratio of lengths of the arms.  (b) A nonlocal extreme cross. The $y_P$ arm ends on the two orange arcs and the $\bar y_P$ arm on the two blue arcs.}
\label{fig:letter-ellipse}
\end{figure}
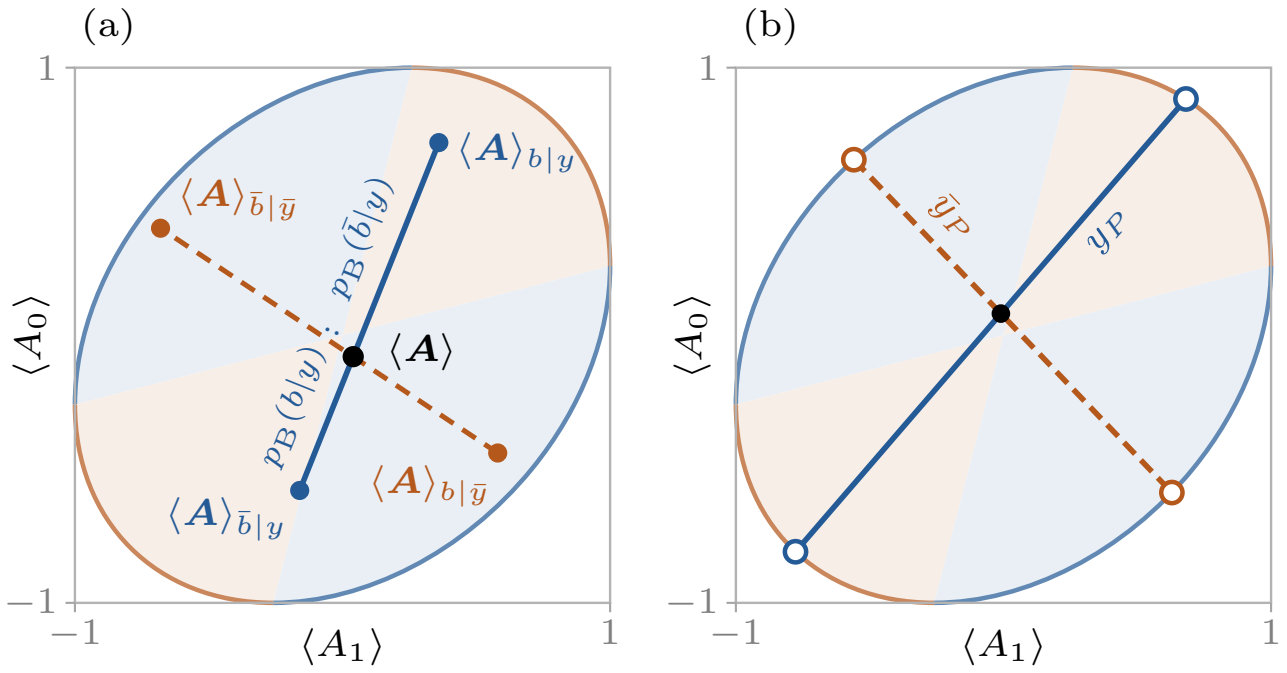

Figure~\ref{fig:letter-ellipse} shows the cross--behavior correspondence in (a) and the UP-saturation pattern in (b).
From Alice's local perspective, due to steering, there is  a collection of four pairs of averages $\langle \bA\rangle_{b|y}=(\langle A_0\rangle_{b|y},\langle A_1\rangle_{b|y})$ observed on four conditional states $\{b|y\}$, each occurring with probability $p_{\rm B}(b|y)$, with $b,y=0,1$.  Thus a behavior can be conveniently represented by a \emph{labelled cross with colored arms} inside her uncertainty ellipse. A cross is composed of two intersecting arms, blue for setting 0 and orange for setting 1, with four endpoints determined by conditional averages, all lying inside the elliptical disk due to UR Eq.~\eqref{eq:letter-ellipse-ur}. The intersection $\langle \bA\rangle
 =\sum_b p_{\rm B}(b|y)\langle \bA\rangle_{b|y}
$ is Alice's unconditioned average, independent of $y$ by no-signaling. Conversely, a labelled cross in some ellipse determines a no-signaling behavior. On each arm of positive length, the centre divides the arm in the inverse ratio of Bob's two event weights. For collinear arms the centre is marked, and for a collapsed arm the weights are specified separately. Each active endpoint then gives $p(ab|xy)=\frac12p_B(b|y)(1+(-1)^a\langle A_x\rangle_{b|y})$, which belongs in general $\conv\mH_{222}$.

For $|z|<1$, the contacts $\pm(1,z)$ and $\pm(z,1)$ divide Alice's uncertainty ellipse into two orange arcs ($g_-=z$) alternating with two blue arcs ($g_+=z$). All four conditional states saturate the single-state UR when their endpoints lie on the ellipse. For a nonlocal behavior, Eq.~\eqref{eq:letter-criterion} holds exactly when the $y_P$ arm has one endpoint on each orange arc and the $\bar y_P$ arm has one endpoint on each blue arc. An endpoint at a contact gives a zero joint probability and belongs to both adjacent arcs since $g_-=g_+=z$ there. We outline the proof here and give complete proofs, including the zero-probability cases, in the Supplemental Material (SM).

Classical mixing of behaviors induces a mixing of their corresponding crosses. Alice's unconditional average follows the device mixing weights $\{\lambda_j\}$, whereas each conditional endpoint follows the event-dependent weights $\{\gamma^j_{b|y}=\lambda_jp_{\rm B}^j(b|y)/p_{\rm B}(b|y)\}$. Mixing with overlap  fixed preserves the uncertainty ellipse, while a mixture of different overlaps need not admit a common ellipse.  An irreducible nonlocal behavior must correspond to an UR-saturated cross and  
a failure of UP-saturation pattern leads to a classical decomposition, proving constructively the necessity (see SM).  

UP also leads to sufficiency. Consider an arbitrary nonlocal behavior $P$  and suppose that it can be decomposed into a mixture $P=\sum_j\lambda_jP_j$ with $\lambda_j>0$ and $\sum_j\lambda_j=1$. The UR for each component $P_j$ together with Cauchy--Schwarz with the conditional weights $\gamma^j_{b|y}$, gives 
\begin{equation}
 \Delta[\langle \bA\rangle_{b|y},\widehat z_{b|y}]
 \ge\sum\nolimits_j\gamma^j_{b|y}\Delta[\langle \bA\rangle^j_{b|y},z_j]\ge0
 \label{eq:letter-event-concavity}
\end{equation}
for every conditional state $b|y$, where $\widehat z_{b|y}=\sum_j\gamma^j_{b|y}z_j$. This is equivalent to $g_-[b|y]\le \widehat z_{b|y}\le g_+[b|y]$, i.e., $\widehat z_{b|y}$ is a possible overlap specifically for the conditional state $b|y$. If the UP-saturation pattern Eq.~\eqref{eq:letter-criterion} holds, we then have $\widehat z_{b|\bar y_P}\le z\le \widehat z_{b|y_P}$ for $b=0,1$.  By denoting $\bar z_y=\sum_bp_B(b|y)\widehat z_{b|y}=\sum_j\lambda_jz_j=\bar z$, which is independent of $y$, we obtain $z\le \bar z_{y_P}=\bar z_{\bar y_P}\le z$ so that $\bar z=z$ from which it follows that $\widehat z_{b|y}=z$ for all $b,y$ so that left-hand-side of inequality above vanishes due to UR for $P$ and all inequalities are saturated, from which it can be shown $P_j=P$ (see SM).

\emph{Qubit model for UP saturating crosses.---} We denote by $\mathcal S_{222}\subseteq\mH_{222}$ the behaviors whose positive-weight conditional states saturate the UR at each site.  We first construct a real pure two-qubit model for a nonlocal cross saturated on Alice's side.
 By the single-state UR in Eq.~\eqref{eq:letter-ellipse-ur}, we can assign to each conditional event $b|y$ a pure qubit state 
 \begin{equation}
|\psi_{b|y}\rangle\langle\psi_{b|y}|=\frac{I+\langle\bA\rangle_{b|y}\cdot T_z^{-1}\cdot \hat \bA}2
\end{equation}
with $\hat\bA=(\hat A_0,\hat A_1)$ where  $\widehat A_0=\sigma_z$ and $\widehat A_1=\sqrt{1-z^2}\sigma_x+z\sigma_z$, giving the correct local data. Thus Alice's local cross has a quantum model with an ensemble of single-qubit pure states $\{p_B(b|y), |\psi_{b|y}\rangle\}$. To augment it to a bipartite quantum model, we have to take into account
the no-signaling conditions which enforce that two single-qubit pure-states ensembles  give rise to an identical reduced density matrix, i.e.,  $\rho_A= M_y M_y^T$  is independent of Bob's setting $y$, where $ M_y=\sum_b\sqrt{p_{\rm B}(b|y)}|\psi_{b|y}\rangle\langle b|$.  Nonlocality makes them invertible, giving
$
M_1= M_0 O$ with $
OO^T=I.
$
As a result the whole behavior admits a quantum model with an overall 2-qubit state
$
 |\Psi\rangle=\sum_b\sqrt{p_{\rm B}(b|0)}|\psi_{b|0}\rangle_A\otimes|b\rangle_B
$
together with Bob's measurements $\widehat B_0=\sigma_z$ and $\widehat B_1=O\sigma_z O^T$ so that every observed probability is reproduced. For a nonlocal behavior this model also shows that saturation of Alice's cross implies saturation of Bob's cross. Let $\mathcal R_{222}$ denote the behaviors obtainable from real pure two-qubit states and two real rank-one projective measurements at each site.  Conversely, these pure projective models prepare real pure conditional states at both sites, giving $\mathcal R_{222}\subseteq\mathcal S_{222}$. The SM extends the construction to local and collapsed cases to prove $\mathcal S_{222}=\mathcal R_{222}$,  recovering the full quantum set $\conv \mS_{222}=\Q_{222}.$ 
Theorem~\ref{thm:letter-structure} thus identifies all nonlocal extreme quantum behaviors. In the SM we show directly that the UP-saturation pattern is equivalent to the Barizien--Bancal criterion~\cite{Barizien} and proves the conjectured criterion of Mikos-Nuszkiewicz and Kaniewski~\cite{MikosKaniewski2023} for nonlocal behaviors.
It should be emphasized that  our classification was obtained solely from a local uncertainty principle, provided no-signaling and steering.

\emph{UP induced self-tests.---}
Our UP-saturation pattern not only determines the nonlocal extreme correlations, but also provides Bell tests uniquely identifying the strictly positive ones. In the above 2-qubit model of a UP-saturating cross, Bob prepares two ensembles of  pure  states $\{p_B(b|y),|\psi_{b|y}\rangle\}$ on Alice's side, which on the other hand determine the behavior uniquely. Barizien, Sekatski, and Bancal constructed Bell inequalities from sums of squares (SOS) of operators that annihilate the target state~\cite{CustomSOS2024}. Here the SOS form
\begin{equation}
\sum_{b,y}\frac{(\Pi_{b|y})^2}{\delta_{b|y}A_0\ \delta_{b|y}A_1}=\sum_{b,y}\frac{\Pi_{b|y}}{\delta_{b|y}A_0\ \delta_{b|y}A_1},
 \label{eq:letter-up-operator-sos}
\end{equation}
where $\Pi_{b|y}=|\psi_{b|y}^{\perp}\rangle\langle\psi_{b|y}^{\perp}|\otimes(I+(-1)^b\widehat B_y)/2$,
will uniquely identify the target behavior, where $|\psi_{b|y}^{\perp}\rangle$ is the normalized state orthogonal to $|\psi_{b|y}\rangle$.
To construct the Bell test, we expand each $\Pi_{b|y}$ on the left of Eq.~\eqref{eq:letter-up-operator-sos} in the target qubit observables and replace them by general binary projective observables $\sA=(\sA_0,\sA_1),\sB=(\sB_0,\sB_1)$, keeping the target coefficients fixed.   In general the expansion of the SOS form above contains the unobserved term including the anti-commutator $\{\sA_0,\sA_1\}$ for arbitrary tested observables. Although the anti-commutator is a legitimate quantum operator, its expectation is inaccessible in Bell experiments. Our UP-saturation pattern 
\begin{equation}
\frac{\langle A_0\rangle_{b|y}\langle A_1\rangle_{b|y}-z}{\delta_{b|y}A_0\ \delta_{b|y}A_1}=(-1)^{y+y_P}
\end{equation} 
ensures that this inaccessible term cancels out, leading to a legit Bell expression albeit defined specifically via a quantum model, while keeping its non-negativeness.

\begin{theorem}[UP Bell-test]
\label{thm:letter-gram}
Let $P\in\Q_{222}$ be a strictly positive nonlocal extreme behavior. The Bell test
\begin{equation}
\mathsf X_P=
\sum_{b|y}
 \frac{(1-\langle \bA\rangle_{b|y}\cdot T^{-1}_z\cdot \boldsymbol{\sA})(1+(-1)^b \sB_y)}{\sqrt{(1-\langle A_0\rangle_{b|y}^2)(1-\langle A_1\rangle_{b|y}^2)}}
 \label{eq:letter-gram-normal}
\end{equation}
uniquely identifies $P$, i.e., $\langle \mathsf X_P\rangle^Q\ge0$ 
for every $Q\in\Q_{222}$ with equality if and only if $Q=P$.
\end{theorem}

 Theorem~\ref{thm:letter-structure} identifies the extreme behaviors, and Theorem~\ref{thm:letter-gram} constructs an exposing Bell test for every strictly positive nonlocal one. By realization uniqueness~\cite{Barizien}, attaining equality self-tests the target realization. Earlier results classified singlet self-tests with two binary measurements~\cite{WangWuScarani2016} and all Bell expressions self-testing the Tsirelson realization~\cite{ExtremalTsirelson2024}.   Here it prescribes a gapped Bell functional with a quantum advantage, obeying the same stationarity equations as the hyperplanes through nonlocal exposed points and local deterministic vertices~\cite{SunWangYu2026}.
A zero joint probability at a nonlocal extreme behavior gives equality in the full-alternation ordering and hence non-exposure~\cite{Barizien,LiuZingarofalo2026}. Together with Theorem~\ref{thm:letter-gram}, this gives the exposure criterion.
{\it A nonlocal extreme behavior $P\in\Q_{222}$ is exposed if and only if all its joint probabilities are strictly positive.
}

A family with generally nonzero marginals illustrates how UP saturation gives a familiar Bell test. Take $|\psi_\gamma\rangle=\cos(\gamma/2)|00\rangle+\sin(\gamma/2)|11\rangle$, $0<\gamma\le\pi/2$, and put $c=\cos\gamma$, $s=\sin\gamma$, and $d=\sqrt{1+s^2}$. Alice measures $\widehat A_0=\sigma_z$ and $\widehat A_1=\sigma_x$, while Bob measures $\widehat B_y=(\sigma_z+(-1)^ys\sigma_x)/d$. For the resulting behavior $P_\gamma$, Alice's four conditional states saturate the UR at $z=0$. Their overlap intervals are $[0,s^2]$ at $y=0$ and $[-s^2,0]$ at $y=1$, satisfying the UP0-saturating pattern. All joint probabilities are positive, and the CHSH value is $2d>2$. Thus every member is extreme and exposed. The UP Bell test Eq.(\ref{eq:letter-gram-normal}) reproduces the tilted-CHSH inequality~\cite{AcinMassarPironio2012,BampsPironio2015} (see SM). The SM gives the five-angle form of this Bell test for every strictly positive nonlocal extreme behavior, up to relabeling.

\emph{Discussion.---} Taking uncertainty as a physical principle may appear circular because familiar quantum uncertainty relations are formulated and derived based on the Hilbert-space description of states and observables.  Our uncertainty postulate circumvents this difficulty by comparing observed data  across two states. Imposing this constraint on every pair of states yields a state-independent overlap for each measurement pair, constraining its statistical responses without presupposing a quantum representation.

With steering and no-signaling, UP gives a physical account of quantum correlations in the simplest Bell scenario. A pattern how UP is saturated leaves no freedom under classical mixing and thus presents a constructive proof of the Barizien--Bancal extremality criterion~\cite{Barizien}, providing it an underlying physical interpretation. Quantum realizations of the irreducible behaviors and classical mixing recover the full quantum set. The same saturation relations provide explicit Bell tests uniquely identifying every strictly positive nonlocal extreme behavior. Together with the known non-exposure of those with zero probabilities, this completes the exposure classification of nonlocal extreme behaviors.

Alice's cross representation makes this geometry visible. Bob's two settings prepare two ensembles, represented by the two arms of a cross. Their common center expresses no-signaling, while the labelled endpoints and their probabilities encode the complete behavior. For nonlocal extreme behaviors, all four endpoints lie on the uncertainty ellipse. Exposed ones have one endpoint on each open arc between consecutive ellipse--square contacts. Non-exposed ones have at least one endpoint at a contact, where a joint probability vanishes. For the strictly positive extremes, UP translates this local geometry into Bell hyperplanes that uniquely identify the behavior. Together with positivity constraints, these Bell hyperplanes form a closed cage containing the quantum set, touching every exposed point.

UP also admits a dual interpretation through operational state distinguishability $D(S,T)$, which is  the supremum of the classical Bures angle between the outcome distributions of states $S,T$ over all allowed binary measurements. For each state $T$ we introduce a flipped state $\bar T$ by exchanging the two outcome probabilities for every measurement and UP is equivalent to
\begin{equation}
 D(S,T)+D(S,\bar T)\le\frac{\pi}{2}.
\end{equation}
Thus, greater distinguishability from $T$ limits the distinguishability allowed from $\bar T$. UP  imposes nontrivial constraints on both measurements and states. Its connection to state discrimination and even Fisher metic are most suggestive. All results here can equivalently be derived from this form of UP.

Pairwise uncertainty postulate applies also to multiple measurements.   The exact chained-Bell bound already follows from UP for adjacent measurement pairs, without assuming a common quantum model for all setting. One possible generalization to true multi-observable UP is via the Gram formulism. This is similar to the NPA approach, only that we are dealing local UR with some unobserved terms having specific properties such as state independent. Another challenge is posed by
multipartite systems. Principles based only on bipartite information concepts cannot single out all multipartite quantum correlations~\cite{Gallego2011}. Identifying the additional operational principles remains an open problem.

\paragraph{Acknowledgments.---} Support from Quantum Science and Technology--National Science and Technology Major Project (2021ZD0300804) is acknowledged.
The author conceived the uncertainty-based approach, developed its physical
and geometric interpretation, directed the analytical and computational
investigation, and revised the manuscript.
 OpenAI's Codex assist with mathematical exploration,
literature searches, computational, figures
and manuscript revision. The author directed this use, checked all the results, and takes full
responsibility for the scientific content and final manuscript.

\clearpage
\onecolumngrid
\appendix
\setcounter{secnumdepth}{3}
\setcounter{equation}{0}
\setcounter{figure}{0}
\setcounter{theorem}{0}
\setcounter{lemma}{0}
\setcounter{corollary}{0}
\setcounter{definition}{0}
\renewcommand{\theequation}{\thesection.\arabic{equation}}
\renewcommand{\thefigure}{S\arabic{figure}}
\renewcommand{\theHfigure}{S\arabic{figure}}
\renewcommand{\thetheorem}{S\arabic{theorem}}
\providecommand{\theHtheorem}{}
\renewcommand{\theHtheorem}{supp.\arabic{theorem}}
\renewcommand{\thelemma}{S\arabic{lemma}}
\renewcommand{\thecorollary}{S\arabic{corollary}}
\renewcommand{\thedefinition}{S\arabic{definition}}
\makeatletter
\@removefromreset{equation}{section}
\makeatother

\section{A toy model base on an uncertainty principle}
\label{sec:notation}
\label{sec:up-overlap}

Consider a system with allowed states $\mS$ and binary measurements $\mM$. We identify measurements that give the same statistics on every allowed state. Reversing the outcome labels of $X$ defines $\bar X$ by $p_S(\pm|\bar X)=p_S(\mp|X)$. For two measurements $X,Y$ on identically prepared copies of $S$, the classical fidelity and Bures angle are well-known
\begin{equation}
 F_S(X,Y)=\sum_{\pm}\sqrt{p_S(\pm|X)p_S(\pm|Y)},
 \qquad
 \mathcal A_S(X,Y)=\arccos F_S(X,Y)\in \left[0,\frac\pi2\right].
 \label{eq:fp-fidelity-angle}
\end{equation}
 Their definition requires only the outcome distributions.  The measured probabilities are the primary data of this device. We call the system a \h-bit if the primary data obeys the uncertainty postulate
\begin{equation}
 \mathcal A_S(X,Y)+\mathcal A_T(\bar X,Y)\le\frac\pi2
 \quad(S,T\in\mS,\ X,Y\in\mM).
 \label{eq:up-angle}
\end{equation}
UP applies to each fixed pair of measurements across the allowed states. Primary data from different devices may subsequently be mixed classically and for these mixtures we do not assume UP.
For angles restricted in this range, $\alpha+\beta\le\pi/2$ if and only if
$\cos^2\alpha\ge\cos^2\left(\frac\pi2-\beta\right)=\sin^2\beta=1-\cos^2\beta$ so that we have equivalently a fidelity form
\begin{equation}
 F_S(X,Y)^2+F_T(\bar X,Y)^2\ge1.
 \label{eq:up-fidelity}
\end{equation}
\paragraph{State-independent overlap. ---} We denote by $\langle X\rangle_S=p_S(+|X)-p_S(-|X)$ the average of measurement $X$ on state $S$, by $\delta_SX=\sqrt{1-\langle X\rangle_S^2}$ the standard variation, and for a fixed pair of measurements $X,Y$ we  define
\begin{equation}
g_\pm [S]=\langle X\rangle_S\langle Y\rangle_S\pm\delta_SX\delta_SY.
\end{equation}
  Direct expansion of fidelity gives
\begin{equation}
 \begin{gathered}
 F_S(X,Y)^2=\frac{1+g_+ [S]}{2},\qquad
 F_T(\bar X,Y)^2=\frac{1-g_- [T]}{2} \end{gathered}
 \label{eq:fp-endpoint-slack}
\end{equation}
so that the UP is equivalent to
\begin{equation}
 g_- [T]\le g_+ [S]\quad \hbox{for all }S,T,
 \label{eq:single-up-interval-intersection}
\end{equation}
from which it infers the existence of a state-independent overlap, for the the given measurement pair,
\begin{equation}
z\in\bigcap_S[g_-[S],g_+[S]]=[
 \sup_Tg_- [T],\inf_Sg_+ [S]].
 \end{equation}
 By a saturation of UP we mean for a fixed pair of measurements, it holds $g_+[S]=g_-[T]$, or Eq.(\ref{eq:up-angle},\ref{eq:up-fidelity}), for some ordered state pair $S,T$. In this case the overlap $z$ is uniquely determined.
For each state $S$, UP gives
\begin{equation}
 g_-[S]\le z\le g_+[S]\quad\Longleftrightarrow\quad
 \bigl|z-\langle X\rangle_S\langle Y\rangle_S\bigr|
 \le\delta_SX\delta_SY.
\end{equation}
Squaring gives the single-state ellipse uncertainty relation (UR)
\begin{equation}
 \langle X\rangle_S^2+\langle Y\rangle_S^2
 -2z\langle X\rangle_S\langle Y\rangle_S\le1-z^2.
 \label{eq:ellipse}
\end{equation}
Conversely, if all states obey the ellipse UR above for the same $z$, the triangle inequality gives
\begin{equation}
 \begin{aligned}
 \bigl|\langle X\rangle_T\langle Y\rangle_T-\langle X\rangle_S\langle Y\rangle_S\bigr|
 \le\bigl|z-\langle X\rangle_T\langle Y\rangle_T\bigr|
     +\bigl|\langle X\rangle_S\langle Y\rangle_S-z\bigr|\le \delta_SX\delta_SY+\delta_TX\delta_TY,
 \end{aligned}
\end{equation}
which implies Eq.~\eqref{eq:single-up-interval-intersection}. Completing the square in Eq.~\eqref{eq:ellipse} also gives
\begin{equation}
 \bigl|\langle Y\rangle_S-z\langle X\rangle_S\bigr|
 \le\sqrt{1-z^2}\sqrt{1-\langle X\rangle_S^2}.
 \label{eq:single-up-deviation}
\end{equation}
 If $X$ is certain in a state $S$ with $\langle X\rangle_S=A\in\{\pm1\}$, then $\langle Y\rangle_S=Az$.
For $|z|<1$, the matrix in Eq.~\eqref{eq:letter-ellipse-ur} is $T_z=\bigl(\begin{smallmatrix}1&z\\z&1\end{smallmatrix}\bigr)$. At $z=\pm1$ the relation $\langle Y\rangle_S=z\langle X\rangle_S$ holds in every state $S$, so $Y=X$ or $Y=\bar X$, respectively. Including the collapsed segment, the uncertainty slack reads
\[
 \Delta[\langle X\rangle_S,\langle Y\rangle_S,z]:=
 \begin{cases}
  1-\dfrac{\langle X\rangle_S^2+\langle Y\rangle_S^2-2z\langle X\rangle_S\langle Y\rangle_S}{1-z^2},
      & |z|<1,\\[4pt]
  1-\langle X\rangle_S^2, & z=\pm1,\quad \langle Y\rangle_S=z\langle X\rangle_S.
 \end{cases}
\]

\paragraph{NDWU.---} For the sequential interpretation, suppose that measuring $X$ with outcome $A$ prepares an allowed state in which $X$ has the same definite outcome. A subsequent measurement of $Y$ then gives $p_{A|X}(B|Y)=(1+ABz)/2$. For an initial state $S$, the statistical distance between the direct and sequential $Y$ distributions is
\begin{equation}
D_{X\to Y}:=\sum_{B=\pm}\left|p_S(B|Y)-\sum_{A=\pm}p_S(A|X)p_{A|X}(B|Y)\right|=|\langle Y\rangle_S-z\langle X\rangle_S|
\end{equation}
By Eq.~\eqref{eq:single-up-deviation} this disturbance is bounded by $\sqrt{1-z^2}\sqrt{1-\langle X\rangle_S^2}$. It vanishes when $X$ is certain, as required by the principle of No-Disturbance-Without-Uncertainty (NDWU)~\cite{NDWU2019}.

\paragraph{UP in terms of operational state distinguishability. ---} UP also admits a formulation with states and measurements interchanged. In the present binary model, states are represented by admissible probability assignments to the allowed measurements.  For states $S,T\in\mS$, define their operational Bures-angle distinguishability over the allowed measurements~\cite{FuchsCaves1996}
\begin{equation}
 D(S,T)=\sup_{X\in\mM}D_X(S,T),\quad  D_X(S,T)=\arccos F_X(S,T),
 \label{eq:single-up-state-distance}
\end{equation}
where $F_X(S,T)=\sum_{\pm}
                \sqrt{p_S(\pm|X)p_T(\pm|X)}$ denotes the fidelity between two state on the $X$-measurement data,
our uncertainty postulate can be equivalently formulated as
\begin{equation}
 D(S,T)+D(S,\bar T)\le\frac\pi2
 \quad\hbox{for all }S,T\in\mS^\pm.
 \label{eq:single-up-flipped-distance}
\end{equation}
Here we have by $\bar T$ the flipped state of $T$ in which $p_{\bar T}(\pm|X)=p_T(\mp|X)$ for every allowed binary measurement $X$. The fidelity formulation becomes equivalent for each fixed $S,T,X,Y$ when each inequality is paired with its flipped counterpart,
\begin{equation}
 \left\{\begin{aligned}
 F_X(S,T)^2+F_Y(S,\bar T)^2&\ge1,\\
 F_X(S,\bar T)^2+F_Y(S,T)^2&\ge1
 \end{aligned}\right\}
 \quad\Longleftrightarrow\quad
 \left\{\begin{aligned}
 F_S(X,Y)^2+F_T(\bar X,Y)^2&\ge1,\\
 F_S(\bar X,Y)^2+F_T(X,Y)^2&\ge1.
 \end{aligned}\right\}
 \label{eq:single-up-paired-fidelity}
\end{equation}
The second measurement inequality is the first with $S,T$ exchanged, and the second state inequality is the first with $X,Y$ exchanged. Both are already included when UP is imposed on all ordered pairs.

For a direct verification, write $(a,b,c,d)=(\langle X\rangle_S,\langle Y\rangle_S,\langle X\rangle_T,\langle Y\rangle_T)$ and $r_t=\sqrt{1-t^2}$. The measurement pair in Eq.~\eqref{eq:single-up-paired-fidelity} is equivalent to $|ab-cd|\le r_ar_b+r_cr_d$, while the state pair is equivalent to $|ac-bd|\le r_ar_c+r_br_d$. Squaring is reversible because both sides of each inequality are nonnegative. Direct expansion reduces both to the same symmetric condition,
\[
 a^2+b^2+c^2+d^2
 \le2\left[1+abcd+
 \sqrt{(1-a^2)(1-b^2)(1-c^2)(1-d^2)}\right].
\]
The paired equivalence therefore gives $D_X(S,T)+D_Y(S,\bar T)\le\pi/2$ for all allowed $X,Y$. Taking their independent suprema yields
\begin{equation}
 D(S,T)+D(S,\bar T)
 =\sup_{X,Y\in\mM}
 \bigl[D_X(S,T)+D_Y(S,\bar T)\bigr]
 \le\frac\pi2.
 \label{eq:single-up-independent-suprema}
\end{equation}
Neither supremum needs to be attained. Conversely, the distance bound implies every state-fidelity inequality in Eq.~\eqref{eq:single-up-paired-fidelity}, and hence the original UP.

\newpage
\section{Bipartite \h-bits behaviors}\label{sec:bipartite-scenario}
\setcounter{equation}{0}

\subsection{Cross representation of bipartite behaviors}

\newcommand{\chshCrossOverlap}{.34}
\pgfmathsetmacro{\rigz}{cos(75)}
\newcommand{\drawRigidityCross}[2][]{\drawUPellipse{\rigz}
 \draw[black!35,densely dashed,line width=.45pt,#1]
   (1,\rigz)--(-1,{-\rigz}) (\rigz,1)--({-\rigz},-1);
 \drawCHSHcrossAxes
 \foreach \ang in {90,195,270,375}
  \fill[black!55] ({cos(\ang-15)},{sin(\ang)}) circle[radius=1pt];
 \coordinate (rigpzero) at ({cos(105)},{sin(120)});
 \coordinate (rigmzero) at ({cos(315)},{sin(330)});
 \coordinate (rigpone) at ({cos(45)},{sin(60)});
 \coordinate (rigmone) at
     ({cos(#2-15)},{sin(#2)});
 \path[name path=UPbluechord]
     (rigmzero)--(rigpzero);
 \path[name path=UPorangechord]
     (rigmone)--(rigpone);
 \path[name intersections={of=UPbluechord and UPorangechord,
                           by=rigavg}];
 \draw[UPblue!65,line width=.9pt]
     (rigmzero)--(rigpzero);
 \draw[UPorange!65,line width=.9pt]
     (rigmone)--(rigpone);
 \foreach \p in {rigpzero,rigmzero}
     \fill[UPblue] (\p) circle[radius=1.7pt];
 \foreach \p in {rigpone,rigmone}
     \fill[UPorange] (\p) circle[radius=1.7pt];
 \fill[black] (rigavg) circle[radius=1.7pt];
}

\newcommand{\drawLabelledCHSHcross}[1][-3pt]{\pgfmathsetmacro{\chshangle}{acos(\chshCrossOverlap)}
 \foreach \pt/\ang in {bluezero/37,blueone/207,orangezero/96,orangeone/285}
  \coordinate (\pt) at ({cos(\ang)},{cos(\ang-\chshangle)});
 \draw[black!50,densely dotted,line width=.55pt] (-1,1)--(1,-1);
 \draw[UPblue,line width=1.05pt,name path=soneblue] (blueone)--(bluezero);
 \draw[UPorange,dash pattern=on 3pt off 2pt,line width=.95pt,name path=soneorange]
   (orangeone)--(orangezero);
 \path[name intersections={of=soneblue and soneorange,by=soneaverage}];
 \fill (soneaverage) circle[radius=1.7pt];
 \foreach \col/\first/\second in {UPblue/bluezero/blueone,UPorange/orangezero/orangeone}
 {
  \fill[\col] (\first) circle[radius=2pt];
  \draw[\col,fill=white,line width=.8pt] (\second) circle[radius=2pt];
 }
 \node[text=UPblue,anchor=east,xshift=-3pt] at (bluezero)
   {$z_P\mid y_P$};
 \node[text=UPblue,anchor=west,xshift=3pt,yshift=-3pt] at (blueone)
   {$\bar z_P\mid y_P$};
 \node[text=UPorange,anchor=east,xshift=-3pt,yshift=3pt] at (orangezero)
   {$\overline{x_P\oplus z_P}\mid\bar y_P$};
 \node[text=UPorange,anchor=west,xshift=3pt,yshift=#1] at (orangeone)
   {$x_P\oplus z_P\mid\bar y_P$};
 \foreach \point/\side/\bits in
   {{(1,\chshCrossOverlap)}/west/{(0,0)},{(-1,-\chshCrossOverlap)}/east/{(0,1)},
    {(-\chshCrossOverlap,-1)}/north/{(1,1)}}
 {
  \draw[black!55,fill=white,line width=.5pt] \point ++(0,1.75pt)
    --++(1.75pt,-1.75pt)--++(-1.75pt,-1.75pt)--++(-1.75pt,1.75pt)--cycle;
  \node[text=black!65,anchor=\side,inner sep=3pt] at \point {$\bits$};
 }
 \fill (\chshCrossOverlap,1) ++(0,2.2pt)
   --++(2.2pt,-2.2pt)--++(-2.2pt,-2.2pt)--++(-2.2pt,2.2pt)--cycle;
 \node[anchor=south,inner sep=3pt] at (\chshCrossOverlap,1) {$\boldsymbol{(1,0)}$};
}

In the $(2,2,2)$ Bell scenario, Alice and Bob perform two binary local measurements labelled with $x,y\in\{0,1\}$ with outcomes labeled with $a,b\in\{0,1\}$. Write $\epsilon_c=(-1)^c$ for their signed values. A behavior $P$ is a collection of joint probability distributions $\{\{p(ab|xy)\}_{ab}\}_{x,y}$. For a no-signaling behavior, each observer's marginal, e.g.,
\begin{align}
 p_{\rm B}(b|y)&=\sum_a p(ab|xy)=\frac{1+(-1)^b \langle B_y\rangle}{2},
 \end{align}
is independent of the other observer's choice of measurement, e.g., $x$. Hence, the joint probability has a no-signaling expansion
\begin{equation}
 p(ab|xy)=\frac{1+(-1)^a \langle A_x\rangle+(-1)^b\langle B_y\rangle+(-1)^{a+b}\langle A_xB_y\rangle}4,
 \label{eq:probabilities}
\end{equation}
where $\langle A_x\rangle$ and $\langle B_y\rangle$ are the marginal averages  and $\langle A_xB_y\rangle$ is their correlations.
By steering, e.g., Bob steer Alice, each event $b|y$ of positive weight $p_{\rm B}(b|y)$, all the local measurement statistics from Alice is characterized by conditional averages 
\begin{equation}
  \langle A_x\rangle_{b|y}=\sum_a (-1)^a\,p_{b|y}(a|x)
 =\frac{\langle A_x\rangle+(-1)^b \langle A_xB_y\rangle}{1+(-1)^b \langle B_y\rangle},\quad p_{b|y}(a|x)=\frac{p(ab|xy)}{p_B(b|y)}
 \label{condA}
\end{equation}
Zero-weight events are omitted from the sum.
Their unconditional averages 
$
 \langle A_x\rangle
 =\sum_{b}p_{\rm B}(b|y) \langle A_x\rangle_{b|y}
$
is independent of Bob's setting $y$, by no-signaling. 

From Alice's perspective, a bipartite behavior can be encoded in her local data: two ensembles of conditional states with conditional averages $\langle\bA\rangle_{b|y}=(\langle A_0\rangle_{b|y},\langle A_1\rangle_{b|y})$ for her two local measurements. By plotting these data in the plane with averages of those two measurements as coordinates, Alice can represent a behavior with a cross with two arms connecting two conditional averages obtained in the same setting, as in Fig.~S1(a). In general, these two arms are intersecting, due to no-signaling, at a unique point $\langle\bA\rangle=(\langle A_0\rangle,\langle A_1\rangle)$ representing the unconditional average. In a quantum realization, Bob's two settings prepare two ensembles of Alice's reduced state~\cite{Skrzypczyk2014,CopeOsborne2022}. Its two measured averages give the common center of the cross.  

\begin{figure}[h]
\centering
\begin{tikzpicture}[x=2.10cm,y=2.10cm,font=\small,inner sep=2pt,every node/.append style={scale=.90}]
 \def\panelspacing{2.65}
 \foreach \offset/\panel in {0/a,\panelspacing/b}
 {
  \begin{scope}[shift={(\offset,0)},font=\scriptsize]
   \drawUPellipse{\rigz}
   \node[anchor=south west,inner sep=0pt,font=\small] at (-1,1.12) {(\panel)};
   \drawCHSHcrossAxes
  \end{scope}
 }
 \coordinate (centre) at (.04,-.08);
 \coordinate (yb) at (.36,.72);
 \coordinate (yc) at (-.16,-.58);
 \coordinate (tb) at (.58,-.44);
 \coordinate (tc) at (-.68,.40);
 \draw[UPorange,dash pattern=on 3pt off 2pt,line width=.95pt] (tb)--(tc);
 \draw[UPblue,line width=1.05pt] (yc)--(yb);
 \path[font=\scriptsize,text=UPblue,inner xsep=1pt,inner ysep=.7pt] (yc)--(centre)
   node[pos=1,sloped,anchor=south east,xshift=-3.5pt,yshift=3pt] {$p_{\rm B}(b|y)$}
   node[pos=1,sloped,anchor=south,xshift=-1pt,yshift=3pt] {$:$}
   --(yb)
   node[pos=0,sloped,anchor=south west,xshift=4pt,yshift=3pt] {$p_{\rm B}(\bar b|y)$};
 \foreach \pt in {yb,yc} \fill[UPblue] (\pt) circle[radius=1.8pt];
 \foreach \pt in {tb,tc} \fill[UPorange] (\pt) circle[radius=1.8pt];
 \fill (centre) circle[radius=2pt];
 \node[anchor=west,xshift=5pt,yshift=1pt] at (centre) {$\langle \bA\rangle$};
 \node[UPblue,anchor=west,xshift=2pt,yshift=-2pt] at (yb)
   {$\langle \bA\rangle_{b|y}$};
 \node[UPblue,anchor=north west,xshift=1pt] at (yc)
   {$\langle \bA\rangle_{\bar b|y}$};
 \node[UPorange,anchor=north east,yshift=-1pt] at (tb)
   {$\langle \bA\rangle_{b|\bar y}$};
 \node[UPorange,anchor=south west,xshift=-2pt] at (tc)
   {$\langle \bA\rangle_{\bar b|\bar y}$};
 \begin{scope}[shift={(\panelspacing,0)},cm={0,1,1,0,(0,0)}]
  \begin{scope}[shift={(.13,.59)}]
   \draw[UPblue,line width=1.1pt] (-.63,-.126)--(.33,.066);
   \draw[UPorange,dash pattern=on 2.4pt off 1.7pt,line width=.9pt] (-.30,-.06)--(.67,.134);
   \foreach \colour/\solid/\open in {UPblue/.33/-.63,UPorange/.67/-.30}
   {
    \fill[\colour] (\solid,{.2*\solid}) circle[radius=1.7pt];
    \draw[\colour,fill=white,line width=.7pt] (\open,{.2*\open}) circle[radius=1.7pt];
   }
   \fill (0,0) circle[radius=1.4pt];
  \end{scope}
  \foreach \dx/\dy/\paired in {.20/.16/1,-.18/-.24/0}
  {
   \begin{scope}[shift={(\dx,\dy)}]
    \draw[UPorange,dash pattern=on 2.4pt off 1.7pt,line width=.9pt] (-.54,-.08)--(.54,.08);
    \draw[UPorange,fill=white,line width=.7pt] (-.54,-.08) circle[radius=1.7pt];
    \fill[UPorange] (.54,.08) circle[radius=1.7pt];
    \ifnum\paired=1
     \draw[UPblue,fill=white,line width=.75pt] (0,0) circle[radius=3.7pt];
    \fi
    \fill[UPblue] (0,0) circle[radius=2.3pt];
    \fill (0,0) circle[radius=1pt];
   \end{scope}
  }
  \begin{scope}[shift={(-.16,-.67)}]
   \draw[UPorange,fill=white,line width=.85pt] (0,0) circle[radius=4.1pt];
   \draw[UPblue,line width=.85pt] (0,0) circle[radius=2.6pt];
   \fill (0,0) circle[radius=1.2pt];
  \end{scope}
 \end{scope}
 \begin{scope}[shift={({2*\panelspacing},0)},font=\scriptsize]
  \drawRigidityCross[draw=none]{220}
  \node[anchor=south west,inner sep=0pt,font=\small] at (-1,1.12) {(c)};
  \tikzset{font=\footnotesize}
  \node[UPblue,inner sep=1pt] at (-.31,.60)
     {$\langle \bA\rangle_{0|0}$};
  \node[UPblue,inner sep=1pt] at (.48,-.47)
     {$\langle \bA\rangle_{1|0}$};
  \node[UPorange,xshift=3pt,inner sep=1pt] at (.68,.61)
     {$\langle \bA\rangle_{0|1}$};
  \node[UPorange,anchor=north west,xshift=8pt,yshift=2pt,inner sep=1pt] at (rigmone)
     {$\langle \bA\rangle_{1|1}$};
  \node[anchor=north,yshift=-8pt,inner sep=1pt]
     at (rigavg) {$\langle \bA\rangle$};
 \end{scope}
\end{tikzpicture}
\caption{Alice's cross representation of bipartite behaviors. (a) A generic cross with correspondence with bipartite behavior via conditonals. (b) Four cases of degenerate crosses are local. (c) a saturated cross satisfying the UP-saturation pattern.}
\label{fig:cross-behavior-correspondence}
\end{figure}
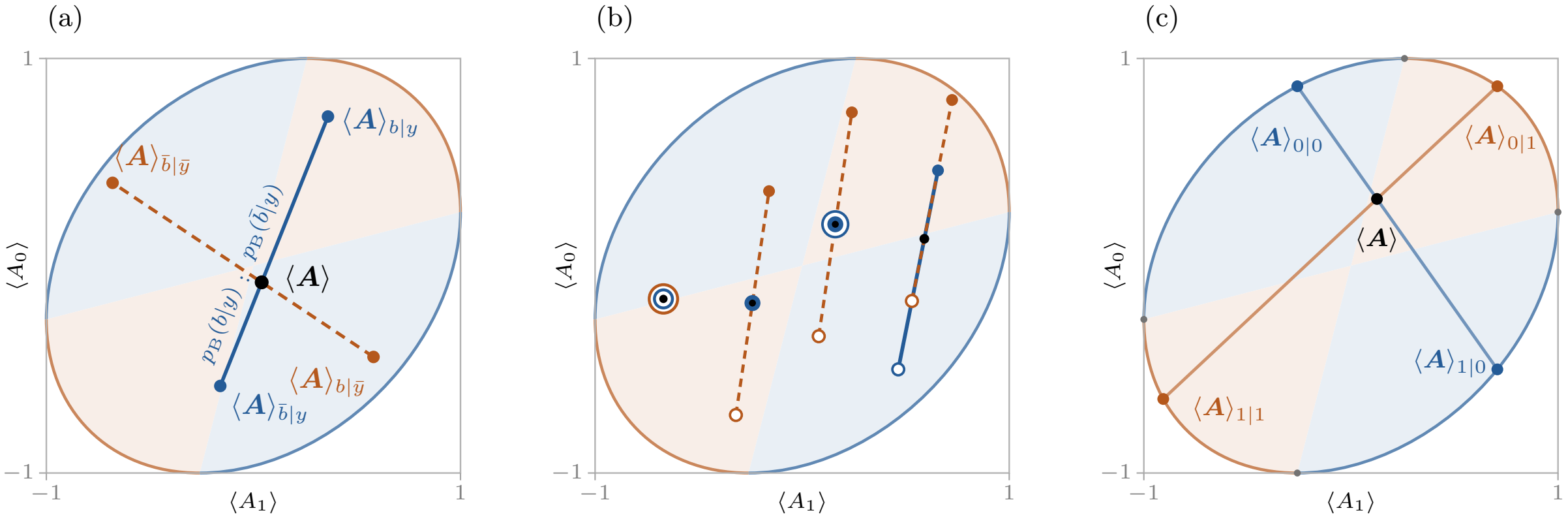

There are four types of degenerate crosses as shown in Fig.~\ref{fig:cross-behavior-correspondence}(b), for which we shall separately include additional information missed in the configuration.
(i) If both arms have positive length aligned in the same line so that their intersection are not unique, i.e., the center is missing, we mark the common centre $\langle\bA\rangle$ at some point within the overlap, each representing a different cross. (ii)--(iii) If exactly one arm collapses so that the center is missing probabilities of corresponding events are missing, we record their ratio $p_{\rm B}(0|y)\mathbin{:}p_{\rm B}(1|y)$ around the center. In (ii) both weights are positive and both endpoints coincide at the centre. In (iii) the ratio is $1\mathbin{:}0$ or $0\mathbin{:}1$. 
(iv) If both arms collapse, every positive-weight endpoint equals the centre, so $p(ab|xy)=p_{\rm A}(a|x)p_{\rm B}(b|y)$. Conversely, every product behavior gives a one-point cross. The point can lie anywhere in the square and fixes Alice's marginals. Bob's labelled probability ratio is specified separately for each setting and may include a zero weight. The largest cross has four corners as endpoints, which corresponds to the PR box. In general we have the following cross-behavior correspondence.

\begin{lemma}[Cross-behavior correspondence]
\label{lem:cross-bijection}
No-signaling $(2,2,2)$ behaviors are in one-to-one correspondence with labelled crosses in $[-1,1]^2$ 
via mapping
\begin{equation}
p(ab|xy)=p_{\rm B}(b|y)\frac{1+(-1)^a\langle A_x\rangle_{b|y}}2.
\label{xbcor}
\end{equation}
For $p_{\rm B}(b|y)=0$, set $p(ab|xy)=0$ for both Alice outcomes and assign no conditional endpoint.
\end{lemma}

\begin{proof}  Given a no-signaling behavior $\{p(ab|xy)\}$, we define four endpoints $\{\langle\bA\rangle_{b|y}=(\langle A_0\rangle_{b|y},\langle A_1\rangle_{b|y})\}$ of the cross by Eq. (\ref{condA}) on Alice's average square. We draw two arms for two settings connecting two outcomes of each setting and in general 
they intersect at the center 
$
 \sum_b p_{\rm B}(b|y)\langle\bA\rangle_{b|y}
 =\langle\bA\rangle 
$ independent of $y$ due to no-signaling for positive weight $p_{\rm B}(b|y)>0$. If the corresponding two arms are parallel, we have only to mark a center $\langle\bA\rangle$ within the overlap. If two endpoints coincides, we have to mark the center  $\langle\bA\rangle$ and label the corresponding probability ratio for the missing arm. This includes also one forbidden event $p_B(b|y)=0$. If two arms collapse we obtain a point, which is corresponding to a product behavior. If it is deterministic, we obtain a corner.

 Given a generic cross with four endpoints $\{\langle \bA\rangle_{b|y}\}$ with two arms intersecting uniquely at the center $\langle \bA\rangle$, we build a collection of probability distributions via Eq. (\ref{xbcor}) with
\begin{equation}
  p_{\rm B}(b|y)=
 \frac{\|\langle\bA\rangle_{\bar b|y}-\langle\bA\rangle\|}
      {\|\langle\bA\rangle_{0|y}-\langle\bA\rangle_{1|y}\|},
 \label{eq:cross-probability-table}
\end{equation}
with $\bar b=1-b$ from the geometry of the cross. For degenerate crosses this probability can be read off directly from the information provided separately.
First, $\{p_B(b|y)\}$ is a probability distribution because the centre lies between the two endpoints of each arm of positive length and the recorded ratios fix the weights on each collapsed arm. Second, as the endpoints lie in the average square, the reconstructed probabilities above are nonnegative. Summing over $a$ gives $p_{\rm B}(b|y)$ independent of $x$, and summing over $b$ gives $(1+(-1)^a\langle A_x\rangle)/2=p_A(a|x)$ independent of $y$, which
 proves no-signaling. 
\end{proof}

For $p_{\rm B}(b|y)>0$, Eq.~\eqref{xbcor} gives $p(ab|xy)=0$ exactly when the endpoint $\langle\bA\rangle_{b|y}$ lies on the side $\langle A_x\rangle_{b|y}=(-1)^{a+1}$ of Alice's square. Chen \emph{et al.} classified the possible patterns of these zeros for nonlocal quantum behaviors on the no-signaling boundary, up to relabeling~\cite{Chen2023}.

For each positive-weight event $b|y$, Bob steers Alice to a state with conditional averages $\langle\bA\rangle_{b|y}$. Alice's UP requires a common overlap $z$ such that
\begin{equation}
g_-[b'|y']\le z\le g_+[b|y],\quad g_\pm[b|y]=
 \langle A_0\rangle_{b|y} \langle A_1\rangle_{b|y}
 \pm\sqrt{(1- \langle A_0\rangle_{b|y}^2)(1- \langle A_1\rangle_{b|y}^2)}
 \label{eq:zero-extremality-data}
\end{equation}
for all positive-weight events $b|y$ and $b'|y'$. Equivalently, every such endpoint satisfies
\begin{equation}
 \langle A_0\rangle_{b|y}^2+\langle A_1\rangle_{b|y}^2-2z \langle A_0\rangle_{b|y}\langle A_1\rangle_{b|y}\le1-z^2.
\end{equation}
A weighted cross satisfying this condition belongs to $\mathcal H_{\rm A}$. For $|z|<1$ its active endpoints lie in the corresponding elliptical disk, and for $z=\pm1$ they lie on the collapsed segment. Bob's test defines $\mathcal H_{\rm B}$ by exchanging the parties and allowing a separate overlap $z_{\rm B}$. A primary bipartite behavior satisfies both tests, so $\mH_{222}=\mathcal H_{\rm A}\cap\mathcal H_{\rm B}$. Classical mixtures of primary behaviors form $\conv\mH_{222}$.
For $|z|<1$, Alice's cross saturates the single-state UR at every active endpoint precisely when they all lie on the boundary ellipse. Figure~\ref{fig:cross-behavior-correspondence}(c) shows a generic example. In a generic boundary cross the four endpoints alternate by Bob's setting, and the two arms meet at $\langle\bA\rangle$ in the interior of both.

\subsection{Local crosses}
\label{sec:cross-locality}
\label{sec:bipartite-locality}

A cross is defined to be local if  its corresponding behavior is local.
In the $(2,2,2)$ Bell scenario, a no-signaling behavior is local if and only if it satisfies the eight CHSH inequalities~\cite{Fine1982}
\begin{equation}
S_{x_*y_*z_*}:= \sum_{x,y}(-1)^{(x+x_*)(y+y_*)+z_*}\langle A_xB_y\rangle\le2
 \label{eq:cross-local-chsh}
\end{equation}
with $x_*,y_*,z_*\in \{0,1\}$.
A nonlocal behavior violates exactly one of these inequalities. Indeed, two distinct CHSH sign arrays differ in two or four places. Their scores therefore sum to at most four, since at most two terms survive and $|\langle A_xB_y\rangle|\le1$. We denote the labels of the violated inequality by $(x_P,y_P,z_P)$ and put $\bar y_P=1-y_P$.

\begin{lemma}[Locality of a weighted cross]
\label{lem:cross-locality}
The cross is local if and only if
\begin{equation}\label{eq:cross-local-projection-bound}
 \max\{L_0^+,L_1^+\}+\max\{L_0^-,L_1^-\}\le2
\end{equation}
where
\begin{equation}
L_y^\pm=\sum_{b:\,p_{\rm B}(b|y)>0}p_{\rm B}(b|y)
 \bigl|\langle A_0\rangle_{b|y}\pm\langle A_1\rangle_{b|y}\bigr|.
\end{equation}
\end{lemma}
\begin{proof}
 The signed contributions of outcomes $0,1$ in $L_y^\pm$ have sum $\langle A_0\rangle\pm\langle A_1\rangle$ and difference $C_y^\pm=\langle A_0B_y\rangle\pm\langle A_1B_y\rangle$, including at zero weight. As a result
$
 L_y^\pm=\max\!\left\{
 |\langle A_0\rangle\pm\langle A_1\rangle|,\ |C_y^\pm|
 \right\}.
$
Thus $|C_y^\pm|\le L_y^\pm$ so that condition Eq.~\eqref{eq:cross-local-projection-bound} implies $
 |C_0^\pm|+|C_1^\mp|\le2$, which are exactly those eight CHSH inequalities. 

At each active endpoint the two absolute projections sum to $2\max_x|\langle A_x\rangle_{b|y}|\le2$, so $L_y^++L_y^-\le2$ on either arm. This proves the bound whenever both maxima come from the same arm. If one maximum is a marginal term, it is bounded by the corresponding projection on either arm, and the same argument applies. The only remaining bounds are ensured by CHSH inequalities.
\end{proof}

For collinear endpoints, consider the segment between the two outermost active endpoints. Each absolute diagonal projection is convex along the segment, so it lies below the linear interpolation of its values at the two ends. Averaging this interpolation on either arm gives its value at the common centre $\langle\bA\rangle$. The two interpolations sum to at most two at each end and hence also at the centre. This proves Eq.~\eqref{eq:cross-local-projection-bound}. If the segment is a single point, the same bound holds at that point. This collinearity argument covers all four degenerate crosses in Fig.~\ref{fig:cross-behavior-correspondence}(b), showing that they are all local. A collapsed arm contributes only the centre, including when one Bob outcome has zero weight. A deterministic Alice setting puts every active endpoint on one edge of the square. Thus a nonlocal behavior has $|\langle A_x\rangle|<1$ and $|\langle B_y\rangle|<1$ for both settings.

Nonlocal primary behavior has positive Bob weights and a noncollinear cross by Lemma~\ref{lem:cross-locality}. Hence $|z|<1$. Each of the contacts $\pm(1,z)$ and $\pm(z,1)$ then has exactly one coordinate of absolute value one, so each event $b|y$ accounts for at most one zero. Four zeros would put all four endpoints at contacts, e.g., $\langle \bA\rangle_{b|0}=(-1)^b (1,z)$ and $\langle \bA\rangle_{b|1}=(-1)^b(z,1)$ 
so that $L_y^\pm=1\pm z$ on both arms. The two maxima would sum to two, making the cross local by Lemma~\ref{lem:cross-locality}. Hence for nonlocal cross at least one endpoint is regular, i.e., for some event it holds
 $|\langle A_0\rangle_{b|y}|<1,|\langle A_1\rangle_{b|y}|<1$.

\subsection{Mixing rule for crosses and extreme crosses}
\label{sec:cross-mixing}

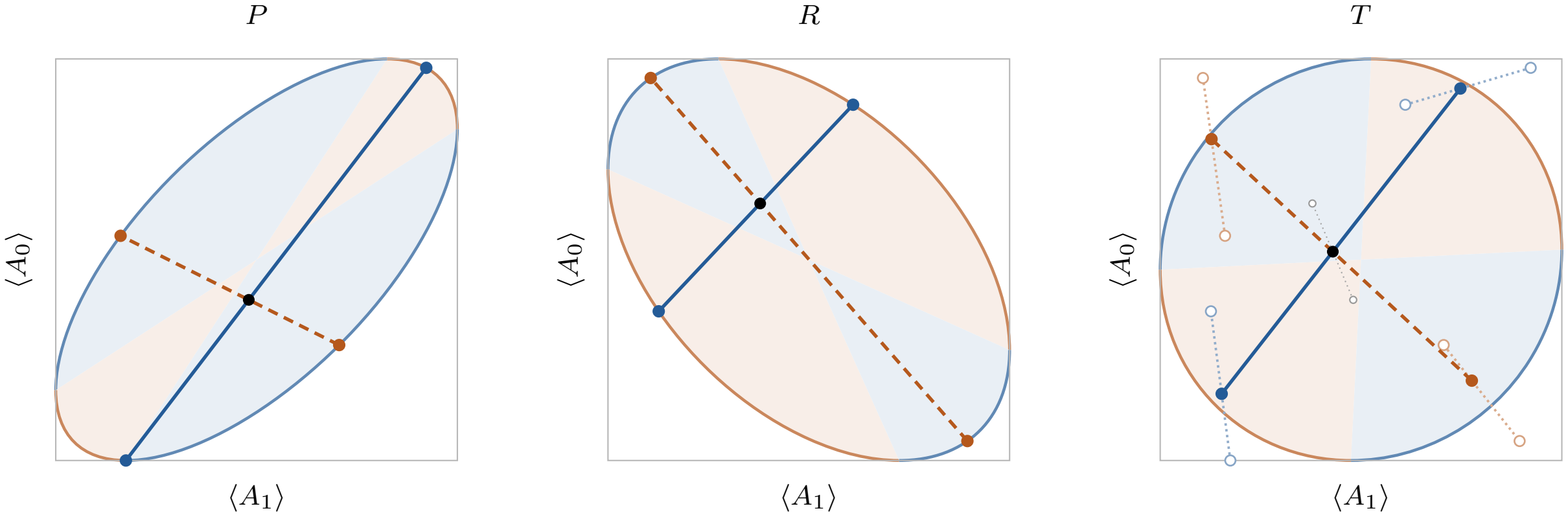
\begin{figure}[!h]
\centering
\begin{tikzpicture}[x=2.05cm,y=2.05cm,font=\footnotesize]
 \foreach \shift/\worldz/\heading in {0/0.65/P,2.75/-0.45/R,5.5/0.05/T}
 {
  \begin{scope}[shift={(\shift,0)}]
   \drawUPellipse{\worldz}
   \draw[black!28,thin] (-1,-1) rectangle (1,1);
   \node at (0,1.22) {$\heading$};
   \node[anchor=north] at (0,-1.06) {$\langle A_1\rangle$};
   \node[rotate=90,anchor=south] at (-1.06,0) {$\langle A_0\rangle$};
  \end{scope}
 }
 \foreach \name/\xx/\yy in
  {p00/0.955604460692/0.845059438014,
   p10/-0.999999587666/-0.650689837454,
   p01/-0.425096002246/0.411540731175,
   p11/0.119056332813/-0.677142560049,
   r00/0.771775549449/0.220573430996,
   r10/-0.257045769729/-0.747351511758,
   r01/-0.903156772017/0.789807436223,
   r11/0.904983383370/-0.787178764496,
   t00/0.852542729910/0.494947976779,
   t10/-0.667765469650/-0.693915008835,
   t01/-0.602396505573/0.551830170170,
   t11/0.600577747722/-0.744559489927}
 {
  \coordinate (\name) at (\yy,\xx);
 }
 \foreach \event/\col in {00/UPblue,10/UPblue,01/UPorange,11/UPorange}
 {
  \draw[\col!50,densely dotted,line width=0.7pt]
    ($(p\event)+(5.5,0)$)--($(r\event)+(5.5,0)$);
  \draw[\col!55,fill=white,line width=0.5pt]
    ($(p\event)+(5.5,0)$) circle[radius=1.5pt];
  \draw[\col!55,fill=white,line width=0.5pt]
    ($(r\event)+(5.5,0)$) circle[radius=1.5pt];
 }
 \coordinate (worldavgp) at (-0.038807895078,-0.2);
 \coordinate (worldavgr) at (-0.242093712147,0.28);
 \coordinate (worldavgt) at (-0.140450803613,0.04);
 \draw[black!35,densely dotted,thin]
   ($(worldavgp)+(5.5,0)$)--($(worldavgr)+(5.5,0)$);
 \foreach \name in {worldavgp,worldavgr}
   \draw[black!40,fill=white] ($(\name)+(5.5,0)$) circle[radius=1pt];
 \foreach \prefix/\shift/\avg in {p/0/worldavgp,r/2.75/worldavgr,t/5.5/worldavgt}
 {
  \draw[UPblue,line width=1pt]
     ($(\prefix00)+(\shift,0)$)--($(\prefix10)+(\shift,0)$);
  \draw[UPorange,dash pattern=on 3pt off 2pt,line width=1pt]
     ($(\prefix01)+(\shift,0)$)--($(\prefix11)+(\shift,0)$);
  \foreach \event/\col in {00/UPblue,10/UPblue,01/UPorange,11/UPorange}
    \fill[\col] ($(\prefix\event)+(\shift,0)$) circle[radius=1.8pt];
  \fill[black] ($(\avg)+(\shift,0)$) circle[radius=1.7pt];
 }
\end{tikzpicture}
\caption{Mixing two crosses.  In the panel for $T$, each colored dotted segment joins the endpoints of $P$ and $R$ for the same event. The filled point on that segment is the mixed endpoint and the black dot marks the mixed centre.}
\label{fig:cross-world-mixture}
\end{figure}

Let $P=\sum_j\lambda_jP_j$ be a mixture of no-signaling behaviors. For each event with $p_{\rm B}(b|y)>0$, its weight and endpoint satisfy
\begin{equation}
\langle\bA\rangle_{b|y}=\sum_j\gamma_{b|y}^j\langle\bA\rangle_{b|y}^j,\qquad
p_{\rm B}(b|y)=\sum_j\lambda_jp_{\rm B}^j(b|y),\qquad
\gamma_{b|y}^j=\frac{\lambda_jp_{\rm B}^j(b|y)}{p_{\rm B}(b|y)} .
\end{equation}
Only components with positive event weight contribute to the endpoint. The centre follows the original mixing weights,
\begin{equation}
\langle\bA\rangle=\sum_{b:\,p_{\rm B}(b|y)>0}p_{\rm B}(b|y)\langle\bA\rangle_{b|y}
=\sum_j\lambda_j\langle\bA\rangle^j .
\end{equation}
Figure~\ref{fig:cross-world-mixture} illustrates the mixing rule.
If the two inputs admit the same overlap $z$, every mixed endpoint remains in its convex uncertainty region. For components with different overlaps, the resulting mixed cross might not be a primary behavior for Alice, i.e., there might be no overlap. Consider the mixture $T=(P+R)/2$ with corresponding crosses given by
\begin{equation}
 \begingroup
 \setlength{\arraycolsep}{3pt}
 \begin{array}{c|cc}
 \multicolumn{3}{c}{P}\\
 b|y & p_{\rm B}(b|y) & \langle\bA\rangle_{b|y}\\ \hline
 0|0 & 4/5 & (3/5,1)\\
 1|0 & 1/5 & (-3/5,-1)\\
 0|1 & 1/2 & (1,3/5)\\
 1|1 & 1/2 & (-7/25,3/5)
 \end{array}
 \qquad
 \begin{array}{c|cc}
 \multicolumn{3}{c}{R}\\
 b|y & p_{\rm B}(b|y) & \langle\bA\rangle_{b|y}\\ \hline
 0|0 & 1/2 & (4/5,1)\\
 1|0 & 1/2 & (-4/5,-1)\\
 0|1 & 1/2 & (3/5,0)\\
 1|1 & 1/2 & (-3/5,0)
 \end{array}
 \qquad
 \begin{array}{c|cc}
 \multicolumn{3}{c}{T}\\
 b|y & p_{\rm B}(b|y) & \langle\bA\rangle_{b|y}\\ \hline
 0|0 & 13/20 & (44/65,1)\\
 1|0 & 7/20  & (-26/35,-1)\\
 0|1 & 1/2   & (4/5,3/10)\\
 1|1 & 1/2   & (-11/25,3/10)
 \end{array}
 \endgroup
 \label{eq:no-world-conditional-table}
\end{equation}
The inputs $P$ and $R$ admit Alice overlaps $3/5$ and $4/5$, respectively, and both admit Bob overlap $0$. Their mixture $T$ is nonlocal, with $S_{000}=58/25$. Its first two rows require $z=44/65$ and $z=26/35$, respectively, so $T$ has no common Alice overlap.

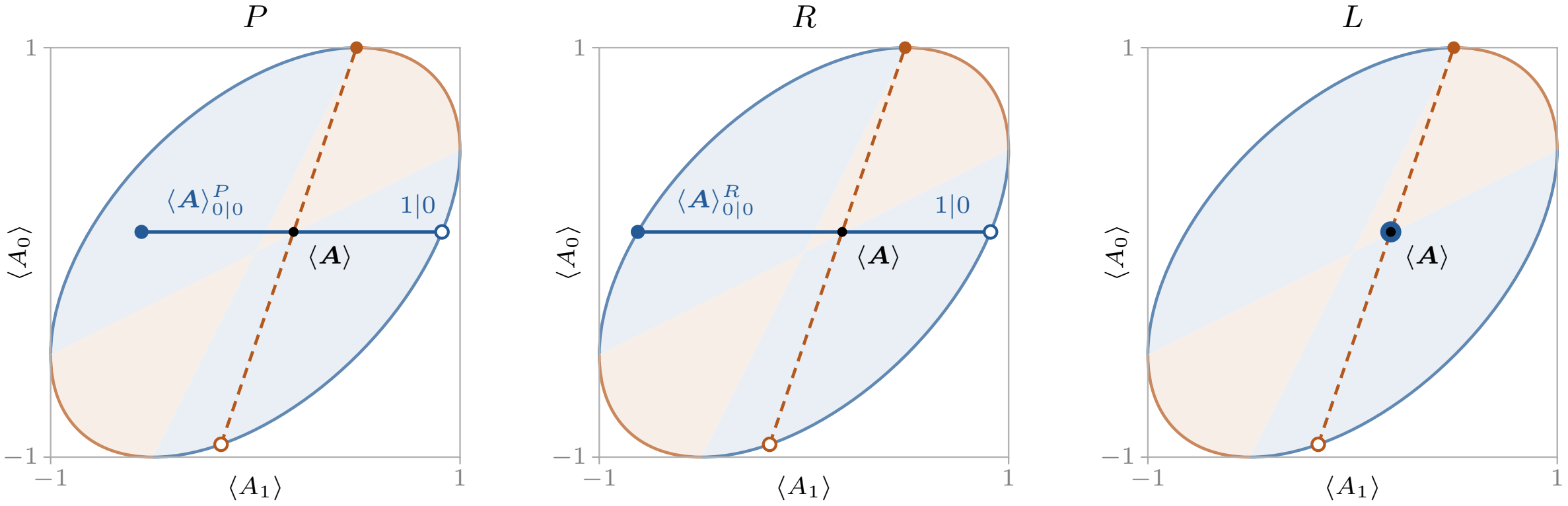
\begin{figure}[b]
\centering
\begin{tikzpicture}[x=2.05cm,y=2.05cm,font=\scriptsize,inner sep=1.5pt]
 \pgfmathsetmacro{\transferRoot}{sqrt(3)/2}
 \foreach \offset/\behavior/\hasarm/\transferHeight/\labelInset in
  {0/P/1/{-.7}/0pt,2.68/R/1/{-sqrt(.99)}/4pt,5.36/L/0/0/0pt}
 {
  \begin{scope}[shift={(\offset,0)}]
   \drawUPellipse{0.5}
   \drawCHSHcrossAxes
   \node[anchor=south,font=\small] at (0,1.07) {$\behavior$};
   \coordinate (average) at ({.05+.157994974842648*\transferRoot},.1);
   \coordinate (otherplus) at
    ({.5*.9999776159-\transferRoot*.0066908742},.9999776159);
   \coordinate (otherminus) at
    ({\transferRoot*.3478547475-.5*.9375484386},-.9375484386);
   \draw[UPorange,dash pattern=on 3pt off 2pt,line width=.9pt] (otherminus)--(otherplus);
   \fill[UPorange] (otherplus) circle[radius=1.8pt];
   \draw[UPorange,fill=white,line width=.8pt] (otherminus) circle[radius=1.8pt];
   \ifnum\hasarm=1
    \coordinate (moving) at ({.05+(\transferHeight)*\transferRoot},.1);
    \coordinate (partner) at ({.05+sqrt(.99)*\transferRoot},.1);
    \draw[UPblue,line width=1pt] (moving)--(partner);
    \fill[UPblue] (moving) circle[radius=2pt];
    \draw[UPblue,fill=white,line width=.8pt] (partner) circle[radius=1.8pt];
    \node[UPblue,anchor=south west,xshift={5pt+\labelInset},yshift=2pt] at (moving)
     {$\langle\bA\rangle^{\behavior}_{0|0}$};
    \node[UPblue,anchor=south east,xshift=-\labelInset,yshift=2pt] at (partner) {$1|0$};
   \else
    \fill[UPblue] (average) circle[radius=3pt];
   \fi
   \fill[black] (average) circle[radius=1.4pt];
   \node[anchor=north west,xshift=2pt,yshift=-2pt] at (average) {$\langle\bA\rangle$};
  \end{scope}
 }
\end{tikzpicture}
\caption{Decomposition of a cross $P$ with a single interior endpoint into a UP-saturating cross $R$ and a local cross $L$.  All three crosses share the orange arm ($y=1$) and the centre $\langle\bA\rangle$. The blue endpoint $0|0$ lies inside the ellipse in $P$ and on its boundary in $R$. In $L$, Bob gives $b=0$ with certainty at $y=0$, so the blue arm reduces to the single endpoint $\langle\bA\rangle^L_{0|0}=\langle\bA\rangle$.}
\label{fig:disk-weight-transfer}
\end{figure}

\begin{lemma}[Extreme crosses are UP-saturating]
\label{lem:disk-ensemble}
Let $P\in\mathcal H_{\rm A}$ and fix a common Alice overlap $z$ for its positive-weight endpoints. Then $P$ is a finite convex mixture of local behaviors and at most one nonlocal behavior whose four endpoints lie on the uncertainty ellipse for $z$.
\end{lemma}
\begin{proof}
Every local behavior is a mixture of deterministic behaviors, represented by corners. Suppose $P$ is nonlocal. Then $|z|<1$, both Bob outcomes have positive weight at each setting, and the centre lies strictly between the endpoints of each arm. If all four endpoints already lie on the ellipse, take $P$ itself.

If an endpoint lies strictly inside the ellipse, relabel it as $\langle \bA\rangle^P_{0|0}$. Extend the ray from $\langle \bA\rangle$ through this endpoint to the boundary of the same ellipse, keeping the other three endpoints and the centre fixed. This gives the cross $R$ in Fig.~\ref{fig:disk-weight-transfer}. Equation~\eqref{eq:cross-probability-table} gives the new weights by the relative length ratio, with $p_{\rm B}^R(1|0)>p_{\rm B}^P(1|0)$.
Define a local cross $L$ to agree with $P$ at arm $y=1$ and At arm $y=0$ we set $p_{\rm B}^L(1|0)=0$ at the same center as $P$. This is a degenerate cross with a deterministic Bob setting and hence local. Then we have a convex decomposition
\begin{equation}
 P=\lambda R+(1-\lambda)L,\qquad
 \lambda=\frac{p_{\rm B}^P(1|0)}{p_{\rm B}^R(1|0)}\in(0,1).
 \label{eq:disk-transfer-decomposition}
\end{equation}
At $y=1$ both terms reproduce $P$. At $y=0$ only $R$ contributes to $b=1$, with the same conditional averages as $P$, and $\lambda$ gives this event its weight in $P$. Subtracting these entries from Alice's common marginal gives the entries for $b=0$.
Since $P$ is nonlocal and $L$ is local, $R$ is nonlocal. Each step puts one more endpoint on the boundary and preserves the other three. After at most four steps the residual table belongs to $\mathcal S_{\rm A}$. Resolving each local term into deterministic behaviors gives the required finite decomposition.
\end{proof}

\subsection{Reciprocity: from Alice's to Bob's UP-saturating crosses}
\label{sec:cross-reduction}

\begin{lemma}[Reciprocity]
\label{lem:disk-reciprocity}
If the cross of a nonlocal no-signaling behavior $P$ saturates Alice's UR at a common overlap, then its reciprocal cross saturates Bob's UR at a common overlap $|z_{\rm B}|<1$.
\end{lemma}
\begin{proof}
For a nonlocal UR-saturating cross we have $|z|<1$ and due to UR four unit vectors
\begin{equation}
\vec n_{b|y}=\left(\frac{\langle A_1\rangle_{b|y}-z\langle A_0\rangle_{b|y}}{\sqrt{1-z^2}},\langle A_0\rangle_{b|y}\right)=(\sin\phi_{b|y},\cos\phi_{b|y})
\end{equation}
from four endpoints and an average vector, corresponding to the center,
\begin{equation}
\vec n=\sum_bp_B(b|y)\vec n_{b|y}=\left(\frac{\langle A_1\rangle-z\langle A_0\rangle}{\sqrt{1-z^2}},\langle A_0\rangle\right)
\end{equation}
that is independent of $y$.
As a result the following two 2 by 2 matrices
\begin{equation}
 M_y=\begin{pmatrix}\sqrt{p_B(0|y)}\cos\frac{\phi_{0|y}}2&\sqrt{p_B(1|y)}\cos\frac{\phi_{1|y}}2\\
 \sqrt{p_B(0|y)}\sin\frac{\phi_{0|y}}2&\sqrt{p_B(1|y)}\sin\frac{\phi_{1|y}}2
                         \end{pmatrix}.
 \label{eq:disk-square-root-sum}
\end{equation}
satisfy $M_0M_0^T=M_1M_1^T$. If $M_y$ had rank one, all four columns would be collinear, all Alice endpoints would coincide and the behavior would be a product. Thus both $\mathsf M_y$ are invertible and 
$O_B=M_1^{-1}M_0$ is orthogonal since $O_BO_B^T=M_1^{-1}M_0M_0^T(M_1^T)^{-1}=I$. We choose the sign of the second column of $M_1$ so that $\det O_B=1$, using the freedom to add $2\pi$ to $\phi_{1|1}$. Since $M_1=M_0O_B^T$, let $\theta'/2$ be the rotation angle of $O_B^T$ and write
\begin{equation}
[\vec\alpha_{0|x},\vec\alpha_{1|x}]=\begin{pmatrix}\cos\frac{x\theta}2&-\sin\frac{x\theta}2\\\sin\frac{x\theta}2&\cos\frac{x\theta}2\end{pmatrix},\quad [\vec\beta_{0|y},\vec\beta_{1|y}]=(O_B^T)^y=\begin{pmatrix}\cos\frac{y\theta'}2&-\sin\frac{y\theta'}2\\\sin\frac{y\theta'}2&\cos\frac{y\theta'}2\end{pmatrix}
\end{equation}
with $z=\cos\theta$ for $x,y=0,1$ so that, considering $\langle A_x\rangle_{b|y}=\cos(x\theta-\phi_{b|y})$, 
\begin{equation}
p(ab|xy)=p_B(b|y)\frac{1+(-1)^a\langle A_x\rangle_{b|y}}2=p_B(b|y)\cos^2\frac{x\theta+a\pi-\phi_{b|y}}2=D(ab|xy)^2
\end{equation}
where 
\begin{equation}
D(ab|xy)=\sqrt{p_B(b|y)}\cos\frac{x\theta+a\pi-\phi_{b|y}}2=\vec \alpha_{a|x}^T\cdot M_0\cdot \vec \beta_{b|y}=\sqrt{p_A(a|x)}\cos\frac{y\theta'+b\pi-\phi_{a|x}'}2,
\end{equation}
where the last equality is due to
\begin{equation}
\vec\alpha_{a|x}^T\cdot M_0\cdot M_0^T\cdot \vec\alpha_{a|x}=\vec\alpha_{a|x}^T\cdot M_0\cdot\left(\sum\nolimits_b \vec \beta_{b|y} \vec\beta_{b|y}^T\right)\cdot M_0^T\cdot \vec\alpha_{a|x}=\sum_bp(ab|xy)=p_A(a|x)
\end{equation}
so that we can write
\begin{equation}
\vec\alpha_{a|x}^T\cdot M_0=\left(\cos\frac{\phi_{a|x}'}2,\sin\frac{\phi_{a|x}'}2\right)\sqrt{p_A(a|x)}.
\end{equation}
Finally, we obtain 
\begin{equation}
p(ab|xy)=D(ab|xy)^2=p_A(a|x)\cos^2\frac{y\theta'+b\pi-\phi_{a|x}'}2=p_A(a|x)\frac{1+(-1)^b\langle B_y\rangle_{a|x}}2
\end{equation}
with $\langle B_y\rangle_{a|x}=\cos(y\theta'-\phi'_{a|x})$. All four conditional pairs therefore saturate Bob's UR at $z_{\rm B}=\cos\theta'=2(O_B)_{00}^2-1$. If $|z_{\rm B}|=1$, the reciprocal cross is collinear and hence local by Lemma~\ref{lem:cross-locality}, contrary to the hypothesis.
\end{proof}

\subsection{Families of \h-bit correlations}
\label{sec:hbit-completeness}

All behaviors considered here are no-signaling $(2,2,2)$ tables $P=\{p(ab|xy)\}$. Each has a weighted cross by Lemma~\ref{lem:cross-bijection}. UP further constrains the endpoints. On Alice's side a \emph{single} overlap $z\in[-1,1]$ must belong to every interval $[g_-[b|y],g_+[b|y]]$ with $p_{\rm B}(b|y)>0$. For saturation, that same $z$ must equal one of the two bounds at every such event. Bob's test uses his conditional averages $\langle B_y\rangle_{a|x}$ at $p_{\rm A}(a|x)>0$ and his own overlap $z_{\rm B}$.

\begin{center}
\begin{tabular}{@{}l@{\qquad}c@{\qquad}c@{}}
\hline
Conditional states tested & UR holds & UR is saturated \\
\hline
Alice's & $\mathcal H_{\rm A}$ & $\mathcal S_{\rm A}$ \\
Bob's   & $\mathcal H_{\rm B}$ & $\mathcal S_{\rm B}$ \\
Both sites & $\mH_{222}=\mathcal H_{\rm A}\cap\mathcal H_{\rm B}$
              & $\mS_{222}=\mathcal S_{\rm A}\cap\mathcal S_{\rm B}$ \\
\hline
\end{tabular}
\end{center}
The set $\mH_{222}$ consists of the primary \h-bit behaviors. On each side, saturation means that all active endpoints lie on the ellipse for the chosen overlap. At $z=\pm1$ the polynomial UR is saturated on the whole segment $\langle A_1\rangle_{b|y}=z\langle A_0\rangle_{b|y}$, including its interior.

The local polytope $\Lloc$ is the convex hull of the sixteen deterministic behaviors. For nonlocal behaviors, Lemma~\ref{lem:disk-reciprocity} makes saturation on either side sufficient for membership in $\mS_{222}$. A local example shows why this qualification matters. Let Alice output a shared fair bit at either setting, and let Bob output $0$ at $y=0$ and the shared bit at $y=1$. Alice's cross saturates at $z=1$. On Bob's side Alice's two outcomes give the endpoints $(1,1)$ and $(1,-1)$, which require $z_{\rm B}=1$ and $z_{\rm B}=-1$, respectively. Thus this behavior belongs to $\mathcal S_{\rm A}$ and lies outside $\mathcal H_{\rm B}$.

Finite classical mixtures of primary behaviors form $\conv\mH_{222}$. The overlaps may vary between components, as the local example illustrates. Since every deterministic behavior is primary, $\Lloc\subseteq\conv\mH_{222}$.

\begin{corollary}[One-sided UP suffices after classical mixing]
\label{cor:disk-refinement}
Every behavior in $\mathcal H_{\rm A}$ is a finite mixture of deterministic behaviors and nonlocal behaviors in $\mS_{222}$. The same holds for $\mathcal H_{\rm B}$. Consequently
\begin{equation}
 \conv\mathcal H_{\rm A}=\conv\mathcal S_{\rm A}
 =\conv\mH_{222}=\conv\mS_{222}
 =\conv\mathcal S_{\rm B}=\conv\mathcal H_{\rm B}.
 \label{eq:operational-disk-hull}
\end{equation}
\end{corollary}
\begin{proof}
Fix a compatible Alice overlap. Lemma~\ref{lem:disk-ensemble} refines the cross into local behaviors and nonlocal saturated crosses in $\mathcal S_{\rm A}$. Resolve each local term into deterministic behaviors. At a deterministic vertex the active endpoints coincide at a square corner on each side, so both URs saturate at the respective products of the predetermined signs. The nonlocal saturated terms belong to $\mS_{222}$ by reciprocity. Thus $\mathcal H_{\rm A}\subseteq\conv\mS_{222}$. Since $\mS_{222}\subseteq\mathcal S_{\rm A}\subseteq\mathcal H_{\rm A}$ and $\mS_{222}\subseteq\mH_{222}\subseteq\mathcal H_{\rm A}$, taking convex hulls and exchanging the parties gives Eq.~\eqref{eq:operational-disk-hull}.
\end{proof}

We write $\mathcal E_{\rm UP}$ for the nonlocal extreme points of this common convex set. The corollary puts every such point in $\mS_{222}$, since all positive-weight terms in an extreme point's decomposition must equal the point itself. Appendix~\ref{sec:extremality} specifies which saturated crosses are extreme by the assignment of the lower and upper overlap bounds to Bob's two settings. The local extreme points are precisely the sixteen deterministic vertices.

Let $\mathcal R_{222}=\C$ denote the behaviors of one real pure two-qubit state with two real rank-one projective measurements at each site. The full quantum set $\Q_{222}$ also allows arbitrary local dimensions and classical mixing. Section~\ref{sec:fixed-pair-qubit} proves
\begin{equation}
 \mS_{222}=\mathcal R_{222},\qquad
 \conv\mH_{222}=\conv\mathcal R_{222}=\Q_{222}.
 \label{eq:letter-recovery}
\end{equation}
The first equality identifies individual saturated behaviors, including the collapsed overlaps. For the second, the corollary reduces each primary behavior to saturated components, while the real-qubit reduction gives such a mixture for every quantum behavior~\cite{Masanes,Barizien}.

\newpage
\section{Criterion for extreme behaviors by UP-saturation pattern}\label{sec:extremality}

\setcounter{equation}{0}

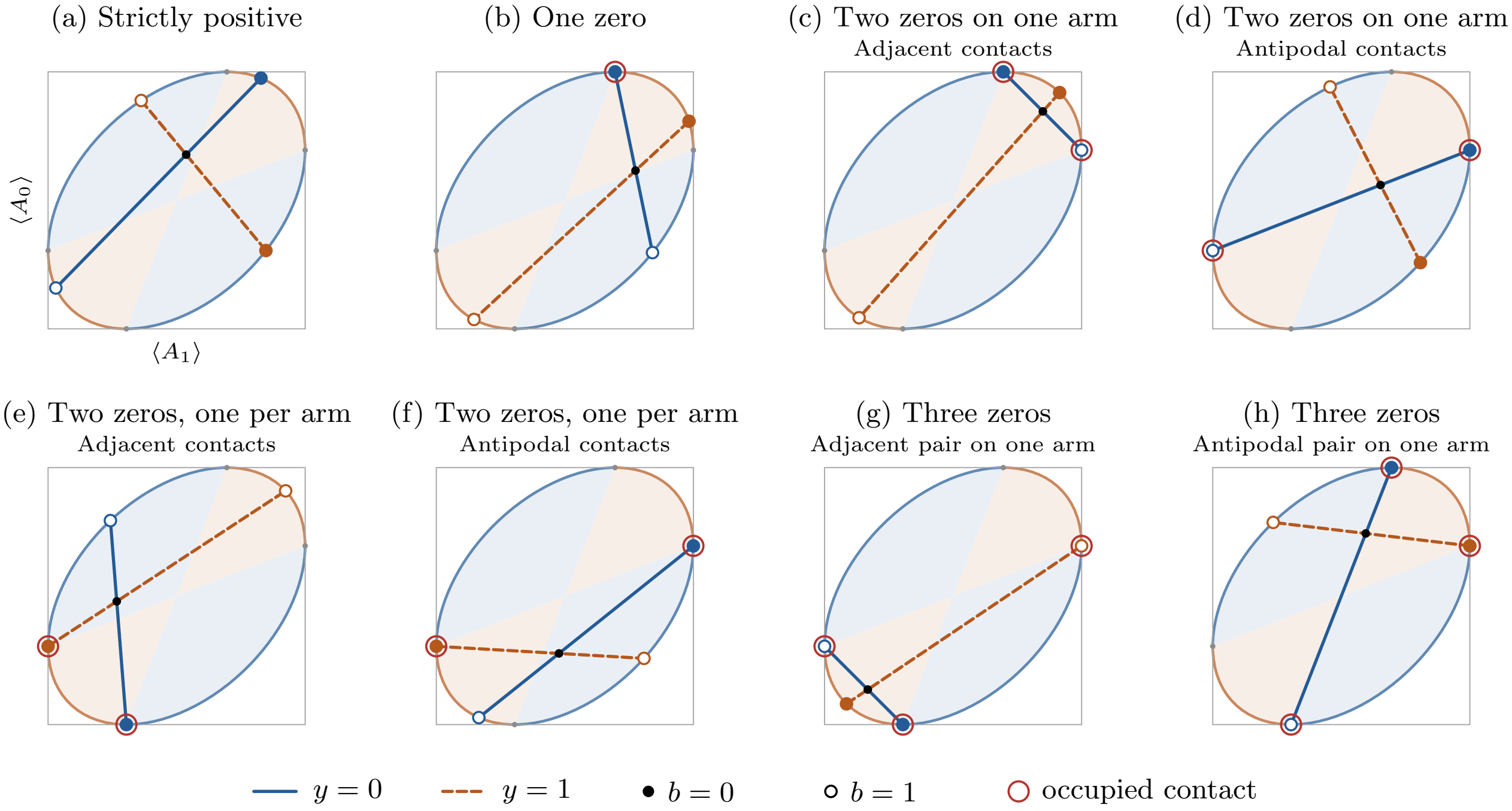
\begin{figure}[htbp]
\centering
\begingroup
\def\extremeangle{67}
\pgfmathsetmacro{\extremez}{cos(\extremeangle)}
\newcommand{\extremepaneltitle}[2]{\node[font=\small] at (0,1.41) {#1};
  \node[font=\scriptsize] at (0,1.17) {#2};}
\newcommand{\extremepanelframe}{\draw[black!35,line width=.35pt] (-1,-1) rectangle (1,1);}
\newcommand{\extremecrosspanel}[7]{\begin{scope}[shift={#1}]
  \extremepaneltitle{#2}{#3}
  \drawUPellipse{\extremez}
  \extremepanelframe
  \foreach \ang in {0,\extremeangle,180,180+\extremeangle}
    \fill[black!45] ({cos(\ang-\extremeangle)},{cos(\ang)}) circle[radius=.85pt];
  \foreach \pt/\ang in {bluezero/#4,blueone/#5,orangezero/#6,orangeone/#7}
    \coordinate (\pt) at ({cos(\ang-\extremeangle)},{cos(\ang)});
  \draw[blue arm,name path=bluearm] (bluezero)--(blueone);
  \draw[orange arm,name path=orangearm] (orangezero)--(orangeone);
  \path[name intersections={of=bluearm and orangearm,by=crossmean}];
  \fill (crossmean) circle[radius=1.35pt];
  \foreach \pt/\ang/\ink/\face in
    {bluezero/#4/UPblue/UPblue,blueone/#5/UPblue/white,
     orangezero/#6/UPorange/UPorange,orangeone/#7/UPorange/white}
  {
    \filldraw[draw=\ink,fill=\face,line width=.65pt] (\pt) circle[radius=1.8pt];
    \pgfmathtruncatemacro{\atcontact}{mod(\ang,180)==0 || mod(\ang,180)==\extremeangle}
    \ifnum\atcontact=1
      \draw[UPcontact,line width=.7pt] (\pt) circle[radius=3.15pt];
    \fi
  }
\end{scope}}
\begin{tikzpicture}[x=1.42cm,y=1.42cm,line cap=round,
  blue arm/.style={UPblue,line width=1pt},
  orange arm/.style={UPorange,line width=1pt,dash pattern=on 3pt off 1.5pt}]
 \extremecrosspanel{(0,0)}{(a) Strictly positive}{}{18}{227}{113}{321}
 \extremecrosspanel{(3.02,0)}{(b) One zero}{}{0}{114}{52}{202}
 \extremecrosspanel{(6.04,0)}{(c) Two zeros on one arm}{Adjacent contacts}{0}{67}{33}{204}
 \extremecrosspanel{(9.06,0)}{(d) Two zeros on one arm}{Antipodal contacts}{67}{247}{119}{332}
 \extremecrosspanel{(0,-3.08)}{(e) Two zeros, one per arm}{Adjacent contacts}{180}{306}{247}{35}
 \extremecrosspanel{(3.02,-3.08)}{(f) Two zeros, one per arm}{Antipodal contacts}{67}{199}{247}{119}
 \extremecrosspanel{(6.04,-3.08)}{(g) Three zeros}{Adjacent pair on one arm}{180}{247}{213}{67}
 \extremecrosspanel{(9.06,-3.08)}{(h) Three zeros}{Antipodal pair on one arm}{0}{180}{67}{305}
 \node[rotate=90,font=\scriptsize] at (-1.21,0) {$\langle A_0\rangle$};
 \node[font=\scriptsize] at (0,-1.19) {$\langle A_1\rangle$};
 \begin{scope}[shift={(1.5,-4.60)},font=\small]
   \draw[blue arm] (-.90,0)--(-.57,0);
   \node[anchor=west] at (-.52,0) {$y=0$};
   \draw[orange arm] (.57,0)--(.90,0);
   \node[anchor=west] at (.95,0) {$y=1$};
   \fill (2.17,0) circle[radius=1.8pt];
   \node[anchor=west] at (2.24,0) {$b=0$};
   \draw[fill=white,line width=.65pt] (3.59,0) circle[radius=1.8pt];
   \node[anchor=west] at (3.66,0) {$b=1$};
   \draw[UPcontact,line width=.7pt] (5.05,0) circle[radius=3.15pt];
   \node[anchor=west] at (5.15,0) {occupied contact};
 \end{scope}
\end{tikzpicture}
\endgroup
\caption{All the nonlocal extreme crosses. The orange arcs give $g_-=z$ and the blue arcs give $g_+=z$. Each arm joins opposite closed arcs of one type, and the two arms have different types.  Red rings mark occupied contacts, each giving one zero joint probability and admitting either type of arc. }
\label{fig:zero-count-endpoint-regions}
\end{figure}

\begin{theorem}[Extreme nonlocal \h-bit behaviors]
\label{thm:general-extremality}
A nonlocal no-signaling $(2,2,2)$ behavior $P$ is extreme in $\conv\mH_{222}$ if and only if it satisfies the following UP-satuaration pattern
\begin{equation}
 g_-[0|y_P]=g_-[1|y_P]
 =g_+[0|\bar y_P]=g_+[1|\bar y_P]
 \label{eq:general-extremality-endpoints}
\end{equation}
where $y_P$ comes from the unique CHSH inequality violated by $P$, i.e., $S_{x_Py_Pz_P}> 2$, and
\begin{equation}
g_\pm[b|y]=\langle A_0\rangle_{b|y}\langle A_1\rangle_{b|y}\pm\sqrt{(1-\langle A_0\rangle_{b|y}^2)(1-\langle A_1\rangle_{b|y}^2)}.
\end{equation}
\end{theorem}

\emph{Remarks.} For $|z|<1$, the contacts $\pm(1,z)$ and $\pm(z,1)$ divide Alice's ellipse into alternating red-orange arcs ($g_-=z$) and blue arcs ($g_+=z$). In the UP-saturation pattern each arm joins opposite arcs of one color, and the two arms have different colors. A contact can count for either adjacent arc, as $g_-=g_+=z$ there. Figure~\ref{fig:zero-count-endpoint-regions} shows the eight contact configurations up to relabeling.

By Eq.~\eqref{eq:zero-extremality-data}, the absolute sum and difference of Alice's conditional averages are $\sqrt{(1\pm g_-[b|y])(1\pm g_+[b|y])}$, bounded by $1+g_+[b|y]$ and $1-g_-[b|y]$, respectively. Conditioning on Bob's outcome gives
\begin{equation}
 \begin{aligned}
 S_{xyz}
 &=\sum_b(-1)^{b+z}\Bigl[
 p_{\rm B}(b|y)\bigl(\langle A_0\rangle_{b|y}+\langle A_1\rangle_{b|y}\bigr)
 +(-1)^x p_{\rm B}(b|\bar y)\bigl(\langle A_0\rangle_{b|\bar y}-\langle A_1\rangle_{b|\bar y}\bigr)\Bigr]\\
 &\le L_y^++L_{\bar y}^-
 \le 2+\sum_b\bigl[p_{\rm B}(b|y)g_+[b|y]-p_{\rm B}(b|\bar y)g_-[b|\bar y]\bigr].
 \end{aligned}
 \label{eq:chsh-excludes-chain}
\end{equation}
Suppose each arm joins opposite arcs of one color and the two colors differ. If the $y_P$ arm joined the blue arcs, then $g_+[b|y_P]=g_-[b|\bar y_P]=z$ for both outcomes. The two weighted sums in Eq.~\eqref{eq:chsh-excludes-chain} would cancel, giving $S_{x_Py_Pz_P}\le2$. Thus the $y_P$ arm joins the red-orange arcs.

\subsection{Proof of sufficiency}
\label{sec:sufficiency}

Let $P$ be nonlocal and satisfy the UP-saturation pattern in Eq.~\eqref{eq:general-extremality-endpoints},  with common value $z\in(-1,1)$, so that all four endpoints of the corresponding cross saturate ellipse UR determined by $z$
\begin{equation}
\Delta[\langle\bA\rangle_{b|y},z]=1-\langle\bA\rangle_{b|y}\cdot T_z^{-1}\cdot \langle\bA\rangle_{b|y}=1-\sum_\pm\frac{(\langle A_0\rangle_{b|y}\pm\langle A_1\rangle_{b|y})^2}{2(1\pm z)}=0.
\end{equation} 
The common overlap gives $P\in\mathcal H_{\rm A}\subseteq\conv\mH_{222}$ by Corollary~\ref{cor:disk-refinement}. Nonlocality gives $p_B(b|y)>0$ for every Bob event.
Every decomposition in $\conv\mH_{222}$ refines into primary behaviors. Write such a decomposition as $P=\sum_j\lambda_jP_j$, with $\lambda_j>0$, and choose an Alice overlap $z_j$ for each $P_j$. The conditional weights are
\begin{equation}
 \langle \bA\rangle_{b|y}=\sum_j\gamma^j_{b|y}\langle \bA\rangle^j_{b|y},\qquad p_B(b|y)=\sum_j\lambda_jp_B^j(b|y),\qquad \gamma^j_{b|y}=\frac{\lambda_jp_{\rm B}^j(b|y)}{p_{\rm B}(b|y)}.
 \label{eq:phi-event-averages}
\end{equation}
In conditional sums we omit terms with $p_B^j(b|y)=0$. Applying the component URs and Cauchy--Schwarz gives
\begin{equation}
 \begin{aligned}
 0 &\; \le\sum_j\gamma^j_{b|y}\Delta[\langle \bA\rangle^j_{b|y},z_j]\\
 &=1-\sum_j\gamma^j_{b|y}\sum_{\pm}
       \frac{(\langle A_0\rangle^j_{b|y}\pm\langle A_1\rangle^j_{b|y})^2}{2(1\pm z_j)}\\
       &\le 1-\sum_{\sigma=\pm1}
       \frac{(\langle A_0\rangle_{b|y}+\sigma\langle A_1\rangle_{b|y})^2}{2(1+\sigma\widehat z_{b|y})}
       =\Delta[\langle \bA\rangle_{b|y},\widehat z_{b|y}]
 \end{aligned}
 \label{eq:phi-conditional-jensen}
\end{equation}
where $
 \widehat z_{b|y}=\sum_j\gamma^j_{b|y}z_j$. At a collapsed overlap $\pm1$ the UR makes the numerator vanish whenever its denominator vanishes, and we take that term as zero. Thus $\widehat z_{b|y}$ belongs to the target event's allowed overlap interval so that $\widehat z_{b|\bar y_P}\le z\le \widehat z_{b|y_P}$. Both settings give the same average,
\begin{equation}
 z\le \sum_b p_{\rm B}(b|y_P)\widehat z_{b|y_P}=\sum_j\lambda_jz_j=\sum_b p_{\rm B}(b|\bar y_P)\widehat z_{b|\bar y_P}\le z.
 \label{eq:phi-overlap-balance}
\end{equation}
Since every target weight $p_B(b|y)$ is positive, $\widehat z_{b|y}=z$ at every event. The target slack in Eq.~\eqref{eq:phi-conditional-jensen} therefore vanishes. Every contributing component has zero slack, and equality in Cauchy--Schwarz gives
\begin{equation}
 \langle A_0\rangle^j_{b|y}+\sigma\langle A_1\rangle^j_{b|y}
 =\frac{1+\sigma z_j}{1+\sigma z}
  \bigl(\langle A_0\rangle_{b|y}+\sigma\langle A_1\rangle_{b|y}\bigr),
 \qquad \sigma=\pm1 .
 \label{eq:phi-equality-ratios}
\end{equation}
for each component with $p_B^j(b|y)>0$. When $1+\sigma z_j=0$, both sides vanish by the component UR. Substituting into the zero component slack and using saturation of the target UR gives
\begin{equation}
 0=(z_j-z)\sum_{\sigma=\pm1}\sigma
   \left(\frac{\langle A_0\rangle_{b|y}+\sigma\langle A_1\rangle_{b|y}}{1+\sigma z}\right)^2
 =\frac{4(z_j-z)\bigl(\langle A_0\rangle_{b|y}\langle A_1\rangle_{b|y}-z\bigr)}{1-z^2}.
 \label{eq:phi-equality-overlap}
\end{equation}
By the locality criterion in Sec.~\ref{sec:cross-locality}, the nonlocal target has at least one regular endpoint. Choose such an event. There the saturation pattern gives
$|\langle A_0\rangle_{b|y}\langle A_1\rangle_{b|y}-z|=\delta_{b|y}A_0\,\delta_{b|y}A_1>0$.
Every nonlocal component assigns positive weight to this event, so Eq.~\eqref{eq:phi-equality-overlap} fixes $z_j=z$ for every such component. Equation~\eqref{eq:phi-equality-ratios} now gives $\langle\bA\rangle^j_{b|y}=\langle\bA\rangle_{b|y}$ at all four events, including ellipse--square contacts.

The two arms of the nonlocal target are noncollinear. Their unique intersection fixes Alice's mean for each nonlocal component, and its position on each arm fixes Bob's two probabilities. Hence each nonlocal component equals $P$ by Lemma~\ref{lem:cross-bijection}. If the local components had total weight $t>0$, their normalized mixture $L$ would give $P=(1-t)P+tL$, forcing $P=L$. Thus every component equals $P$, proving extremality in $\conv\mH_{222}$.

\subsection{Proof of necessity for strictly positive behaviors}
\label{sec:necessity}

By Lemma~\ref{lem:disk-ensemble}, a nonlocal extreme behavior has a saturated cross for some $|z|<1$. Its two chords meet at Alice's unconditional average, strictly inside each chord, since all Bob event weights are positive and collinear crosses are local by Lemma~\ref{lem:cross-locality}. Their four endpoints therefore alternate by setting around the ellipse.
 If an arc contains two endpoints, alternation puts endpoints from both settings on that arc. Otherwise each arc contains one endpoint, and the two settings occupy opposite pairs of arcs of different colors. Equation~\eqref{eq:chsh-excludes-chain} then assigns the lower-bound arcs to $y_P$, giving Eq.~\eqref{eq:general-extremality-endpoints}. It remains to show that a shared open arc permits a local subtraction.

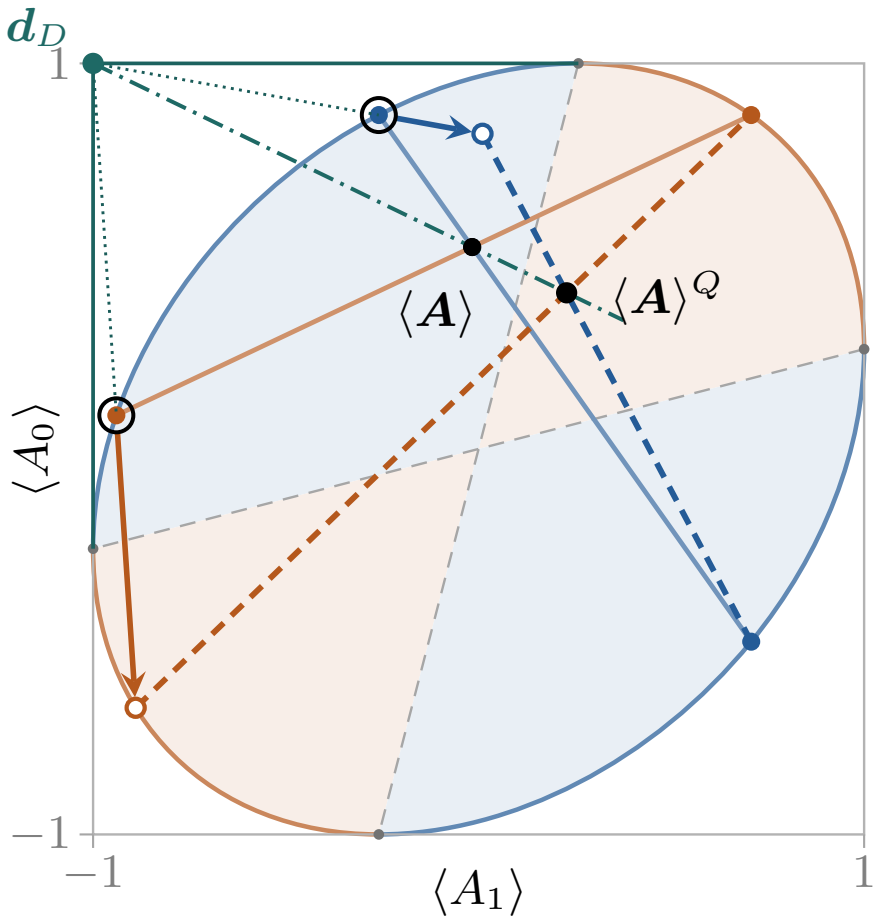
\begin{figure}[thbp]
\centering
\begin{tikzpicture}[x=2.55cm,y=2.55cm,font=\small]
 \definecolor{riggreen}{RGB}{35,123,119}
 \pgfmathsetmacro{\rigs}{sin(75)}
 \drawRigidityCross{175}
 \coordinate (rigdD) at (-1,1);
 \coordinate (rigtouchzero) at (\rigz,1);
 \coordinate (rigtouchone) at (-1,{-\rigz});
 \draw[riggreen!80!black,line width=.7pt]
    (rigtouchzero)--(rigdD)--(rigtouchone);
 \draw[riggreen!75!black,densely dotted,line width=.55pt]
    (rigdD)--(rigpzero) (rigdD)--(rigmone);

 \coordinate (rigreszero) at
    ({\rigs*(-0.208594123402)+\rigz*0.817420135609},
     0.817420135609);
 \coordinate (rigresone) at
    ({\rigs*(-0.741036387030)-\rigz*0.671464871083},
     -0.671464871083);
 \path[name path=rigqblue] (rigmzero)--(rigreszero);
 \path[name path=rigqorange] (rigresone)--(rigpone);
 \path[name intersections={of=rigqblue and rigqorange,by=rigavgQ}];
 \draw[riggreen!85!black,
       dash pattern=on 4pt off 1.5pt on .7pt off 1.5pt,line width=.75pt]
    (rigdD)--($(rigdD)!1.12!(rigavgQ)$);
 \draw[UPblue,dash pattern=on 3pt off 2pt,line width=1.1pt]
    (rigmzero)--(rigreszero);
 \draw[UPorange,dash pattern=on 3pt off 2pt,line width=1.1pt]
    (rigresone)--(rigpone);
 \draw[->,>=stealth,UPblue,line width=1.05pt,
       shorten <=3.3pt,shorten >=2pt]
    (rigpzero)--(rigreszero);
 \draw[->,>=stealth,UPorange,line width=1.05pt,
       shorten <=3.3pt,shorten >=2pt]
    (rigmone)--(rigresone);
 \draw[UPblue,fill=white,line width=.8pt]
    (rigreszero) circle[radius=1.7pt];
 \draw[UPorange,fill=white,line width=.8pt]
    (rigresone) circle[radius=1.7pt];
 \draw[black,line width=.75pt]
    (rigpzero) circle[radius=3.2pt];
 \draw[black,line width=.75pt]
    (rigmone) circle[radius=3.2pt];
 \fill[black] (rigavg) circle[radius=1.7pt];
 \fill[black] (rigavgQ) circle[radius=2pt];
 \fill[riggreen!85!black] (rigdD) circle[radius=2pt];
 \node[anchor=north east,xshift=2pt,yshift=-7pt,inner sep=1pt]
    at (rigavg) {$\langle \bA\rangle$};
 \node[anchor=west,xshift=7pt,yshift=-1pt,inner sep=1pt]
    at (rigavgQ) {$\langle \bA\rangle^Q$};
 \node[riggreen!85!black,anchor=south east,
       xshift=-3pt,yshift=2pt,inner sep=1pt]
    at (rigdD) {$\boldsymbol d_D$};
\end{tikzpicture}
\caption{Decomposition of a cross with four boundary endpoints that fails the UP-saturation pattern.
The ringed endpoints share an arc facing the upper left corner, where the corresponding outcomes define the deterministic behavior $\boldsymbol d_D=(d_0,d_1)=(1,-1)$. Together with the dashed cross, it gives a mixture of the given cross. Arrows show the selected
endpoints' motion. The dash-dotted line joins the corner and both averages.}
\label{fig:letter-rigidity}
\end{figure}

Let $b_y|y$ select one endpoint on the shared arc for each setting. Its facing square corner $\boldsymbol d_D=(d_0,d_1)$ defines the deterministic behavior $D$ with Alice's signs $d_x$ and Bob's outcomes $b_y$. Its overlap is $d_0d_1$, as allowed under classical mixing~\cite{NDWU2019,Harnessing2026}. In $Q=(P-tD)/(1-t)$ only the two selected endpoints move,
\begin{equation}
 \langle\bA\rangle^Q_{b_y|y}
 =\frac{p_{\rm B}(b_y|y)\langle\bA\rangle_{b_y|y}-t\boldsymbol d_D}
        {p_{\rm B}(b_y|y)-t},
 \qquad
 \langle\bA\rangle^Q=\frac{\langle\bA\rangle-t\boldsymbol d_D}{1-t}.
 \label{eq:ellipse-subtraction-geometry}
\end{equation}
Each moves away from the corner along the ray through its original position, as in Fig.~\ref{fig:letter-rigidity}. The chord joining the two contacts adjacent to the corner cuts off the shared arc, on which
\begin{equation}
 \boldsymbol d_D\cdot\langle\bA\rangle_{b_y|y}>1+d_0d_1z .
 \label{eq:ellipse-arc-excess}
\end{equation}
The ray thus enters the ellipse and meets its boundary again. Substituting Eq.~\eqref{eq:ellipse-subtraction-geometry} into the ellipse equation and using $T_z^{-1}\boldsymbol d_D=\boldsymbol d_D/(1+d_0d_1z)$ gives the weight at the second intersection,
\begin{equation}
 \tau_y=\frac{2p_{\rm B}(b_y|y)
 [\boldsymbol d_D\cdot\langle\bA\rangle_{b_y|y}-1-d_0d_1z]}{1-d_0d_1z},
 \qquad t=\min_y\tau_y .
 \label{eq:ellipse-subtraction-bound}
\end{equation}
For each ray, $0<\tau_y<p_{\rm B}(b_y|y)$ since the endpoint runs from its original position to infinity as $t$ increases to $p_{\rm B}(b_y|y)$. At the smaller weight the four endpoints lie in the closed disk. Corollary~\ref{cor:disk-refinement} therefore gives
\begin{equation}
 P=tD+(1-t)Q,\qquad 0<t<1,\qquad Q\in\mathcal H_{\rm A}\subseteq\conv\mH_{222}.
 \label{eq:direct-sector-remainder}
\end{equation}
Portmann, Branciard, and Gisin determined the largest local fraction common to all local projective measurements on a pure two-qubit state, allowing a no-signaling remainder~\cite{Portmann2012}. In Eq.~\eqref{eq:direct-sector-remainder} the remainder $Q$ is quantum by Appendix~\ref{sec:quantum-recovery}, so $1-t$ gives an upper bound on the nonlocal weight of $P$ as defined by Cavalcanti and Skrzypczyk~\cite{CavalcantiSkrzypczyk2016}.
Since $P$ is nonlocal and $D$ is local, this decomposition is nontrivial. It also applies when an unselected endpoint is a contact.

\subsection{Proof of necessity for behaviors with zero joint probabilities}
\label{sec:direct-zero}

A zero joint probability puts a saturated endpoint at a contact, where $g_-=g_+=z$. Four contacts give a local cross by Lemma~\ref{lem:cross-locality}. With three contacts the sole regular endpoint fixes the color of its arm, and the contacts admit the required assignment on both arms. Equation~\eqref{eq:chsh-excludes-chain} fixes $y_P$ as before. We may therefore assume one or two contacts, failure of the UP-saturation pattern, and no open arc shared by the two arms.

\begin{figure}[bp]
\centering
\begin{tikzpicture}[x=1.97cm,y=1.97cm,line cap=round,line join=round,
  font=\footnotesize,inner sep=1.5pt,
  pair blue/.style={UPblue,line width=.95pt},
  pair orange/.style={UPorange,line width=.95pt,dash pattern=on 3pt off 1.5pt},
  pair guide/.style={black!54,thin,densely dashed},
  pair move/.style={->,>=stealth,black!65,line width=.65pt,shorten <=1.6pt,shorten >=2.2pt}]
\def\pairAxes{\draw[gray!50,dashed,thin] (-1,-1) rectangle (1,1);
  \draw[gray!45,->,thin] (-1.10,0)--(1.12,0)
    node[anchor=west,text=black] {$\langle A_1\rangle$};
  \draw[gray!45,->,thin] (0,-1.08)--(0,1.12)
    node[anchor=south,text=black] {$\langle A_0\rangle$};}
\def\pairOriginal{\coordinate (C) at (1,{-9/41}); \coordinate (R) at (-.975609756,.428316478);
  \coordinate (X) at (.923076923,-.577861163); \coordinate (Y) at (.180327869,.920031987);}
\def\pairMeans{\coordinate (localMean) at ({2159/3545},{-2159/3545});
  \coordinate (originalMean) at (.695945946,-.119808833);
  \coordinate (remainderMean) at (.801565879,.474665113);}
\def\pairArms#1{\draw[pair orange] (C#1)--(R#1);
  \draw[pair blue] (X#1)--(Y#1);
  \foreach \name/\col in {R/UPorange,Y/UPblue}
    \fill[\col] (\name#1) circle[radius=1.5pt];
  \foreach \name/\col in {C/UPorange,X/UPblue}
    \draw[\col,fill=white,line width=.8pt] (\name#1) circle[radius=1.6pt];
  \draw[UPcontact,line width=.7pt] (C#1) circle[radius=3pt];}
\begin{scope}
  \drawUPellipse{-9/41}
  \pairAxes \pairOriginal
  \draw[pair guide] ({9/41},-1)--(C)
    node[pos=.48,below,sloped,text=black] {$s=1$};
  \draw[pair guide] (-1,{9/41})--({-9/41},1)
    node[pos=.62,above,sloped,text=black] {$s=-1$};
  \fill[black!75] (1,-1) ++(-1.8pt,-1.8pt) rectangle ++(3.6pt,3.6pt);
  \fill[black!75] (-1,1) ++(-1.8pt,-1.8pt) rectangle ++(3.6pt,3.6pt);
  \node[anchor=north] at (1,-1.04) {$\boldsymbol d$};
  \node[anchor=south] at (-1,1.04) {$-\boldsymbol d$};
  \pairArms{}
  \pairMeans
  \fill (originalMean) circle[radius=1.2pt];
  \node[anchor=west,xshift=3pt] at (C) {$C$};
  \node[anchor=east,xshift=-2pt] at (R) {$R$};
  \node[anchor=north west,xshift=1pt,yshift=-2pt] at (X) {$X$};
  \node[anchor=south west,yshift=2pt] at (Y) {$Y$};
  \node at (0,-1.34) {(a) Original cross $P$};
\end{scope}
\begin{scope}[shift={(3.02,0)}]
  \pairAxes
  \coordinate (cornerD) at (1,-1);
  \coordinate (cornerFlip) at (-1,1);
  \pairMeans
  \draw[pair blue,line width=1.3pt] (cornerD)--(cornerFlip);
  \draw[pair orange] (cornerD)--(cornerFlip);
  \draw[UPorange,fill=white,line width=.75pt] (cornerD) circle[radius=2.5pt];
  \draw[UPblue,fill=white,line width=.75pt] (cornerD) circle[radius=1.4pt];
  \fill[UPorange] (cornerFlip) circle[radius=2.5pt];
  \fill[UPblue] (cornerFlip) circle[radius=1.4pt];
  \fill (localMean) circle[radius=1.4pt];
  \node[anchor=south west,xshift=1pt] at (localMean) {$\langle\bA\rangle^L$};
  \node[anchor=north east,xshift=6pt,yshift=-4pt] at (localMean) {$p_C:k$};
  \node[anchor=north] at (1,-1.04) {$D$};
  \node[anchor=south] at (-1,1.04) {$\bar D$};
  \node at (0,-1.34) {(b) Local pair $D,\bar D$};
\end{scope}
\begin{scope}[shift={(6.04,0)}]
  \def\pairBoundaryOverlap{.631466736}
  \drawUPellipse{\pairBoundaryOverlap}
  \pairAxes \pairOriginal \pairMeans
  \coordinate (Ct) at (1,\pairBoundaryOverlap); \coordinate (Rt) at (-.919563112,-.885362174);
  \coordinate (Xt) at (.788828194,.158869664); \coordinate (Yt) at (.817787846,.876843642);
  \coordinate (cornerD) at (1,-1); \coordinate (cornerFlip) at (-1,1);
  \foreach \corner/\endpoint in {cornerD/C,cornerD/X,cornerFlip/R,cornerFlip/Y}
    \draw[pair guide,preaction={draw=white,line width=.85pt,solid}] (\corner)--(\endpoint);
  \foreach \corner in {cornerD,cornerFlip}
    \fill[black!75] (\corner) ++(-1.8pt,-1.8pt) rectangle ++(3.6pt,3.6pt);
  \node[anchor=north] at (1,-1.04) {$\boldsymbol d$};
  \node[anchor=south] at (-1,1.04) {$-\boldsymbol d$};
  \draw[black!55,line width=.75pt] (localMean)--(remainderMean);
  \foreach \name in {C,R,X,Y}{
    \fill[black!39] (\name) circle[radius=1.3pt];
    \draw[pair move] (\name)--(\name t);}
  \pairArms{t}
  \foreach \mean in {localMean,originalMean,remainderMean}
    \fill (\mean) circle[radius=1.4pt];
  \node[anchor=west,xshift=3pt] at (Ct) {$C_{t_*}$};
  \node[anchor=east,xshift=-2pt] at (Rt) {$R_{t_*}$};
  \node[anchor=east,xshift=-3pt,yshift=-1pt] at (Xt) {$X_{t_*}$};
  \node[anchor=south,xshift=1pt,yshift=5pt] at (Yt) {$Y_{t_*}$};
  \node at (0,-1.34) {(c) Remainder $Q_{t_*}$};
\end{scope}
\end{tikzpicture}
\caption{Decomposition of behavior having zeros and failing the UP-saturation pattern. 
(a) The chords $s=\pm1$ mark the arcs facing the two square corners. $D$ selects $C,X$ (open endpoints) and $\bar D$ selects $R,Y$ (filled endpoints).
(b) In the local component $L=(p_C D+k\bar D)/(p_C+k)$ the two arms coincide on the diagonal joining the corners. This diagonal is the uncertainty ellipse at overlap $-1$. The ratio $p_C:k$ beside Alice's mean $\langle\bA\rangle^L$ gives the weights of $D$ and $\bar D$, respectively.
(c) Dashed lines join $\boldsymbol d$ to $C,X$ and $-\boldsymbol d$ to $R,Y$. Arrows continue from these original endpoints (gray dots) to those of $Q_{t_*}$. The three black dots on the gray line are $\langle\bA\rangle^L$, $\langle\bA\rangle^P$ and $\langle\bA\rangle^{Q_{t_*}}$, from bottom to top. The contact $C_{t_*}$ fixes the ellipse at $z_{t_*}$. Here $R$ is the first regular endpoint to return to the boundary, so $t_*=t_R$. The endpoints $X_{t_*}$ and $Y_{t_*}$ lie in the interior. }
\label{fig:contact-pair-subtraction}
\end{figure}
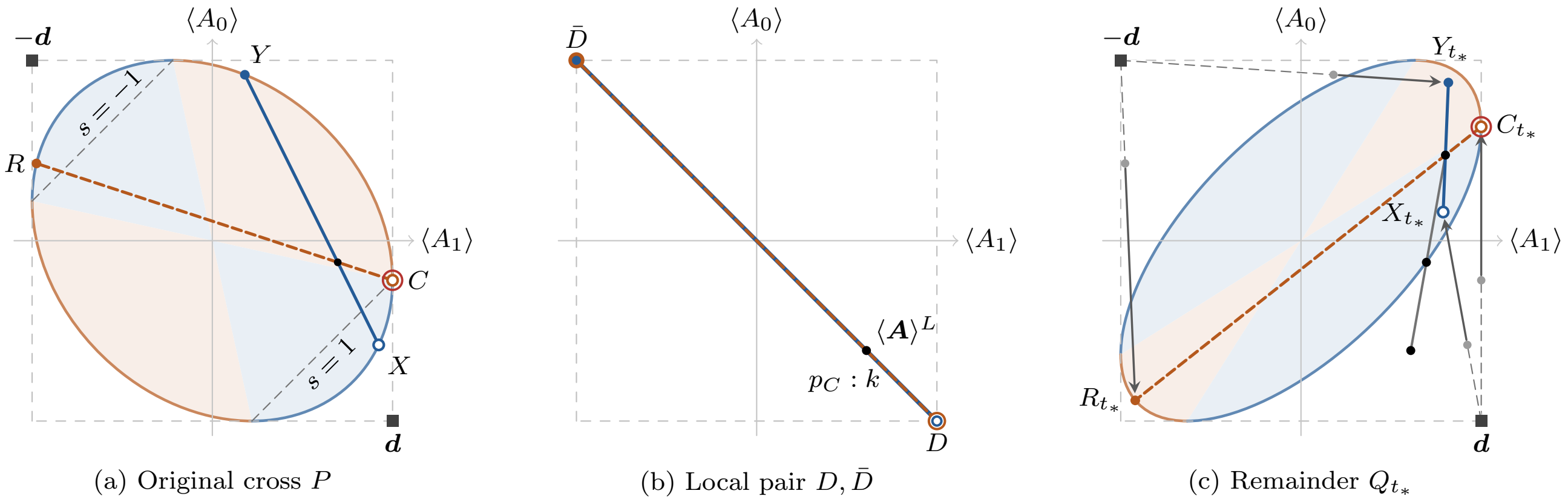

We label the arms $CR$ and $XY$ as in Fig.~\ref{fig:contact-pair-subtraction}(a), with $C$ a contact and $X$ regular. The following two cases fix the choice of corner $\boldsymbol d=(d_0,d_1)$.

If one arm has two regular endpoints, their arcs must be adjacent. Two endpoints on the same arc would enclose an endpoint of the other arm there by alternation. Opposite arcs would give the UP-saturation pattern, since the other arm's regular endpoints would have the other color. The contact between the adjacent arcs must therefore be $C$ on the other arm. Choose $X$ from the regular pair so that the closed arc opposite $X$ contains the companion $R$. This is possible since $R\ne C$ and neither occupied open arc contains $R$. Let $\boldsymbol d$ face $X$ and call the other regular endpoint $Y$.

If each arm has a contact, failure of the pattern puts the regular endpoints on opposite arcs of the same color. Call them $X,R$ and let $\boldsymbol d$ face $X$. Alternation puts both contacts on one boundary path from $X$ to $R$, in the order $X,C,Y,R$. Thus $C$ is adjacent to the arc facing $\boldsymbol d$ and $Y$ to the arc facing $-\boldsymbol d$.

For each endpoint $V\in\{X,C,Y,R\}$ write $\boldsymbol V=\langle\bA\rangle_{b|y}$ and $p_V=p_{\rm B}(b|y)$ and denote its scaled projection along the chosen diagonal by
\begin{equation}
 s(V)=\frac{d_0\langle A_0\rangle_{b|y}+d_1\langle A_1\rangle_{b|y}}
 {1+d_0d_1z}=\frac{\boldsymbol d\cdot\boldsymbol V}{\boldsymbol d\cdot\boldsymbol C}.
 \label{eq:contact-diagonal-projection}
\end{equation}
The chords through the contacts adjacent to $\boldsymbol d$ and $-\boldsymbol d$ have $s=1$ and $s=-1$, respectively. Hence in both cases
\begin{equation}
 s(C)=1,\qquad s(R)\le-1,\qquad s(X)>1,\qquad -1\le s(Y)<1 .
 \label{eq:contact-diagonal-order}
\end{equation}
To subtract a local cross, let $D$ select $C,X$ at $\boldsymbol d$ and let $\bar D$ select the complementary events $R,Y$ at $-\boldsymbol d$. For now let $k>0$ be free. The two arms of the cross corresponding to local behavior
\begin{equation}
L=\frac{p_CD+k\bar D}{p_C+k}
\end{equation}
 coincide and have the same center weights $p_C:k$, as in Fig.~\ref{fig:contact-pair-subtraction}(b). The selected signs agree with the certain coordinate at each contact, so subtracting $tp_C$ of $D$ and $tk$ of $\bar D$ preserves positivity for sufficiently small $t>0$ on every positive entry of $P$ and leaves its zeros fixed. The remainder is
\begin{equation}
 Q_t=\frac{P-t(p_C+k)L}{1-t(p_C+k)}
 \label{eq:contact-pair-remainder}
\end{equation}
with endpoint $\boldsymbol V_t$ at the same Bob event $b|y$ as $\boldsymbol V$,
\begin{equation}
 \boldsymbol V_t=\langle\bA\rangle^{Q_t}_{b|y}
 =\frac{p_V\boldsymbol V-t\ell\,\sigma\boldsymbol d}{p_V-t\ell}
\end{equation}
where $(\ell,\sigma)=(p_C,+1)$ on the events selected by $D$ and $(k,-1)$ on those selected by $\bar D$. At $C$ the subtraction removes a fraction $t$ of its event weight $p_C$. The certain coordinate $C_i=d_i$ therefore stays fixed, and the other coordinate $C_{1-i}=zd_i$ determines the new overlap. Writing $e=d_0d_1$, we have
\begin{equation}
 \boldsymbol C_t=\frac{\boldsymbol C-t\boldsymbol d}{1-t},
 \qquad z_t=d_i(\boldsymbol C_t)_{1-i}=\frac{z-te}{1-t}.
\end{equation}

The ellipse uncertainty relation $\Delta[\boldsymbol V,z]\ge0$ can be written as
\begin{equation}
 \Phi[\boldsymbol V,z]:=2(1+ez)(1-\sigma d_0V_0)(1-\sigma d_1V_1)
 -[\sigma\boldsymbol d\cdot\boldsymbol V-(1+ez)]^2\ge0 .
\end{equation}
For a regular endpoint, the distances to the two tangent sides through $\sigma\boldsymbol d$ and the linear form defining their contact chord satisfy
\begin{equation}
 1-\sigma d_i(\boldsymbol V_t)_i=\frac{1-\sigma d_i V_i}{1-t\ell/p_V},\qquad i=0,1.
\end{equation}

At the original endpoint the tangent product equals the squared chord term $(1+ez)^2[\sigma s(V)-1]^2$, which is positive at a regular endpoint. Clearing $(1-t\ell/p_V)^{-2}$ at $\boldsymbol V_t$ and dividing by that initial value gives
\begin{equation}
 \Phi[\boldsymbol V_t,z_t]\ge0
 \quad\Longleftrightarrow\quad (1+m_V\lambda_t)^2\le1-\lambda_t 
 \label{eq:contact-pair-slack}
\end{equation}
where
\begin{equation}
\frac{(1-t\ell/p_V)[\sigma\boldsymbol d\cdot\boldsymbol V_t-(1+ez_t)]}
      {(1+ez)[\sigma s(V)-1]}=1+m_V\lambda_t,\quad
 \lambda_t=\frac{1-ez}{1+ez}\frac{t}{1-t},
 \qquad m_V=\frac{1-\ell/p_V}{\sigma s(V)-1}.
\end{equation}

For $\lambda_t>0$ this reduces to $m_V^2\lambda_t\le-(1+2m_V)$. Thus the line $\eta=1+m_V\lambda$ enters the region bounded by the parabola $\eta^2=1-\lambda$ at $(0,1)$ precisely when its slope is below the tangent slope $-1/2$. In that case the allowed interval ends at the second intersection,
\[
 0<\lambda_t\le\lambda_{t_V}
 =-\frac{1+2m_V}{m_V^2}
 =1-\left(1+\frac{1}{m_V}\right)^2 .
\]

We now choose $k$ so that the interval is nonempty at every regular endpoint. At $X$ the slope condition is $2p_C>p_X[1+s(X)]$. At a regular $R$ it gives $2k>p_R[1-s(R)]$, and at a regular $Y$ it gives $2k<p_Y[1-s(Y)]$. To see that these requirements are compatible, project the no-signaling equality onto the diagonal, $p_C+p_Rs(R)=p_Xs(X)+p_Ys(Y)$. Since each arm has total weight one,
\begin{align}
 p_Y[1-s(Y)]-p_R[1-s(R)]&=p_X[s(X)-1]>0,\\
 2p_C-p_X[1+s(X)]&=p_Y[1+s(Y)]-p_R[1+s(R)]>0 .
 \label{eq:contact-weight-identities}
\end{align}
The last inequality is strict because at most one of $R,Y$ is a contact. Thus $X$ already satisfies the slope condition, and we can take
\begin{equation}
 p_R[1-s(R)]\le 2k\le p_Y[1-s(Y)] .
 \label{eq:contact-weight-interval}
\end{equation}
If $R,Y$ are regular, take the midpoint. If $R$ is a contact, $s(R)=-1$ and we take $k=p_R$ at the lower bound. If $Y$ is a contact, $s(Y)=-1$ and we take $k=p_Y$ at the upper bound. A second contact then loses the same fraction $t$ as $C$ and stays on the ellipse at $z_t$. The bound at each regular endpoint is strict, so all regular endpoints enter the ellipse for sufficiently small $t>0$. Corollary~\ref{cor:disk-refinement} gives $Q_t\in\mathcal H_{\rm A}\subseteq\conv\mH_{222}$. Equation~\eqref{eq:contact-pair-remainder} therefore decomposes the nonlocal $P$ with positive local weight $t(p_C+k)$, proving necessity.

Figure~\ref{fig:contact-pair-subtraction}(c) shows the largest subtraction for this $k$, given by $t_*=\min_{V\ {\rm regular}}t_V$. Each return has $0<\lambda_{t_V}\le1$, with $\lambda=1$ at collapse. Up to the first return all endpoints stay in the probability square, so no weight $p_V-t\ell$ can vanish there. Its endpoint would otherwise diverge since $\boldsymbol V\ne\sigma\boldsymbol d$. A return at collapse would make $Q_{t_*}$ and hence $P$ local. Thus $t_*$ is attained before collapse.

\newpage
\section{Determine the quantum set}
\label{sec:quantum-recovery}
\setcounter{equation}{0}

A behavior $Q\in\Q_{222}$ is quantum if it has a realization
\[
 p(ab|xy)=\langle\Omega|\frac{1+(-1)^a\sA_x}2\otimes \frac{1+(-1)^b\sB_y}2|\Omega\rangle
\]
in terms of a pure bipartite state $|\Omega\rangle$ on which local binary observables $\sA_x,\sB_y$ are measured.  The quantum set  includes shared classical randomness and limits of finite-dimensional realizations. Let $\mathcal R_{222}=\C$ denote the set of behaviors realized by one real pure two-qubit state and two real rank-one projective measurements at each site. Coincident and outcome-reversed measurement pairs are allowed. In local real Schmidt bases the observables lie in the $xz$ plane
\begin{align}
 \widehat B_y=\cos\beta_y \sigma_z+\sin\beta_y \sigma_x,\quad
 \widehat A_x=\cos\alpha_x \sigma_z+\sin\alpha_x \sigma_x,
\end{align}
where $\sigma_x=\left(\begin{smallmatrix}0&1\\1&0\end{smallmatrix}\right)$,
$\sigma_z=\left(\begin{smallmatrix}1&0\\0&-1\end{smallmatrix}\right)$ are Pauli matrices, while the pure real state reads
\begin{equation}
 |\psi_\gamma\rangle=\cos\frac\gamma2|00\rangle+\sin\frac\gamma2|11\rangle,
 \quad 0\le\gamma\le\pi/2,
 \end{equation}
giving the parametrization
\begin{align}
\langle A_x\rangle&=\cos\gamma\cos\alpha_x,\quad \langle B_y\rangle=\cos\gamma\cos\beta_y,
 \quad \langle A_xB_y\rangle=\cos\beta_y\cos\alpha_x+
       \sin\gamma\sin\beta_y\sin\alpha_x.
 \label{core}
\end{align}
An extreme behavior $P\in\Q$ is irreducible by classical mixing, i.e., $P=tP_1+(1-t)P_2$ with $P_1,P_2\in\Q$ and $0<t<1$ forces $P_1=P_2=P$.

\subsection{Qubit model for a saturated cross}
\label{sec:fixed-pair-qubit}

For a cross saturating Alice's uncertainty relation at $|z|<1$, each endpoint on the ellipse gives a pure conditional state $|\psi_{b|y}\rangle$ on the real Bloch circle. Its Bloch vector projects onto $A_0$ and $A_1$ to give the two observed averages. The coordinate map preserves ratios along each arm, so the two ensembles retain their weights $p_B(b|y)$ and have the same mean state $\rho_A$.
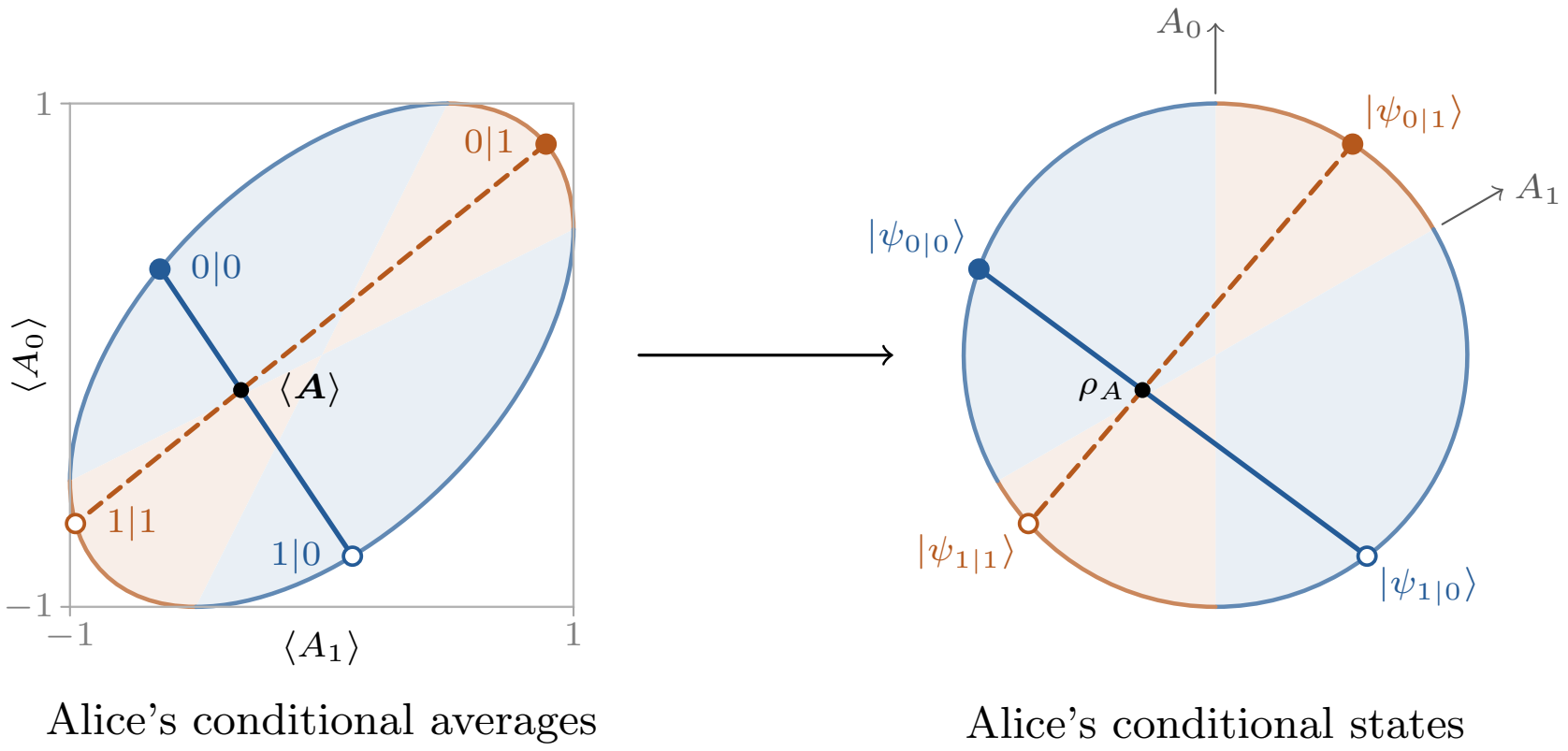
\begin{figure}[!htbp]
\centering
\begin{tikzpicture}[x=1.78cm,y=1.78cm,font=\scriptsize,inner sep=2pt,line cap=round]
  \foreach \panel/\offset in {0/0,1/3.55}{
    \begin{scope}[shift={(\offset,0)}]
      \ifnum\panel=0
        \drawUPellipse{.5}
        \drawCHSHcrossAxes
      \else
        \begin{scope}[cm={0,1,1,0,(0,0)}]
          \foreach \lo/\hi/\ink in {0/60/UPorange,60/180/UPblue,180/240/UPorange,240/360/UPblue}{
            \fill[\ink!10] (0,0)--(\lo:1) arc (\lo:\hi:1)--cycle;
            \draw[\ink!72,line width=.85pt] (\lo:1) arc (\lo:\hi:1);
          }
        \end{scope}
        \draw[->,black!65] (90:1.04)--(90:1.32) node[left] {$A_0$};
        \draw[->,black!65] (30:1.04)--(30:1.32) node[right] {$A_1$};
      \fi
      \foreach \point/\ang in {bluezero/-70,blueone/143,orangezero/33,orangeone/-132}{
        \ifnum\panel=0
          \coordinate (\point) at ({cos(\ang-60)},{cos(\ang)});
        \else
          \coordinate (\point) at ({sin(\ang)},{cos(\ang)});
        \fi
      }
      \draw[UPblue,line width=1pt,name path=ensembleblue] (bluezero)--(blueone);
      \draw[UPorange,line width=.95pt,dash pattern=on 3pt off 2pt,name path=ensembleorange] (orangezero)--(orangeone);
      \path[name intersections={of=ensembleblue and ensembleorange,by=ensemblemean}];
      \foreach \point/\event/\ink/\face/\ellpos/\diskpos in {
        bluezero/{0|0}/UPblue/UPblue/right/above left,
        blueone/{1|0}/UPblue/white/left/below right,
        orangezero/{0|1}/UPorange/UPorange/left/above right,
        orangeone/{1|1}/UPorange/white/right/below left}{
        \filldraw[draw=\ink,fill=\face,line width=.7pt] (\point) circle[radius=1.8pt];
        \ifnum\panel=0
          \node[\ellpos=4pt,text=\ink] at (\point) {$\event$};
        \else
          \node[\diskpos,text=\ink] at (\point) {$|\psi_{\event}\rangle$};
        \fi
      }
      \fill (ensemblemean) circle[radius=1.6pt];
      \ifnum\panel=0
        \node[right=5pt] at (ensemblemean) {$\langle\bA\rangle$};
        \node[font=\small] at (0,-1.46) {Alice's conditional averages};
      \else
        \node[left,xshift=-1pt] at (ensemblemean) {$\rho_A$};
        \node[font=\small] at (0,-1.46) {Alice's conditional states};
      \fi
    \end{scope}
  }
  \draw[->,semithick] (1.26,0)--(2.27,0);
\end{tikzpicture}
\caption{Alice's saturated cross on the uncertainty ellipse (left) and the corresponding ensembles on the real Bloch circle (right). Each endpoint $b|y$ gives the two averages of the pure state $|\psi_{b|y}\rangle$. The solid and dashed chords represent Bob's settings $y=0$ and $y=1$. Their intersection in the disk gives the common mean state $\rho_A$.}
\label{fig:conditional-ensembles}
\end{figure}

\begin{lemma}[Nonlocal UP-saturating cross admits a quantum model]\label{lem:saturated-family-identity}
For a nonlocal cross $\{\langle \bA\rangle_{b|y}\}$ saturating Alice's UR at a common overlap $|z|<1$, i.e.,
$\langle \bA\rangle_{b|y}\cdot T_z^{-1}\cdot\langle \bA\rangle_{b|y}=1$ holds for all events $b|y$,
 there exists a two-qubit model with a real two-qubit pure state $|\Psi\rangle$ and local qubit observables $\hat A_x,\hat B_y$ such that
\begin{equation}
p(ab|xy)=\langle\Psi|\frac{1+(-1)^a\hat A_x}2\otimes \frac{1+(-1)^b\hat B_y}2|\Psi\rangle=p_B(b|y)\frac{1+(-1)^a\langle A_x\rangle_{b|y}}2.
\end{equation}
\end{lemma}

\begin{proof}
 In the $xz$ plane we take two ideal qubit observables $\widehat A_0=\sigma_z$ and $\widehat A_1=\sqrt{1-z^2}\,\sigma_x+z\sigma_z$ and denote $\hat{\bA}=(\hat A_0,\hat A_1)$. Due to UR for each conditional averages, we can assign to each endpoint a pure state 
\begin{equation}
|\psi_{b|y}\rangle\langle\psi_{b|y}|=\frac{I+\langle \bA\rangle_{b|y}\cdot T_z^{-1}\cdot \hat{\bA}}2
 \label{eq:general-extremality-data-circle}
\end{equation}
as $(\langle \bA\rangle_{b|y}\cdot T_z^{-1}\cdot \hat{\bA})^2=\langle \bA\rangle_{b|y}\cdot T_z^{-1}\cdot\langle \bA\rangle_{b|y}=1$. Local data can be readily checked $\langle\bA\rangle_{b|y}=\langle\psi_{b|y}|\hat{\bA}|\psi_{b|y}\rangle$. No-signaling ensures that we have a local density matrix 
\begin{equation}
\rho_A=\sum_{b}p_B(b|y)|\psi_{b|y}\rangle\langle\psi_{b|y}|=\frac{I+\langle \bA\rangle\cdot T_z^{-1}\cdot \hat{\bA}}2
\end{equation}
independently of $y$. The four subnormalized states $p_B(b|y)|\psi_{b|y}\rangle\langle\psi_{b|y}|$ form the steering assemblage that Bob prepares on Alice's side~\cite{Skrzypczyk2014}.

Let $M_y$ have columns $\sqrt{p_B(b|y)}|\psi_{b|y}\rangle$, as in Sec.~\ref{sec:cross-reduction}. The identity $M_0M_0^T=M_1M_1^T=\rho_A$ says that the two pairs of real row vectors have the same inner products. The map taking each row of $M_0$ to the corresponding row of $M_1$ is an isometry on their span and extends to an orthogonal map on $\mathbb R^2$. Hence $M_1=M_0O$, or equivalently
\begin{equation}
\sqrt{p_B(b|0)}|\psi_{b|0}\rangle=\sum_{b'}O_{bb'}\sqrt{p_B(b'|1)}|\psi_{b'|1}\rangle.
\end{equation}
By the Hughston--Jozsa--Wootters theorem~\cite{HJW}, Bob can prepare either ensemble by measuring his share of a single purification of $\rho_A$. Here we take
\begin{equation}
|\Psi\rangle=\sum_b\sqrt{p_B(b|0)}|\psi_{b|0}\rangle\otimes |b\rangle=\sum_{b'}\sqrt{p_B(b'|1)}|\psi_{b'|1}\rangle \otimes \sum_b O_{bb'}|b\rangle
\end{equation}
Bob measures the computational basis at $y=0$ and the orthonormal basis $\{\sum_b O_{bb'}|b\rangle\}_{b'=0,1}$ at $y=1$. In either basis the unnormalized conditional vector for outcome $b$ is precisely column $b$ of $M_y$, so the model reproduces each joint probability.
\end{proof}

For $P\in\mS_{222}$ the same construction works whenever Alice has a saturation witness $|z|<1$. At a zero-weight event use a zero column of $M_y$. If $\rho_A$ has rank one, both $M_y$ have rank one and the row isometry extends from a line to $\mathbb R^2$. Thus the construction covers local behaviors as well. If only Bob has a noncollapsed witness, exchange the parties.
It remains to consider collapsed witnesses $z,z_{\rm B}\in\{-1,1\}$ at both sites. At every active event, $\langle A_1\rangle_{b|y}=z\langle A_0\rangle_{b|y}$ and $\langle B_1\rangle_{a|x}=z_{\rm B}\langle B_0\rangle_{a|x}$. Multiplying the conditional probabilities by their event weights shows that each setting-one distribution is its setting-zero distribution with the prescribed outcome relabelling. Thus the entire table follows from $p(ab|00)$. The real state $\sum_{a,b}\sqrt{p(ab|00)}\,|ab\rangle$ realizes it with $\hat A_0=\hat B_0=\sigma_z$, $\hat A_1=z\sigma_z$ and $\hat B_1=z_{\rm B}\sigma_z$. This proves $\mS_{222}\subseteq\mathcal R_{222}$.

Conversely, in every realization from $\mathcal R_{222}$ a rank-one outcome prepares a real pure conditional state whenever its probability is positive. Its unit Bloch vector lies in the same real plane as the two local measurement axes. Its projections therefore lie on their uncertainty ellipse, or on the collapsed segment if the axes coincide up to sign. This holds at both sites, which proves $\mathcal R_{222}\subseteq\mS_{222}$. Combining Corollary~\ref{cor:disk-refinement} with $\mS_{222}=\mathcal R_{222}$ gives
\[
 \conv\mH_{222}=\conv\mS_{222}=\conv\mathcal R_{222}=\Q_{222},
\]
where the last equality is the standard real-qubit reduction for two binary measurements per party~\cite{Masanes,Barizien}.

\subsection{Identification with the Barizien-Bancal condition and proof of MNK conjecture for quantum extremals}
\label{sec:bb-equivalence-proof}

Earlier work by Ishizaka~\cite{Ishizaka2018} proposed an extremality criterion based on coincident bounds on a remote-outcome guessing probability, supported by numerical evidence. Mikos-Nuszkiewicz and Kaniewski~\cite{MikosKaniewski2023} then conjectured an entanglement threshold for fixed measurement directions. 
Barizien and Bancal~\cite{Barizien} characterized nonlocal quantum extremality by full alternation. Let $P$ be a nonlocal behavior with a real pure two-qubit realization as in Eq.~\eqref{core}. Measure $\alpha_x$ and $\beta_y$ from the Schmidt $Z$ axis. By relabeling outcomes and, if necessary, interchanging Alice's settings, take $0\le\alpha_0<\alpha_1<\pi$ and $0\le\beta_y<\pi$. The CHSH labels of $P$ refer to this choice. When Bob obtains $b$ at setting $y$, the BB direction is Alice's conditional Bloch vector multiplied by $(-1)^b$. Its angle from the Schmidt axis is
\begin{equation}
 \widetilde\beta_y^{\,b}
 =2\arctan\!\left[\tan\frac{\beta_y}{2}
                    \left(\tan\frac{\gamma}{2}\right)^{(-1)^b}\right],\label{eq:bb-modified-direction}
\end{equation}
where $0<\gamma\le\pi/2$. Write $[\,\cdot\,]_\pi$ for the representative of an axis in $[0,\pi)$. In these coordinates $\widetilde\beta_y^{\,b}\in[0,\pi)$, so $[\widetilde\beta_y^{\,b}]_\pi=\widetilde\beta_y^{\,b}$ and $\cos(\widetilde\beta_y^{\,b}-\alpha_x)=(-1)^b\langle A_x\rangle_{b|y}$.

\begin{lemma}[BB full alternation and the UP-saturation pattern]
\label{lem:bb-full-alternation}
BB full alternation~\cite{Barizien} requires the axes of both outcomes of one Bob setting to lie on the closed arc of increasing angles from $\alpha_0$ to $\alpha_1$ and both axes of his other setting to lie on the complementary closed arc. This is equivalent to the UP-saturation pattern $g_-[b|y_P]=z=g_+[b|\bar y_P]$ for $b=0,1$, with $z=\cos(\alpha_1-\alpha_0)$. In the representatives $[\,\cdot\,]_\pi$, the cyclic order reads
\begin{equation}
 \begin{aligned}
  0\le\alpha_0\le[\widetilde\beta_{y_P}^{\,b}]_\pi
    \le\alpha_1\le[\widetilde\beta_{\bar y_P}^{\,b'}]_\pi<\pi
    &\qquad(\beta_{y_P}<\beta_{\bar y_P}),\\
  0\le[\widetilde\beta_{\bar y_P}^{\,b'}]_\pi\le\alpha_0
    \le[\widetilde\beta_{y_P}^{\,b}]_\pi\le\alpha_1<\pi
    &\qquad(\beta_{\bar y_P}<\beta_{y_P}).
 \end{aligned}
 \label{eq:bb-full-alternation}
\end{equation}
The same row holds for every outcome pair $(b,b')$.
\end{lemma}

\begin{figure}[tbp]
\centering
\begin{tikzpicture}[font=\small,line cap=round,inner sep=2pt]
  \def\bbtheta{67}
  \def\bbmarkedangle{113}
  \def\bboutcomes{0/0/18/UPblue/UPblue,1/0/47/UPblue/white,
                  0/1/\bbmarkedangle/UPorange/UPorange,1/1/141/UPorange/white}
  \def\bbsector#1#2#3{\fill[#3!10] (0,0)--({90-(#1)}:1) arc ({90-(#1)}:{90-(#2)}:1)--cycle;
    \draw[#3!72,line width=.85pt] ({90-(#1)}:1) arc ({90-(#1)}:{90-(#2)}:1);}
  \begin{scope}[x=2.12cm,y=2.12cm,shift={(-.30,0)}]
    \bbsector{0}{\bbtheta}{UPorange}
    \bbsector{\bbtheta}{180}{UPblue}
    \draw[black!48,thin] (0,-1)--(0,1) (0,0)--({90-\bbtheta}:1);
    \foreach \b/\y/\ang/\ink/\face in \bboutcomes{
      \filldraw[draw=\ink,fill=\face,line width=.75pt] ({90-\ang}:1) circle[radius=1.8pt];
      \node[text=\ink] at ({90-\ang}:1.22) {$\widetilde\beta_{\y}^{\,\b}$};
    }
    \node[left] at (0,1) {$\alpha_0$};
    \node[left] at (0,-1) {$\alpha_0+\pi$};
    \node[right] at ({90-\bbtheta}:1.04) {$\alpha_1$};
    \node[text=UPorange] at (58:.59) {$g_-=z$};
    \node[text=UPblue] at (-37:.54) {$g_+=z$};
  \end{scope}
  \begin{scope}[shift={(6.1,0)},x=2.12cm,y=2.12cm]
    \bbsector{0}{\bbtheta}{UPorange}
    \bbsector{\bbtheta}{180}{UPblue}
    \bbsector{180}{180+\bbtheta}{UPorange}
    \bbsector{180+\bbtheta}{360}{UPblue}
    \draw[->,black!65,thin] (90:1.04)--(90:1.27) node[left] {$A_0$};
    \draw[->,black!65,thin] ({90-\bbtheta}:1.04)--({90-\bbtheta}:1.27) node[right] {$A_1$};
    \foreach \b/\y/\ang/\ink/\face in \bboutcomes{
      \pgfmathsetmacro{\bbphi}{\ang+180*\b}
      \coordinate (event\b\y) at ({90-\bbphi}:1);
      \ifnum\b=1
        \coordinate (modified\y) at ({90-\ang}:1);
        \draw[->,\ink!75,densely dotted,line width=.6pt,shorten >=2.8pt]
          (modified\y)--(event1\y);
        \draw[draw=\ink,fill=white,line width=.65pt] (modified\y)
          ++(-1.65pt,-1.65pt) rectangle ++(3.3pt,3.3pt);
        \node[text=\ink] at ({90-\ang}:1.21) {$\widetilde\beta_{\y}^{\,1}$};
      \fi
    }
    \draw[black!38,thin] (0,.32)--(0,0)--(event01);
    \draw[->,black!65,thin] (90:.19) arc (90:{90-\bbmarkedangle}:.19);
    \fill[black!55] (0,0) circle[radius=1pt];
    \draw[UPblue,line width=1pt,name path=BBblue] (event00)--(event10);
    \draw[UPorange,line width=1pt,dashed,name path=BBorange] (event01)--(event11);
    \path[name intersections={of=BBblue and BBorange,by=BBmean}];
    \fill (BBmean) circle[radius=1.45pt];
    \node[right=4pt,yshift=3pt] at (BBmean) {$\rho_A$};
    \foreach \b/\y/\ang/\ink/\face in \bboutcomes{
      \filldraw[draw=\ink,fill=\face,line width=.75pt] (event\b\y) circle[radius=1.8pt];
      \node[text=\ink] at ({90-\ang-180*\b}:1.19) {$\phi_{\b|\y}$};
    }
  \end{scope}
  \node at (.25,-2.78) {(a) BB directions modulo $\pi$};
  \node at (6.1,-2.78) {(b) Alice's real Bloch disk};
\end{tikzpicture}
\caption{Identification of UP-saturation pattern and full alternation conditions. (a) Reading clockwise from $\alpha_0$, both modified directions for $y=0$ lie before $\alpha_1$ and both for $y=1$ lie after it. Filled and open circles denote $b=0$ and $b=1$. (b) The squares repeat the two modified directions $\widetilde\beta_y^{\,1}$ from (a). Dotted arrows reflect them through the disk origin to the open circles at $\phi_{1|y}$. The $b=0$ directions are unchanged. Each $\phi_{b|y}$ is measured clockwise from $A_0$ to the Bloch vector of $|\psi_{b|y}\rangle$. The curved arrow marks $\phi_{0|1}$. The blue chord joins opposite orange arcs ($g_-=z$) and the orange chord joins opposite blue arcs ($g_+=z$). Both ensembles have mean state $\rho_A$.}
\label{fig:bb-alternation-cross}
\end{figure}
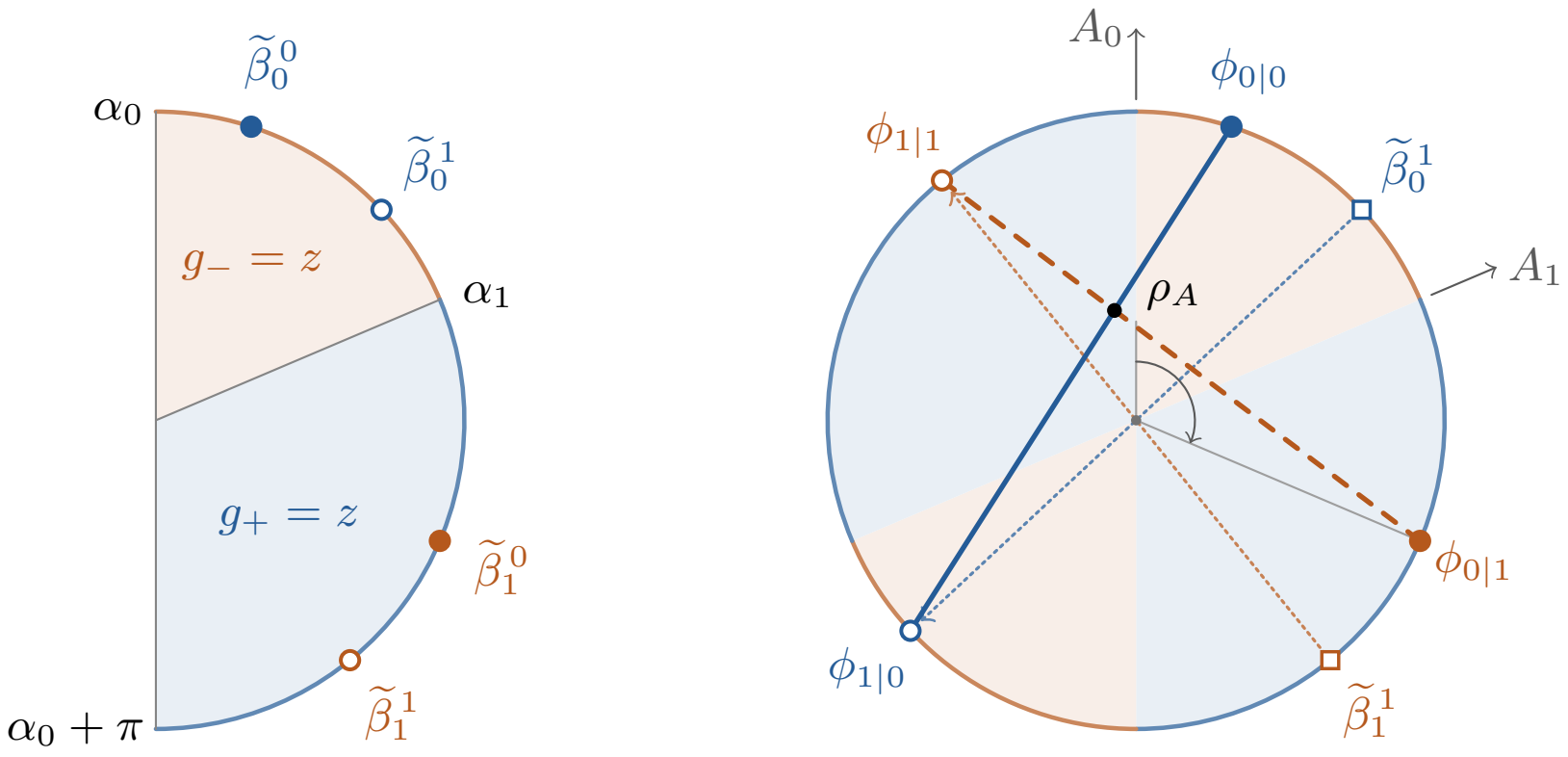

\begin{proof}
Read the circle of axes from $A_0$ to $-A_0$, identifying antipodal directions. Figure~\ref{fig:bb-alternation-cross}(a) shows the usual BB order for $y_P=0$ with the complementary axes above $\alpha_1$. In panel (b) the filled circles give the $b=0$ directions. Reflecting the open circles through the origin gives the squares for $b=1$.

To identify the two arcs with the UP bounds, let $\phi_{b|y}$ be the angle of Alice's conditional Bloch vector from $A_0$ and put $\theta=\alpha_1-\alpha_0$. Then $z=\cos\theta$ and $\langle A_x\rangle_{b|y}=\cos(\phi_{b|y}-x\theta)$. Reflection adds $b\pi$ to $\alpha_0+\phi_{b|y}$ to give $\widetilde\beta_y^{\,b}$ modulo $2\pi$. The two sine factors therefore have the same product before and after reflection. The cosine difference formula gives
\begin{equation}
 \prod_{x=0}^1\sin(\widetilde\beta_y^{\,b}-\alpha_x)
 =\sin\phi_{b|y}\sin(\phi_{b|y}-\theta)
 =z-\langle A_0\rangle_{b|y}\langle A_1\rangle_{b|y}.
 \label{eq:bb-up-arc}
\end{equation}
The product is nonpositive between $\alpha_0$ and $\alpha_1$ and nonnegative on the complementary arc. Its absolute value is $\delta_{b|y}A_0\,\delta_{b|y}A_1$. Thus the first closed arc gives $g_-[b|y]=z$ and the complementary closed arc gives $g_+[b|y]=z$. At either Alice axis the product vanishes and both bounds equal $z$, accounting for the weak inequalities in Eq.~\eqref{eq:bb-full-alternation}. Full alternation is therefore equivalent to assigning the lower bound to both outcomes of one setting and the upper bound to both outcomes of the other. Equation~\eqref{eq:chsh-excludes-chain} fixes the lower-bound setting as $y_P$, giving
\begin{equation}
 g_-[0|y_P]=g_-[1|y_P]=z=g_+[0|\bar y_P]=g_+[1|\bar y_P].
 \label{eq:bb-up-full-alternation}
\end{equation}

It remains to locate the complementary axes relative to the cut at zero. The Bob axes are distinct by nonlocality. For each fixed outcome, Eq.~\eqref{eq:bb-modified-direction} increases strictly with $\beta_y$. If $\beta_{\bar y_P}>\beta_{y_P}$, each complementary axis lies strictly above the $y_P$ axis for the same outcome and hence above $\alpha_0$. It must then lie at or above $\alpha_1$. If $\beta_{\bar y_P}<\beta_{y_P}$, each complementary axis lies strictly below its partner and hence below $\alpha_1$. It must then lie at or below $\alpha_0$. These are the two readings of the same cyclic order in Eq.~\eqref{eq:bb-full-alternation}.
\end{proof}

\begin{lemma}[MNK criterion for extremality~\cite{MikosKaniewski2023}]
\label{lem:mnk-extremality}
Let $P$ be a nonlocal behavior with a real pure two-qubit realization as in Eq.~\eqref{core}. Its Schmidt angle satisfies $0<\gamma\le\pi/2$ and Alice's measurement overlap is $z=\cos(\alpha_1-\alpha_0)$. Consider the two conditions of Conjecture~2 in Ref.~\cite{MikosKaniewski2023}.

\emph{(M) Measurements are nontrivial enough.} Keep the four measurements fixed and set $\gamma=\pi/2$. The correlators $\langle A_xB_y\rangle=\cos(\alpha_x-\beta_y)$ of this maximally entangled realization saturate the Tsirelson--Landau--Masanes inequality,
\[
 \bigl|\langle A_0B_0\rangle\langle A_0B_1\rangle
       -\langle A_1B_0\rangle\langle A_1B_1\rangle\bigr|
 =\sum_{x=0}^1\sqrt{(1-\langle A_xB_0\rangle^2)(1-\langle A_xB_1\rangle^2)} .
\]

\emph{(S) State is entangled enough.} The Schmidt angle of $P$ satisfies
\begin{equation}
 \sin\gamma\ge\max_{\substack{x,y\\|\cos\alpha_x\cos\beta_y|<1}}
 \left\{
 \frac{\sin\alpha_x\sin\beta_y}{1-\cos\alpha_x\cos\beta_y},\,
 \frac{-\sin\alpha_x\sin\beta_y}{1+\cos\alpha_x\cos\beta_y}
 \right\}.
\label{eq:mnk-state-threshold}
\end{equation}
Conditions \textup{(M)} and \textup{(S)} hold together if and only if $g_-[b|y_P]=z=g_+[b|\bar y_P]$ for both $b=0,1$, where the violated CHSH inequality fixes $y_P$. Thus they characterize the nonlocal extreme quantum behaviors.
\end{lemma}

\begin{proof}
Each Bob outcome prepares a real pure state, so each endpoint $\langle\bA\rangle_{b|y}$ saturates Alice's ellipse relation~\eqref{eq:ellipse} at $z=\cos(\alpha_1-\alpha_0)$. Nonlocality gives $|z|<1$ and $p_B(b|y)>0$. The diameter through the two contacts of $A_x$ has equation $\langle A_{\bar x}\rangle=z\langle A_x\rangle$, where $\bar x=1-x$. At any endpoint of the ellipse, equality in Eq.~\eqref{eq:ellipse} gives
\begin{equation}
 \prod_{x=0}^1\bigl(\langle A_{\bar x}\rangle_{b|y}-z\langle A_x\rangle_{b|y}\bigr)
 =(1-z^2)\bigl(\langle A_0\rangle_{b|y}\langle A_1\rangle_{b|y}-z\bigr).
 \label{eq:mnk-endpoint-branch}
\end{equation}
A positive product gives $g_-[b|y]=z$, a negative product gives $g_+[b|y]=z$, and at a contact both bounds equal $z$. Opposite sectors therefore carry the same bound.

For the cross of $P$, conditioning Eq.~\eqref{core} gives
\begin{equation}
 2(-1)^b p_B(b|y)\langle A_x\rangle_{b|y}
 =\sin\gamma\sin\beta_y\sin\alpha_x
  +\bigl(\cos\beta_y+(-1)^b\cos\gamma\bigr)\cos\alpha_x .
 \label{eq:mnk-conditional-averages}
\end{equation}
Subtract $z$ times the equation for $x$ from the equation for $\bar x$ and multiply the results for $b=0,1$. Clearing the denominators in Eq.~\eqref{eq:mnk-state-threshold} then gives
\begin{equation}
\begin{aligned}
 \mathrm{(S)}\quad\Longleftrightarrow\quad
 0&\le \sin^2\gamma-
       \bigl(\sin\gamma\cos\alpha_x\cos\beta_y+\sin\alpha_x\sin\beta_y\bigr)^2\\
  &=\bigl(\sin\gamma\sin\beta_y\cos\alpha_x-\cos\beta_y\sin\alpha_x\bigr)^2
       -\cos^2\gamma\sin^2\alpha_x\\
  &=-\frac{4p_B(0|y)p_B(1|y)}{1-z^2}
       \prod_{b=0}^1\bigl(\langle A_{\bar x}\rangle_{b|y}
                          -z\langle A_x\rangle_{b|y}\bigr)
       \qquad\text{for every }x,y .
\end{aligned}
\label{eq:mnk-outcome-product}
\end{equation}
For a pair omitted from the maximum in (S), $|\cos\alpha_x\cos\beta_y|=1$ and the first line vanishes identically. The last line shows that (S) holds exactly when the two endpoints of each arm lie on opposite closed sides of each contact diameter. Equivalently, after reflecting $\langle\bA\rangle_{1|y}$ through the origin, the two signed endpoints lie in a common closed sector. This constrains each arm separately, so the two settings could still have the same bound. See Fig.~\ref{fig:mnk-sector-transfer}(a).
 
 \begin{figure}[htbp]
\centering
\begin{tikzpicture}[x=1.8cm,y=1.8cm,font=\small,inner sep=2pt,line cap=round,
  contact/.style={black!48,line width=.45pt},
  arm zero/.style={UPblue,line width=1pt},
  arm one/.style={UPorange,line width=1pt,dashed}]
  \def\mnkalpha{8}
  \def\mnktheta{67}
  \def\mnkgamma{60}
  \pgfmathsetmacro{\mnkz}{cos(\mnktheta)}
  \def\mnkpoints{\foreach \setting/\betaangle in {zero/40,one/128}{
      \pgfmathsetmacro{\maxangle}{\betaangle-\mnkalpha}
      \pgfmathsetmacro{\zerodir}{2*atan(tan(\betaangle/2)*tan(\mnkgamma/2))-\mnkalpha}
      \pgfmathsetmacro{\onedir}{2*atan(tan(\betaangle/2)/tan(\mnkgamma/2))-\mnkalpha+180}
      \foreach \markname/\anglevalue in {max/\maxangle,zero/\zerodir,one/\onedir}
        \coordinate (\setting-\markname) at ({cos(\anglevalue-\mnktheta)},{cos(\anglevalue)});
    }}
  \def\mnkframe{\drawUPellipse{\mnkz}
    \draw[contact] (-1,-\mnkz)--(1,\mnkz) (-\mnkz,-1)--(\mnkz,1);}
  \def\mnkdiamond#1#2{\fill[#2] (#1) ++(0,2.7pt)--++(2.7pt,-2.7pt)--++(-2.7pt,-2.7pt)--++(-2.7pt,2.7pt)--cycle;}
  \begin{scope}
    \mnkframe \mnkpoints
    \foreach \setting/\ink in {zero/UPblue,one/UPorange}{
      \draw[arm \setting] (\setting-zero)--(\setting-one);
      \fill[\ink] (\setting-zero) circle[radius=1.8pt];
      \draw[\ink,fill=white,line width=.8pt] (\setting-one) circle[radius=1.8pt];
    }
    \fill ({cos(\mnkgamma)*cos(\mnkalpha+\mnktheta)},{cos(\mnkgamma)*cos(\mnkalpha)}) circle[radius=1.3pt];
    \node[above] at (\mnkz,1) {$A_0$};
    \node[right] at (1,\mnkz) {$A_1$};
    \node at (0,-1.35) {(a) (S) at the given $\gamma$};
  \end{scope}
  \begin{scope}[shift={(3.03,0)}]
    \mnkframe \mnkpoints
    \foreach \setting/\ink in {zero/UPblue,one/UPorange}{
      \coordinate (antipode) at ($(0,0)!-1!(\setting-max)$);
      \draw[arm \setting] (antipode)--(\setting-max);
      \draw[\ink,fill=white,line width=.8pt] (antipode) circle[radius=1.8pt];
      \mnkdiamond{\setting-max}{\ink}
    }
    \fill (0,0) circle[radius=1.3pt];
    \node[above right,text=UPblue] at (zero-max) {$y=0$};
    \node[below right,text=UPorange] at (one-max) {$y=1$};
    \node at (0,-1.35) {(b) (M) at $\gamma=\pi/2$};
  \end{scope}
  \begin{scope}[shift={(5.87,.33)},x=2.45cm,y=2.45cm]
    \mnkpoints
    \begin{scope}[cm={\mnkz,1,{sin(\mnktheta)},0,(0,0)}]
      \fill[UPblue!10] (0,0)--(\mnktheta:1) arc (\mnktheta:180:1)--cycle;
      \draw[UPblue!72,line width=.85pt] (\mnktheta:1) arc (\mnktheta:180:1);
    \end{scope}
    \coordinate (reflected) at ($(0,0)!-1!(one-one)$);
    \draw[contact] (-\mnkz,-1)--(0,0)--(1,\mnkz);
    \draw[UPorange!70,thin] (0,0)--(reflected) (0,0)--(one-zero);
    \draw[black!60,thin,name path=mnkchord] (reflected)--(one-zero);
    \draw[UPorange,line width=.85pt,name path=mnkray] (0,0)--(one-max);
    \path[name intersections={of=mnkray and mnkchord,by=mnkweighted}];
    \fill (mnkweighted) circle[radius=1.15pt];
    \fill (0,0) circle[radius=1.3pt];
    \fill[UPorange] (one-zero) circle[radius=1.8pt];
    \draw[UPorange,fill=white,line width=.8pt] (reflected) circle[radius=1.8pt];
    \mnkdiamond{one-max}{UPorange}
    \node[right=2pt] at (one-zero) {$\langle\bA\rangle_{0|1}$};
    \node[below right=3pt] at (reflected) {$-\langle\bA\rangle_{1|1}$};
    \node[above left] at (0,0) {$0$};
    \node at (.26,-1.235) {(c) Sector for $y=1$};
  \end{scope}
\end{tikzpicture}
\caption{The MNK conditions for fixed measurement axes (Lemma~\ref{lem:mnk-extremality}). (a) At the given Schmidt angle, (S) requires each arm to meet both gray contact diameters, possibly at an endpoint. (b) At maximal entanglement the arms are diameters. Condition (M) assigns one to the orange arcs ($g_-=z$) and the other to the blue arcs ($g_+=z$). Diamonds mark their $b=0$ endpoints. (c) Reflecting the $b=1$ endpoint of the orange arm puts it in the same blue sector as the $b=0$ endpoint. By Eq.~\eqref{eq:mnk-sector-transfer}, the ray to the diamond from (b) meets the segment between the signed endpoints at the marked interior point.}
\label{fig:mnk-sector-transfer}
\end{figure}
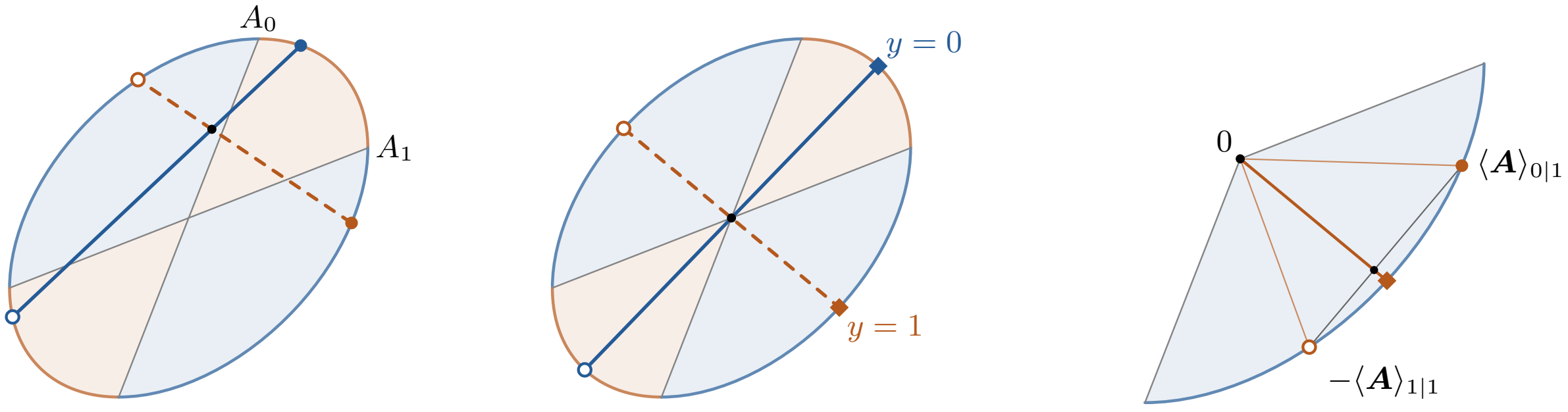

At $\gamma=\pi/2$, the $b=0$ endpoint of arm $y$ has components $\cos(\alpha_x-\beta_y)$ and the $b=1$ endpoint is its antipode. In (M), use $\cos(\alpha_x-\beta_0)\cos(\alpha_x-\beta_1)=\cos(\beta_0-\beta_1)-\sin(\alpha_x-\beta_0)\sin(\alpha_x-\beta_1)$. The common cosine cancels. Equality in the triangle inequality holds exactly when the two remaining products have opposite signs or one is zero. Hence
\begin{equation}
 \mathrm{(M)}\quad\Longleftrightarrow\quad
 0\ge\prod_{x,y}\sin(\alpha_x-\beta_y)
 =\prod_{y=0}^1
 \bigl[z-\cos(\alpha_0-\beta_y)\cos(\alpha_1-\beta_y)\bigr].
 \label{eq:mnk-max-entangled-correlators}
\end{equation}
By Eq.~\eqref{eq:mnk-endpoint-branch}, (M) allows one maximally entangled arm to take the lower bound and the other the upper bound, as in Fig.~\ref{fig:mnk-sector-transfer}(b). A zero factor means that the corresponding diameter passes through a contact and admits either bound.

For fixed $y$, the two vectors $2(-1)^b p_B(b|y)\langle\bA\rangle_{b|y}$ in Eq.~\eqref{eq:mnk-conditional-averages} have the same coefficient of $\sin\alpha_x$. Their coefficients of $\cos\alpha_x$ are $\cos\beta_y\pm\cos\gamma$. Replacing this coefficient by $\sin\gamma\cos\beta_y$ gives $\sin\gamma\cos(\alpha_x-\beta_y)$. For $0<\gamma<\pi/2$ the replacement lies strictly between the two values since $(1-\sin\gamma)|\cos\beta_y|<\cos\gamma$. At $\gamma=\pi/2$ the two signed endpoints coincide. Writing this interpolation in terms of the event weights gives
\begin{equation}
  \cos(\alpha_x-\beta_y)
 =\sum_{b=0}^1 p_B(b|y)\frac{\sin\gamma+2p_B(1-b|y)}{\sin\gamma(1+\sin\gamma)}
   (-1)^b\langle A_x\rangle_{b|y}.
 \label{eq:mnk-sector-transfer}
\end{equation}
Both coefficients are positive. Under (S), the two signed endpoints lie on the same closed side of each contact diameter. Their positive combination lies on that side too, and can lie on the diameter only when both signed endpoints lie on it. In Fig.~\ref{fig:mnk-sector-transfer}(c), dividing by the sum of the coefficients gives the marked point on the ray to the maximally entangled endpoint.

Assume (M) and (S). For each setting, the maximally entangled endpoint therefore gives the bound shared by the signed endpoints. If it is a contact, both signed endpoints lie on the contact diameter and either bound is available. Reflecting the $b=1$ endpoint back puts the two actual endpoints on opposite closed arcs of the assigned bound. By (M) the settings admit different bounds, and Eq.~\eqref{eq:chsh-excludes-chain} fixes the lower-bound setting as $y_P$.

Conversely, suppose the UP-saturation pattern holds. The two arms meet in their interiors and are noncollinear by Lemma~\ref{lem:cross-locality}, so their endpoints alternate around the ellipse. If both endpoints of an arm lay on the same closed arc of its assigned bound, an endpoint of the other arm would lie strictly between them, where only the first bound is attained. Each arm therefore joins opposite closed arcs of its assigned bound. Reflecting its $b=1$ endpoint puts the signed endpoints in the same sector, giving (S) by Eq.~\eqref{eq:mnk-outcome-product}. By Eq.~\eqref{eq:mnk-sector-transfer}, the maximally entangled endpoint lies in that sector as well. The two different assignments then give (M) by Eq.~\eqref{eq:mnk-max-entangled-correlators}. Theorem~\ref{thm:general-extremality} and Eq.~\eqref{eq:letter-recovery} give extremality in $\Q_{222}$ exactly for this pattern.
\end{proof}

The nonlocality hypothesis is essential. At $\gamma=\pi/2$ with $\widehat A_0=\widehat B_0=\sigma_z$ and $\widehat A_1=\widehat B_1=\sigma_x$, both (M) and (S) hold. The correlators are $(1,0,0,1)$ with zero marginals. Two independent shared fair bits, one for each setting, reproduce this behavior as a mixture of four deterministic vertices.

\newpage
\section{Encage the quantum correlations by local uncertainty}
\label{sec:gram-bell}
\setcounter{equation}{0}

For a strictly positive nonlocal extreme target $P$, its local data in terms of conditionals satisfy the UP-saturation pattern and denote its common value as the overlap $z$, i.e., $g_-[b|y_P]=g_+[b|\bar y_P]=z$, or equivalently
\begin{equation}
\frac{\langle A_0\rangle^P_{b|y}\langle A_1\rangle^P_{b|y}-z}
       {\delta_{b|y}A_0\,\delta_{b|y}A_1}
 ={(-1)^{y+y_P}},
 \end{equation}
 with $y_P$ comes from the unique CHSH inequality $S_{x_Py_Pz_P}\le 2$ violated by $P$. Alice is local data can also organized by two ensembles of pure single-qubit states $\{\{p_B(b|y),|\psi_{b|y}\rangle\}_b\}_y$
as in Sec.~\ref{sec:fixed-pair-qubit}, where 
\begin{equation}
|\psi_{b|y}\rangle\langle\psi_{b|y}|=\frac{I+\hat {\bA}\cdot \boldsymbol k_{b|y} }2,\quad  \hat{\bA}=(\hat A_0,\hat A_1)
\end{equation}
where
\begin{equation}
\boldsymbol k_{b|y}:=\begin{pmatrix}u_{b|y}\\v_{b|y}\end{pmatrix}
=T_z^{-1}\begin{pmatrix}\langle A_0\rangle^P_{b|y}\\\langle A_1\rangle^P_{b|y}\end{pmatrix},
\qquad T_z=\begin{pmatrix}1&z\\z&1\end{pmatrix},
\end{equation}
satisfying $1=\boldsymbol k_{b|y}^T T_z\boldsymbol k_{b|y}
   =u_{b|y}^2+v_{b|y}^2+2z u_{b|y}v_{b|y}$ and
\begin{equation}
\begin{aligned}
 u_{b|y}v_{b|y}
  &=\frac{\langle A_0\rangle^P_{b|y}\langle A_1\rangle^P_{b|y}-z}{1-z^2}
   =(-1)^{y+y_P}\frac{\delta_{b|y}A_0\,\delta_{b|y}A_1}{1-z^2},
\end{aligned}
\end{equation}
due to ellipse UR $\langle\bA\rangle_{b|y}\cdot T^{-1}_z\cdot\langle\bA\rangle_{b|y}=1$. From the following 2-qubit projection
 \begin{equation}
\hat \Pi_{b|y}=|\psi^\perp_{b|y}\rangle\langle\psi^\perp_{b|y}|\otimes\hat\Pi^B_{b|y}=\frac{I-\hat {\bA}\cdot \boldsymbol k_{b|y} }2\otimes\frac{I+(-1)^b \hat B_y}2
 \end{equation}  
we construct a general device-independent operators
\begin{equation}
\Pi_{b|y}=\frac{I-u_{b|y} \sA_0-v_{b|y}\sA_1 }2\otimes\frac{I+(-1)^b \mathsf B_y}2
\end{equation}
 in which $\sA_x, \mathsf B_y$ are general operators satisfying $\sA_x^2=I$ and $\mathsf B_y^2=I$. In general $\Pi_{b|y}$ will not be positive semidefinite and it holds
 \begin{equation}
 \Pi_{b|y}^2-\Pi_{b|y}=\frac{u_{b|y}^2+v_{b|y}^2-1+u_{b|y}v_{b|y}\{\sA_0,\sA_1\}}4\otimes \frac{I+(-1)^b \mathsf B_y}2=u_{b|y}v_{b|y}\frac{\{\sA_0,\sA_1\}-2z}4\otimes\frac{I+(-1)^b \sB_y}2
 \end{equation}
 so that
 \begin{eqnarray}
 \sum_{b,y}\frac{\Pi_{b|y}^2
                        -\Pi_{b|y}}
                       {\delta_{b|y}A_0\,\delta_{b|y}A_1}
 &=& \sum_{b,y}\frac{u_{b|y}v_{b|y}}{\delta_{b|y}A_0\,\delta_{b|y}A_1}\frac{\{\sA_0,\sA_1\}-2z}4\otimes \frac{I+(-1)^b \sB_y}2\\&=&\frac{\{\sA_0,\sA_1\}-2zI_A}{4(1-z^2)}
   \otimes\sum_{b,y}(-1)^{y+y_P}\frac{I+(-1)^b \sB_y}2=0
 \end{eqnarray}
Let $Q$ be a tested quantum behavior. Local dilation and purification allow us to use binary projective observables and a state $\{\sA_x,\sB_y,|\Omega\rangle\}$ such that
$$p_Q(ab|xy)=\langle\Omega|\frac{1+(-1)^a\sA_x}2\otimes\frac{1+(-1)^b\sB_y}2|\Omega\rangle.$$ The finite convex decomposition in Sec.~\ref{sec:fixed-pair-qubit} gives a finite realization also for every behavior in the closure. Therefore by denoting
\begin{equation}\label{X}
\mathsf X_P=\sum_{b,y} \frac{4\Pi_{b|y}}
      {\delta_{b|y}A_0\,\delta_{b|y}A_1}=\sum_{b,y} \frac{(1-u_{b|y}\sA_0-v_{b|y}\sA_1)(1+(-1)^b\sB_y)}
      {\delta_{b|y}A_0\,\delta_{b|y}A_1}
\end{equation}
we obtain
\begin{equation}\label{eq:letter-trace-test}
\langle \mathsf X_P\rangle^Q=4\sum_{b,y} \frac{\langle \Pi_{b|y}\rangle^Q}
      {\delta_{b|y}A_0\,\delta_{b|y}A_1}=4\sum_{b,y}
 \frac{\langle\Omega| \Pi_{b|y}^2 |\Omega\rangle}
      {\delta_{b|y}A_0\,\delta_{b|y}A_1}\ge0 .
\end{equation}

In the target realization, Bob's outcome $b|y$ prepares $|\psi_{b|y}\rangle$ on Alice's side, so $\hat\Pi_{b|y}|\Psi\rangle=0$ for every event. Hence $\langle\sX_P\rangle^P=0$.
Conversely, if $\langle\sX_P\rangle^Q=0$, each square in Eq.~\eqref{eq:letter-trace-test} vanishes, giving $\Pi_{b|y}|\Omega\rangle=0$ for every event, or equivalently
\[
 (u_{b|y}\sA_0+v_{b|y}\sA_1)|\Omega_{b|y}\rangle=|\Omega_{b|y}\rangle,\quad |\Omega_{b|y}\rangle=(I\otimes\Pi^B_{b|y})|\Omega\rangle.
\]
Applying the same linear combination once more we obtain
\begin{equation}
|\Omega_{b|y}\rangle= (u_{b|y} \sA_0+v_{b|y} \sA_1)^2|\Omega_{b|y}\rangle=\big((1-2zu_{b|y}v_{b|y})+u_{b|y}v_{b|y}\{\sA_0,\sA_1\}\big)|\Omega_{b|y}\rangle
\end{equation}
so that $\{\sA_0,\sA_1\}|\Omega_{b|y}\rangle=2z|\Omega_{b|y}\rangle$, since $u_{b|y}v_{b|y}\ne0$. As a result
\begin{eqnarray}
\langle \Omega_{b|y}|\boldsymbol{\sA}|\Omega_{b|y}\rangle&=&
 \frac12\langle \Omega_{b|y}|\{u_{b|y}\sA_0+v_{b|y}\sA_1,\boldsymbol{\sA}\}|\Omega_{b|y}\rangle
 =\boldsymbol k_{b|y}^T\cdot T_z\,\langle \Omega_{b|y}|\Omega_{b|y}\rangle
 =\langle \bA\rangle^P_{b|y}\,p_{\rm B}^Q(b|y).
 \label{eq:gram-bell-equality-means}
\end{eqnarray}
Equation~\eqref{eq:gram-bell-equality-means} also holds when $p_{\rm B}^Q(b|y)=0$, since then $|\Omega_{b|y}\rangle=0$. Summing over $b$ at each setting gives
\begin{equation}
 \langle\boldsymbol{\sA}\rangle^Q
 =\sum_b p_{\rm B}^Q(b|y)\langle\bA\rangle^P_{b|y},
 \qquad y=0,1 .
\end{equation}
Thus $\langle\boldsymbol{\sA}\rangle^Q$ lies on both arms of the target cross. Since $P$ is nonlocal, the arms are noncollinear by Lemma~\ref{lem:cross-locality} and intersect only at $\langle\bA\rangle^P$. On each arm the position of this center uniquely fixes the two weights, so $p_{\rm B}^Q(b|y)=p_{\rm B}^P(b|y)>0$ for every event. Dividing Eq.~\eqref{eq:gram-bell-equality-means} by this weight now gives $\langle\boldsymbol{\sA}\rangle^Q_{b|y}=\langle\bA\rangle^P_{b|y}$. Hence
\[
 p_Q(ab|xy)=\tfrac12p_{\rm B}^Q(b|y)\bigl(1+\epsilon_a\langle \sA_x\rangle^Q_{b|y}\bigr)=\tfrac12p_{\rm B}^P(b|y)\bigl(1+\epsilon_a\langle A_x\rangle^P_{b|y}\bigr)
 =p_P(ab|xy).
\]
Thus the equality set of X-test is exactly $\{P\}$. Attaining the score fixes the full table, and realization uniqueness gives the exact self-test up to local isometries and an auxiliary state~\cite{Barizien}. 

\subsection*{Explicit Bell test in the five angles of Alice's cross}

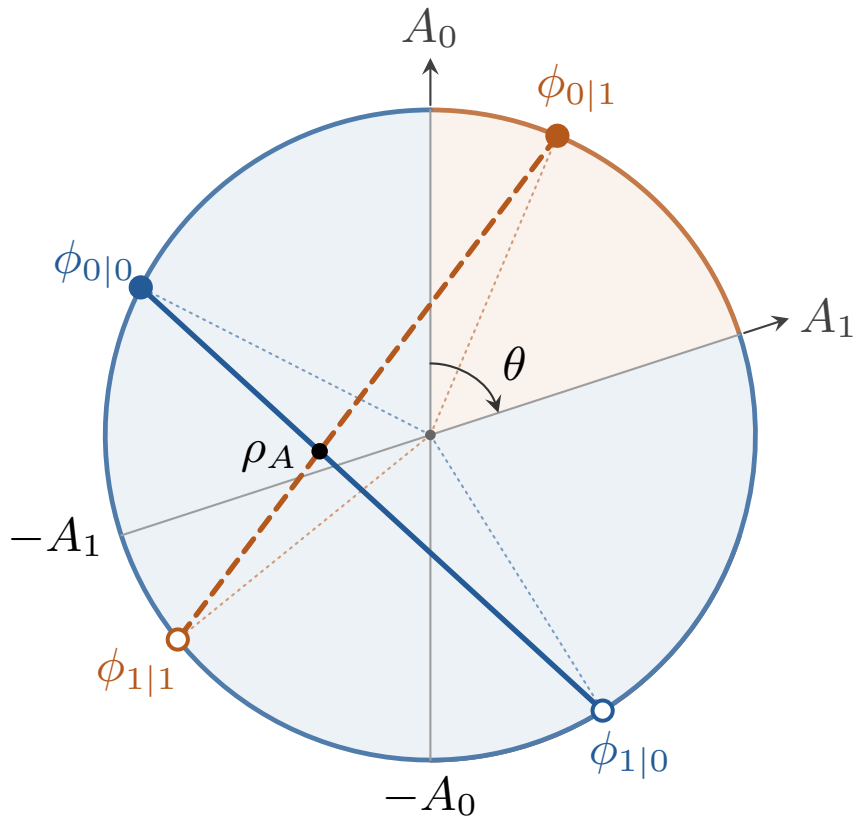
\begin{figure}[!htbp]
\centering
\begin{tikzpicture}[x=2.15cm,y=2.15cm,font=\small,inner sep=1.8pt,line cap=round]
  \def\belltheta{72}
  \foreach \lo/\hi/\ink in {0/\belltheta/UPorange,\belltheta/180/UPblue,
      180/{180+\belltheta}/UPorange,{180+\belltheta}/360/UPblue}{
    \fill[\ink!8] (0,0)--({90-\lo}:1) arc ({90-\lo}:{90-\hi}:1)--cycle;
    \draw[\ink!80,line width=.9pt] ({90-\lo}:1) arc ({90-\lo}:{90-\hi}:1);
  }
  \foreach \angle/\axis/\anchor in {0/0/south,\belltheta/1/west}{
    \draw[black!38,thin] ({270-\angle}:1)--({90-\angle}:1);
    \draw[->,>=stealth,black!75] ({90-\angle}:1.015)--({90-\angle}:1.16)
      node[anchor=\anchor] {$A_\axis$};
  }
  \node[below] at (270:1.02) {$-A_0$};
  \node[left] at ({270-\belltheta}:1.02) {$-A_1$};
  \foreach \b/\y/\angle/\ink in {0/1/23/UPorange,1/0/148/UPblue,
                                  1/1/231/UPorange,0/0/297/UPblue}{
    \coordinate (state\b\y) at ({90-\angle}:1);
    \draw[\ink!60,densely dotted,thin] (0,0)--(state\b\y);
    \node[text=\ink] at ({90-\angle}:1.16) {$\phi_{\b|\y}$};
  }
  \draw[->,>=stealth,black!80,thin] (90:.22) arc (90:{90-\belltheta}:.22);
  \node at ({90-.69*\belltheta}:.34) {$\theta$};
  \fill[black!60] (0,0) circle[radius=1pt];
  \draw[UPblue,line width=1pt,name path=bellblue] (state00)--(state10);
  \draw[UPorange,line width=1pt,dash pattern=on 3pt off 2pt,name path=bellorange]
    (state01)--(state11);
  \path[name intersections={of=bellblue and bellorange,by=bellmean}];
  \fill (bellmean) circle[radius=1.55pt] node[left=2pt,yshift=-1pt] {$\rho_A$};
  \foreach \pt/\ink/\face in {state00/UPblue/UPblue,state10/UPblue/white,
                              state01/UPorange/UPorange,state11/UPorange/white}{
    \filldraw[draw=\ink,fill=\face,line width=.75pt] (\pt) circle[radius=1.9pt];
  }
\end{tikzpicture}
\caption{The five angles of the Bell test on Alice's real Bloch disk. Read clockwise from $A_0$ to $A_1$ for $\theta$ and to each conditional state for $\phi_{b|y}$. In this labeling the blue chord ($y=0$) joins the two open arcs with $g_+=z$, and the orange chord ($y=1$) joins the two with $g_-=z$. Their intersection gives the mean state $\rho_A$ and fixes Bob's outcome weights on each chord.}
\label{fig:five-angle-bell-disk}
\end{figure}

Every nonlocal exposed extreme behavior has one endpoint on each open arc of Alice's ellipse, as in Fig.~\ref{fig:zero-count-endpoint-regions}(a), up to relabeling. Take $A_0$ at angle $0$ and $A_1$ at angle $\theta=\arccos z$ in Alice's real Bloch plane. For Bob's event $b|y$, let $\phi_{b|y}\in[0,2\pi)$ be the angle from $A_0$ to Alice's conditional Bloch vector, measured in the direction from $A_0$ to $A_1$. Its projections give $\langle A_x\rangle_{b|y}=\cos(x\theta-\phi_{b|y})$, so the endpoint angle is
\[
 (\sin\phi_{b|y},\cos\phi_{b|y})=\left(
 \frac{\langle A_1\rangle_{b|y}-z\langle A_0\rangle_{b|y}}{\sin\theta},
 \ \langle A_0\rangle_{b|y}\right).
\]
Figure~\ref{fig:five-angle-bell-disk} uses the labeling $C_0^-+C_1^+>2$. The five parameters $\boldsymbol\xi=(\theta,\phi_{0|0},\phi_{1|0},\phi_{0|1},\phi_{1|1})$ then range over
\[
 0<\phi_{0|1}<\theta<\phi_{1|0}<\pi
   <\phi_{1|1}<\pi+\theta<\phi_{0|0}<2\pi.
\]

The two chords intersect in their interiors. To read off Bob's weights as in Eq.~\eqref{eq:cross-probability-table}, work in Alice's unit Bloch disk and write $\bar b=1-b$, $\bar y=1-y$. At angle $\phi$ on the circle, the distance to the line through the endpoints of arm $\bar y$ is $2\prod_{b'=0}^1|\sin((\phi-\phi_{b'|\bar y})/2)|$. The endpoints of arm $y$ lie on opposite sides of this line, and their weighted average lies on it. Hence the weight of endpoint $b|y$ is proportional to the distance of the opposite endpoint $\bar b|y$. Bob's marginal and the full behavior are therefore
\[
 \begin{aligned}
 p_{\boldsymbol\xi}(ab|xy)
 =p_{\rm B}^{\boldsymbol\xi}(b|y)\,
   \frac{1+(-1)^a\cos(x\theta-\phi_{b|y})}{2},\quad \frac{p_{\rm B}^{\boldsymbol\xi}(0|y)}{p_{\rm B}^{\boldsymbol\xi}(1|y)}
 =\prod_{b'=0}^1\frac{\displaystyle
       \left|\sin\frac{\phi_{1|y}-\phi_{b'|\bar y}}{2}\right|}
       {\displaystyle
       \left|\sin\frac{\phi_{0|y}-\phi_{b'|\bar y}}{2}\right|}.
 \end{aligned}
\]
In this labeling $g_+[b|0]=z=g_-[b|1]$. On the first arm the signed difference $(-1)^b(\langle A_0\rangle_{b|0}-\langle A_1\rangle_{b|0})$ exceeds $1-z$. On the second the signed sum $(-1)^b(\langle A_0\rangle_{b|1}+\langle A_1\rangle_{b|1})$ exceeds $1+z$. Averaging gives $C_0^-+C_1^+>2$ for every such cross.
Substituting the endpoint projections into Eq.~\eqref{X} and multiplying by $\sin\theta>0$ gives explicit Bell test
\begin{equation}
 \begin{aligned}
 \mathsf X_{\boldsymbol\xi}:=\sin\theta\,\mathsf X_P
 &=\sum_{b,y}
   \left[\sum_x(-1)^{x+y}
     \frac{\cos(x\theta-\phi_{b|y})I-\sA_x}
          {\sin(x\theta-\phi_{b|y})}\right]
   \otimes\left(I+(-1)^b\sB_y\right)
 \end{aligned}
 \label{eq:five-parameter-bell}
\end{equation}
for each given five ordered angles $\boldsymbol \xi$. Here we used the sign $(-1)^y$ of $\sin(-\phi_{b|y})\sin(\theta-\phi_{b|y})$ and the cotangent difference formula
\[
 \frac{\sin\theta}{|\sin(-\phi_{b|y})\sin(\theta-\phi_{b|y})|}
 =\sum_{x=0}^1(-1)^{x+y}\cot(x\theta-\phi_{b|y}).
\]

\subsection*{Recovering tilted CHSH from UP Bell test}
\label{sec:tilted-example}
For the family $P_\gamma$ in the main text, take the 2-qubit state
$
 |\psi_\gamma\rangle
 =\cos(\gamma/2)|00\rangle+\sin(\gamma/2)|11\rangle$ with
 $0<\gamma\le\pi/2$ and measurements
$ \widehat A_0=\sigma_z,\widehat A_1=\sigma_x$ for Alice while 
 $\widehat B_y=\frac{\sigma_z+(-1)^ys\sigma_x}{d}$ for Bob,
where $c=\cos\gamma$, $s=\sin\gamma$, and $d=\sqrt{1+s^2}$. Thus the measurement angles are $\alpha_0=0$, $\alpha_1=\pi/2$, $\beta_0=\beta$, and $\beta_1=-\beta$, with $\tan\beta=s$. 
Bob's outcome weights and Alice's conditional means follow directly,
\begin{align}
 p_{\rm B}(b|y)=\frac{d+\epsilon_bc}{2d},\quad
 \langle A_0\rangle_{b|y}
 =\frac{cd+\epsilon_b}{d+\epsilon_bc}
 =\frac{c+\epsilon_bd}{2},\quad
 \langle A_1\rangle_{b|y}
 =\frac{\epsilon_b(-1)^ys^2}{d+\epsilon_bc}
 =(-1)^y\frac{\epsilon_bd-c}{2}.
 \label{eq:tilted-example-conditional}
\end{align}
The simplifications use $c^2+d^2=2$ and $d^2-c^2=2s^2$. Both ensembles have the same average $(c,0)$, as required by no-signaling. Since $d>c\ge0$ and $c+d<2$ for $\gamma>0$, all weights are positive and every conditional mean lies strictly between $-1$ and $1$. Hence every joint probability $p(ab|xy)=p_{\rm B}(b|y)(1+\epsilon_a\langle A_x\rangle_{b|y})/2$ is positive. Alice's measurement overlap is $z=0$. Her conditional means obey
\begin{equation}
 \langle A_0\rangle_{b|y}^2+\langle A_1\rangle_{b|y}^2=1,\qquad
 \langle A_0\rangle_{b|y}\langle A_1\rangle_{b|y}=(-1)^y\frac{s^2}{2}.
 \label{eq:tilted-example-saturation}
\end{equation}
Thus all four states saturate the uncertainty relation. Their overlap intervals are $[g_-[b|0],g_+[b|0]]=
 [0,s^2]$ and $[g_-[b|1],g_+[b|1]]= [-s^2,0]$ so that
the UP-saturation pattern holds at $z=0$ with $y_P=0$. Moreover, the ordinary CHSH value is $2d>2$. Theorem~\ref{thm:letter-structure} therefore proves extremality throughout $0<\gamma\le\pi/2$.

To apply Eq.~\eqref{eq:five-parameter-bell}, interchange Bob's settings so that setting $0$ is the difference arm. Here $\theta=\pi/2$, so $\sin\phi_{b|y}=\langle A_1\rangle_{b|y}$ and $\sin(\theta-\phi_{b|y})=\langle A_0\rangle_{b|y}$. Reading Eq.~\eqref{eq:tilted-example-conditional} in this order gives
\[
 \begin{array}{c|rrrr}
  b|y & 0|0 & 1|0 & 0|1 & 1|1\\ \hline
  2\sin\phi_{b|y}          & c-d & c+d & d-c & -c-d\\
  2\sin(\theta-\phi_{b|y}) & c+d & c-d & c+d & c-d
 \end{array}
\]
For either outcome the absolute product of the two sines is $s^2/2$. Thus each event contributes $2/s^2$ to the identity coefficient, and the two outcomes cancel the coefficient of each $\sB_y$. The two settings cancel the coefficient of $\sA_1$. The coefficient of $-\sA_0$ and the common magnitude of the four correlator coefficients are, respectively,
\[
 \frac{4}{d-c}-\frac{4}{d+c}=\frac{4c}{s^2},
 \qquad
 \frac{2}{d-c}+\frac{2}{d+c}=\frac{2d}{s^2}.
\]
Restoring the main-text setting labels places the minus sign in the CHSH sum at $x=y=1$. The ratio of these two coefficients gives the tilt $\alpha=2c/d$. In these labels the X-test reads
\begin{equation}
\sX_\gamma=\sum_{b|y}\frac{2}{s^2}\left(1-\frac{(-1)^bd+c}2\sA_0-(-1)^y\frac{(-1)^bd-c}2\sA_1\right)(1+(-1)^b\sB_y)=\frac{2(4-dI_\alpha)}{s^2},
\end{equation}
with tilted-CHSH Bell expression 
\begin{equation}
I_\alpha=\alpha \sA_0+\sum_{x,y}(-1)^{xy}\sA_x\sB_y,\quad \alpha=\frac{2c}d.
\end{equation}
Since $\langle\sX_\gamma\rangle\ge0$, the tilted-CHSH score is bounded above by $4/d$. The target attains it since
\[
 \langle I_\alpha\rangle^{P_\gamma}
 =\alpha c+2d=\frac{2(c^2+d^2)}{d}=\frac{4}{d}=\sqrt{8+2\alpha^2}.
\]
Theorem~\ref{thm:letter-gram} gives equality only at $P_\gamma$. The local bound is $2+\alpha$, attained when all four deterministic observables take value $+1$. For example, $\gamma=\pi/3$ gives $\alpha=2/\sqrt7$, local bound $2+2/\sqrt7$, and quantum bound $8/\sqrt7$.


\begin{thebibliography}{99}

\bibitem{Bell}
J. S. Bell, On the Einstein Podolsky Rosen paradox,
\href{https://doi.org/10.1103/PhysicsPhysiqueFizika.1.195}{Physics Physique Fizika \textbf{1}, 195 (1964)}.

\bibitem{BrunnerReview}
N. Brunner, D. Cavalcanti, S. Pironio, V. Scarani, and S. Wehner, Bell nonlocality,
\href{https://doi.org/10.1103/RevModPhys.86.419}{Rev. Mod. Phys. \textbf{86}, 419 (2014)}.

\bibitem{PopescuRohrlich}
S. Popescu and D. Rohrlich, Quantum nonlocality as an axiom,
\href{https://doi.org/10.1007/BF02058098}{Found. Phys. \textbf{24}, 379 (1994)}.

\bibitem{Scarani2012}
V. Scarani, The device-independent outlook on quantum physics,
\href{https://doi.org/10.2478/v10155-012-0003-4}{Acta Phys. Slovaca \textbf{62}, 347 (2012)}.

\bibitem{Goh2018}
K. T. Goh, J. Kaniewski, E. Wolfe, T. V\'ertesi, X. Wu, Y. Cai, Y.-C. Liang, and V. Scarani, Geometry of the set of quantum correlations,
\href{https://doi.org/10.1103/PhysRevA.97.022104}{Phys. Rev. A \textbf{97}, 022104 (2018)}.

\bibitem{NTCC}
G. Brassard, H. Buhrman, N. Linden, A. A. M\'ethot, A. Tapp, and F. Unger, Limit on nonlocality in any world in which communication complexity is not trivial,
\href{https://doi.org/10.1103/PhysRevLett.96.250401}{Phys. Rev. Lett. \textbf{96}, 250401 (2006)}.

\bibitem{InformationCausality}
M. Paw\l{}owski, T. Paterek, D. Kaszlikowski, V. Scarani, A. Winter, and M. \.{Z}ukowski, Information causality as a physical principle,
\href{https://doi.org/10.1038/nature08400}{Nature \textbf{461}, 1101 (2009)}.

\bibitem{MacroscopicLocality}
M. Navascu\'es and H. Wunderlich, A glance beyond the quantum model,
\href{https://doi.org/10.1098/rspa.2009.0453}{Proc. R. Soc. A \textbf{466}, 881 (2010)}.

\bibitem{NPA07}
M. Navascu\'es, S. Pironio, and A. Ac\'in, Bounding the set of quantum correlations,
\href{https://doi.org/10.1103/PhysRevLett.98.010401}{Phys. Rev. Lett. \textbf{98}, 010401 (2007)}.

\bibitem{NPA08}
M. Navascu\'es, S. Pironio, and A. Ac\'in, A convergent hierarchy of semidefinite programs characterizing the set of quantum correlations,
\href{https://doi.org/10.1088/1367-2630/10/7/073013}{New J. Phys. \textbf{10}, 073013 (2008)}.

\bibitem{AlmostQuantum}
M. Navascu\'es, Y. Guryanova, M. J. Hoban, and A. Ac\'in, Almost quantum correlations,
\href{https://doi.org/10.1038/ncomms7288}{Nat. Commun. \textbf{6}, 6288 (2015)}.

\bibitem{DasBhowmikBanik2026}
A. Das Bhowmik and M. Banik, Almost-quantum correlations violate information causality,
\href{https://arxiv.org/abs/2610.41444}{arXiv:2610.41444}.

\bibitem{GachechiladzeMiklin2026}
M. Gachechiladze and N. Miklin, Information causality characterizes the set of quantum correlations in the simplest Bell scenario,
\href{https://arxiv.org/abs/2609.10508}{arXiv:2609.10508}.

\bibitem{PompiliWeilenmann2026}
M. Pompili and M. Weilenmann, Information causality does not single out the set of quantum correlations,
\href{https://arxiv.org/abs/2610.06604}{arXiv:2610.06604}.

\bibitem{Le2023}
T. P. Le, C. Meroni, B. Sturmfels, R. F. Werner, and T. Ziegler, Quantum correlations in the minimal scenario,
\href{https://doi.org/10.22331/q-2023-03-16-947}{Quantum \textbf{7}, 947 (2023)}.

\bibitem{Barizien}
V. Barizien and J.-D. Bancal, Quantum statistics in the minimal Bell scenario,
\href{https://doi.org/10.1038/s41567-025-02782-3}{Nat. Phys. \textbf{21}, 577 (2025)}. 

\bibitem{SupicBowles2020}
I. \v{S}upi\'c and J. Bowles, Self-testing of quantum systems: a review,
\href{https://doi.org/10.22331/q-2020-09-30-337}{Quantum \textbf{4}, 337 (2020)}.

\bibitem{SunWangYu2026}
L.-L. Sun, J. Wang, and S. Yu, Exact identification of quantum correlations in the minimal Bell scenario,
\href{https://arxiv.org/abs/2610.34364}{arXiv:2610.34364}.

\bibitem{LiuZingarofalo2026}
M.-E. Liu, A. Zingarofalo, V. Barizien, and J.-D. Bancal, All Bell inequalities with a quantum advantage in the minimal scenario are self-testing,
\href{https://arxiv.org/abs/2611.06997}{arXiv:2611.06997}.

\bibitem{WuEtAl2026}
Y. Wu, S. Xie, and R. Ramanathan, Explicit construction of the normal cone at every nonlocal extreme behaviour of $\mathcal{Q}_{2222}$ and device-independent applications,
\href{https://arxiv.org/abs/2611.27413}{arXiv:2611.27413}.

\bibitem{OppenheimWehner}
J. Oppenheim and S. Wehner, The uncertainty principle determines the nonlocality of quantum mechanics,
\href{https://doi.org/10.1126/science.1192065}{Science \textbf{330}, 1072 (2010)}.

\bibitem{ZhouSunYu2024}
X. Zhou, L.-L. Sun, and S. Yu, Quantum nonlocality determined by fine-grained uncertainty relations,
\href{https://doi.org/10.1103/PhysRevA.109.022408}{Phys. Rev. A \textbf{109}, 022408 (2024)}.

\bibitem{NDWU2019}
L.-L. Sun, X. Zhou, and S. Yu, No disturbance without uncertainty as a physical principle,
\href{https://arxiv.org/abs/1906.11807v2}{arXiv:1906.11807v2}, Eq.~(2) and Theorem~2, Eqs.~(3) and (4).

\bibitem{RamanathanNDWU}
R. Ramanathan, No-disturbance-without-uncertainty generates the quantum set in the simplest Bell scenario,
\href{https://arxiv.org/abs/2610.08749}{arXiv:2610.08749}.

\bibitem{Barrett2007}
J. Barrett, Information processing in generalized probabilistic theories,
\href{https://doi.org/10.1103/PhysRevA.75.032304}{Phys. Rev. A \textbf{75}, 032304 (2007)}.

\bibitem{YuBadHonnef2026}
S. Yu, Heisenberg's bit---A toy model based on uncertainty principle, invited talk at the
\href{https://www.we-heraeus-stiftung.de/fileadmin/Redaktion/PDF/Seminare/2026/871_program_final.pdf}{871st WE-Heraeus Seminar, \emph{Input, Output, Insight: Inference from Black Boxes---Contextuality, Bell Inequalities, and Beyond}}, Physikzentrum Bad Honnef, Germany, 17 October 2026.

\bibitem{Sponar2020}
S. Sponar, A. Danner, K. Obigane, S. Hack, and Y. Hasegawa, Experimental test of tight state-independent preparation uncertainty relations for qubits,
\href{https://doi.org/10.1103/PhysRevA.102.042204}{Phys. Rev. A \textbf{102}, 042204 (2020)}.

\bibitem{Harnessing2026}
L.-L. Sun, X. Zhou, C. Zhang, Z. Wang, Y.-S. Song, and S. Yu, Harnessing nonconvex quantum correlations of independent qubits,
\href{https://doi.org/10.1103/85vr-bgys}{Phys. Rev. Lett. \textbf{136}, 160202 (2026)}.

\bibitem{Fine1982}
A. Fine, Hidden variables, joint probability, and the Bell inequalities,
\href{https://doi.org/10.1103/PhysRevLett.48.291}{Phys. Rev. Lett. \textbf{48}, 291 (1982)}.

\bibitem{MikosKaniewski2023}
A. Mikos-Nuszkiewicz and J. Kaniewski, Extremal points of the quantum set in the CHSH scenario: conjectured analytical solution,
\href{https://arxiv.org/abs/2302.10658}{arXiv:2302.10658}.

\bibitem{CustomSOS2024}
V. Barizien, P. Sekatski, and J.-D. Bancal, Custom Bell inequalities from formal sums of squares,
\href{https://doi.org/10.22331/q-2024-05-02-1333}{Quantum \textbf{8}, 1333 (2024)}.

\bibitem{WangWuScarani2016}
Y. Wang, X. Wu, and V. Scarani, All the self-testings of the singlet for two binary measurements,
\href{https://doi.org/10.1088/1367-2630/18/2/025021}{New J. Phys. \textbf{18}, 025021 (2016)}.

\bibitem{ExtremalTsirelson2024}
V. Barizien and J.-D. Bancal, Extremal Tsirelson inequalities,
\href{https://doi.org/10.1103/PhysRevLett.133.010201}{Phys. Rev. Lett. \textbf{133}, 010201 (2024)}.

\bibitem{AcinMassarPironio2012}
A. Ac\'in, S. Massar, and S. Pironio, Randomness versus nonlocality and entanglement,
\href{https://doi.org/10.1103/PhysRevLett.108.100402}{Phys. Rev. Lett. \textbf{108}, 100402 (2012)}.

\bibitem{BampsPironio2015}
C. Bamps and S. Pironio, Sum-of-squares decompositions for a family of Clauser-Horne-Shimony-Holt-like inequalities and their application to self-testing,
\href{https://doi.org/10.1103/PhysRevA.91.052111}{Phys. Rev. A \textbf{91}, 052111 (2015)}.

\bibitem{Gallego2011}
R. Gallego, L. E. W\"urflinger, A. Ac\'in, and M. Navascu\'es, Quantum correlations require multipartite information principles,
\href{https://doi.org/10.1103/PhysRevLett.107.210403}{Phys. Rev. Lett. \textbf{107}, 210403 (2011)}.

\bibitem{FuchsCaves1996}
C. A. Fuchs and C. M. Caves, Mathematical techniques for quantum communication theory,
\href{https://doi.org/10.1007/BF02228997}{Open Syst. Inf. Dyn. \textbf{3}, 345 (1995)}.

\bibitem{Skrzypczyk2014}
P. Skrzypczyk, M. Navascu\'es, and D. Cavalcanti, Quantifying Einstein--Podolsky--Rosen steering,
\href{https://doi.org/10.1103/PhysRevLett.112.180404}{Phys. Rev. Lett. \textbf{112}, 180404 (2014)}.

\bibitem{CopeOsborne2022}
T. Cope and T. J. Osborne, Extremal steering assemblages,
\href{https://doi.org/10.1103/PhysRevA.106.022221}{Phys. Rev. A \textbf{106}, 022221 (2022)}.

\bibitem{Chen2023}
K.-S. Chen, G. N. M. Tabia, C. Jebarathinam, S. Mal, J.-Y. Wu, and Y.-C. Liang, Quantum correlations on the no-signaling boundary: self-testing and more,
\href{https://doi.org/10.22331/q-2023-07-11-1054}{Quantum \textbf{7}, 1054 (2023)}.

\bibitem{Masanes}
Ll. Masanes, Extremal quantum correlations for $N$ parties with two dichotomic observables per site,
\href{https://arxiv.org/abs/quant-ph/0512100}{arXiv:quant-ph/0512100}.

\bibitem{Portmann2012}
S. Portmann, C. Branciard, and N. Gisin, Local content of all pure two-qubit states,
\href{https://doi.org/10.1103/PhysRevA.86.012104}{Phys. Rev. A \textbf{86}, 012104 (2012)}.

\bibitem{CavalcantiSkrzypczyk2016}
D. Cavalcanti and P. Skrzypczyk, Quantitative relations between measurement incompatibility, quantum steering, and nonlocality,
\href{https://doi.org/10.1103/PhysRevA.93.052112}{Phys. Rev. A \textbf{93}, 052112 (2016)}.

\bibitem{HJW}
L. P. Hughston, R. Jozsa, and W. K. Wootters, A complete classification of quantum ensembles having a given density matrix,
\href{https://doi.org/10.1016/0375-9601(93)90880-9}{Phys. Lett. A \textbf{183}, 14 (1993)}.

\bibitem{Ishizaka2018}
S. Ishizaka, Necessary and sufficient criterion for extremal quantum correlations in the simplest Bell scenario,
\href{https://doi.org/10.1103/PhysRevA.97.050102}{Phys. Rev. A \textbf{97}, 050102(R) (2018)}.

\end{thebibliography}
\end{document}